\documentclass[lettersize,twoside,journal]{IEEEtran}

\usepackage{amsmath} 		
\usepackage{amssymb}         
\usepackage{amsfonts}        	
\usepackage{cases}           	
\usepackage[mathscr]{euscript}

\usepackage{braket}          	

\usepackage{array}           	
\usepackage{booktabs}        	
\usepackage{multirow}        	
\usepackage{tabularx}
\usepackage{multicol} 
\usepackage{makecell}
\usepackage{threeparttable}
\usepackage[figuresleft]{rotating}
\newcolumntype{L}[1]{>{\raggedright\arraybackslash}p{#1}}
\usepackage{adjustbox}

\usepackage{graphicx}        	
\usepackage{subfigure}       	
\usepackage{stfloats}        	

\usepackage{cite}            	
\usepackage[hidelinks]{hyperref} 	
\usepackage{url}            		

\usepackage{tcolorbox}
\usepackage{xcolor}          	
\usepackage{colortbl}

\usepackage{acro}            	
\usepackage{balance}
\usepackage[shortlabels]{enumitem}	
\usepackage{microtype}

\usepackage{tikz}
\usetikzlibrary{positioning, arrows.meta, calc, shadows}

\usepackage{kotex} 

\definecolor{green1}{RGB}{0,51,51}
\definecolor{green2}{RGB}{51,102,102}
\definecolor{green3}{RGB}{125,180,180}
\definecolor{green4}{RGB}{180,218,218}

\definecolor{green0}{RGB}{0,25,25}      
\definecolor{green5}{RGB}{220,238,238}  

\definecolor{red1}{RGB}{220,20,60}  

\newcommand{\M}[1]{\boldsymbol{#1}}
\newcommand{\RV}[1]{\text{\sffamily\itshape #1}}

\newcommand{\Prob}[1]{\mathbb{P}\left\{#1\right\}}
\newcommand{\EX}[1]{\mathbb{E}\left\{#1\right\}}

\DeclareMathOperator{\re}{Re}
\DeclareMathOperator{\im}{Im}

\newcommand{\imU}{\imath}

\newcommand{\size}[1]{\ensuremath{|#1|}}
\newcommand{\Size}[1]{\ensuremath{\left|#1\right|}}

\newcommand{\lra}[1]{\ensuremath{(#1)}}
\newcommand{\lrb}[1]{\ensuremath{[#1]}}

\newcommand{\lrA}[1]{\ensuremath{\left(#1\right)}}
\newcommand{\lrB}[1]{\ensuremath{\left[#1\right]}}

\newcommand{\exval}[1]{\ensuremath{\langle #1\rangle}}
\newcommand{\Exval}[1]{\ensuremath{\left\langle #1\right\rangle}}

\makeatletter
\newcolumntype{M}[1]{>{\raggedright\arraybackslash\def\cite@adjust{}}m{\dimexpr#1\linewidth-2\tabcolsep\relax}}
\makeatother
\DeclareAcronym{1D}{
short = 1D,
long = one-dimensional
}

\DeclareAcronym{3D}{
short = 3D,
long = three-dimensional
}

\DeclareAcronym{ADC}{
short = ADC,
long = analog-to-digital converter
}

\DeclareAcronym{APD}{
short = APD,
long = avalanche photodiode
}

\DeclareAcronym{AWG}{
short = AWG,
long = arbitrary waveform generator
}

\DeclareAcronym{CPW}{
  short = CPW ,
  long  = coplanar waveguide
}

\DeclareAcronym{CV}{
short = CV,
long = continuous-variable 
}

\DeclareAcronym{CVQKD}{
short = CV-QKD,
alt = CV quantum key distribution,
long = continuous-variable quantum key distribution
}

\DeclareAcronym{CW}{
short = CW,
long = continuous-wave
}

\DeclareAcronym{DC}{
short = DC,
long = direct current
}

\DeclareAcronym{DCE}{
short = DCE,
long = dynamical Casimir effect
}

\DeclareAcronym{DQC}{
short = DQC,
long = distributed quantum computing
}

\DeclareAcronym{DSC}{
short = DSC,
long = deep-strong coupling
}

\DeclareAcronym{DV}{
short = DV,
long = discrete-variable 
}

\DeclareAcronym{EIT}{
short = EIT,
long = electromagnetically induced transparency
}

\DeclareAcronym{EPR}{
  short = EPR,
  long = Einstein--Podolsky--Rosen
}

\DeclareAcronym{FDM}{
    short = FDM,
    long = frequency-division multiplexing
}

\DeclareAcronym{FM}{
	short = FM,
	long = frequency modulation
}

\DeclareAcronym{FPGA}{
short = FPGA,
long = field-programmable gate array
}

\DeclareAcronym{FWM}{
	short	=	FWM,
	long 	=	four-wave mixing
}

\DeclareAcronym{GHZ}{
short = GHZ,
long = Greenberger--Horne--Zeilinger
}

\DeclareAcronym{GKP}{
	short = GKP,
	long = Gottesman--Kitaev--Preskill
}

\DeclareAcronym{HEMT}{
	short	= HEMT, 
	long	= high-electron-mobility transistor,
}

\DeclareAcronym{IQ}{
  short   = I/Q,
  long    = in-phase/quadrature
}

\DeclareAcronym{JJ}{
	short = JJ,
	long = Josephson junction
}

\DeclareAcronym{JPA}{
	short = JPA,
	long = Josephson parametric amplifier
}

\DeclareAcronym{JPC}{
	short = JPC,
	long = Josephson parametric converter
}

\DeclareAcronym{JRM}{
	short	= JRM,
	long	= Josephson ring modulator
}

\DeclareAcronym{JTWPA}{
	short	= J-TWPA,
	long	= Josephson traveling-wave parametric amplifier
}

\DeclareAcronym{KITWPA}{
	short = KI-TWPA,
	long = kinetic-inductance traveling-wave parametric amplifier
}

\DeclareAcronym{LO}{
short = LO,
long = local-oscillator
}

\DeclareAcronym{PCM}{
	short = PCM,
	long = pulse-code modulation
}

\DeclareAcronym{PQM}{
	short = PQM,
	long = propagating quantum microwave
}

\DeclareAcronym{QAM}{
short = QAM,
long = quadrature amplitude modulation
}

\DeclareAcronym{QEC}{
short = QEC,
long = quantum error correction
}

\DeclareAcronym{QEDyn}{
  short = QED,
  long = quantum electrodynamics
}

\DeclareAcronym{QI}{
	short = QI,
	long  = quantum illumination
}

\DeclareAcronym{QKD}{
short = QKD,
long = quantum key distribution
}

\DeclareAcronym{QLAN}{
	short = QLAN,
	long = quantum local area network
}

\DeclareAcronym{QMC}{
	short = QMC,
	long = quantum microwave communication
}

\DeclareAcronym{QND}{
	short = QND,
	long = quantum non-demolition
}

\DeclareAcronym{QPU}{
short = QPU,
long = quantum processing unit
}

\DeclareAcronym{QRAR}{
	short = QRAR,
	long = quantum Rydberg atomic receiver
}

\DeclareAcronym{QTRL}{
	short = QTRL,
	long = quantum technology-readiness level
}

\DeclareAcronym{RF}{
short = RF,
long = radio-frequency
}

\DeclareAcronym{RPM}{
	short	=	RPM,
	long	=	resonant phase matching
}

\DeclareAcronym{SMPD}{
  short = SMPD,
  long = single microwave photon detector
}

\DeclareAcronym{SNR}{
short = SNR,
long = signal-to-noise ratio
}

\DeclareAcronym{SNSPD}{
  short = SNSPD,
  long = superconducting nanowire single-photon detector
}

\DeclareAcronym{SQL}{
short = SQL,
long = standard quantum limit
}

\DeclareAcronym{SQUID}{
  short = SQUID,
  long = superconducting quantum interference device
}

\DeclareAcronym{TDM}{
    short = TDM,
    long = time-division multiplexing
}

\DeclareAcronym{TMS}{
	short = TMS,
	long = two-mode squeezed
}

\DeclareAcronym{TMST}{
	short = TMST,
	long = two-mode squeezed thermal
}

\DeclareAcronym{TRS}{
	short = TRS,
	long = time-reversal symmetry
}

\DeclareAcronym{TWM}{
	short	=	TWM,
	long	=	three-wave mixing
}

\DeclareAcronym{TWPA}{
	short = TWPA,
	long = traveling-wave parametric amplifier
}

\DeclareAcronym{USC}{
	short = USC,
	long = ultrastrong coupling
}

\begin{document}
	
\title{
Quantum Microwave Communication: A Survey
}
	
\author{
Abrar~Ul~Haque, 
Abdurrahman~Wachid~Shaffar,
Amirul~Adlil~Hakim,
Usama~Inam~Paracha,\\
Uman~Khalid,
Caiyan~Qin,
and
Hyundong~Shin~(신현동),~\IEEEmembership{Fellow,~IEEE}
\thanks{
A.~Ul~Haque,
A.~W.~Shaffar,
A.~A.~Hakim,
U.~I.~Paracha,
U.~Khalid,
and H.~Shin (corresponding author)
are with the Department of Electronics and Information Convergence Engineering,
Kyung Hee University,
1732 Deogyeong-daero, Giheung-gu,
Yongin-si, Gyeonggi-do 17104, Republic of Korea
(e-mail: hshin@khu.ac.kr). 
A.~Ul~Haque and A.~W.~Shaffar contributed equally to this paper.
}
\thanks{
C.~Qin is with the School of Robotics and Advanced Manufacture, Harbin Institute of Technology, Shenzhen 518055, China (e-mail: qincaiyan@hit.edu.cn).
}
}
	
\markboth{Institute for Communications and Quantum Nexus $|$ Kyung Hee University}{
Ul~Haque \textit{\MakeLowercase{et al.}}: Quantum Microwave Communication: A Survey
}
	
\maketitle

\begin{abstract}

\textls[-1]{Superconducting quantum processors operate natively in the microwave band, yet quantum networking has been built almost entirely on optical photons, an asymmetry that forces every such processor to convert its fragile quantum states out of the microwave regime before it can communicate. \Ac{QMC} confronts this mismatch directly, treating gigahertz-frequency photons, already the native carrier of superconducting hardware, as a communication medium in their own right instead of merely a substrate for local computation. Complementary to, rather than competing with, long-range optical quantum communication, \ac{QMC} is positioned as the natural physical layer for short-range, high-fidelity interconnects within and between cryogenic data centers, analogous to the role on-chip and rack-scale fabrics play in classical high-performance computing. This survey provides a comprehensive treatment of \ac{QMC} organized around a four-layer taxonomy that stratifies the microwave-specific physical substrate beneath the protocol and application layers built upon it, treating the microwave band throughout as a channel to be characterized and engineered in its own right. We first establish the conceptual foundations distinguishing \ac{CV} from \acl{DV} architectures, and explain why \ac{CV} has emerged as the natural encoding for the microwave-frequency regime. We then detail the physical layer---nonclassical microwave state generation, resonators, parametric and cryogenic amplification, and transmission and reception across guided and open-air channels---before examining protocols built upon it: entanglement distribution, quantum teleportation, and \ac{CV} \acl{QKD} (\acs{CVQKD}), where \ac{CVQKD} in particular emerges as the most mature secure-communication primitive demonstrated in the microwave band. Finally, we map these capabilities onto the applications they enable, spanning quantum interconnects, radar and sensing, secure communications, and quantum networks. Unlike prior surveys organized around protocol-function stacks agnostic to physical carrier, or physics roadmaps oriented toward device development, this survey unifies the field through a communication-theoretic lens and distills six cross-layer bottlenecks---thermal noise, transmission range, photodetection efficiency, quantum transduction, repeater architectures, and scalability---that stand between \ac{QMC} and practical deployment.}

\end{abstract}


\section*{Acronyms}

\noindent
\begin{tabular}{ll}

\Acs{ADC} &     \Acl{ADC} \\
\Acs{APD} &     \Acl{APD} \\
\Acs{AWG} &     \Acl{AWG} \\
\Acs{CPW} & 	\Acl{CPW}\\
\Acs{CV} & 		\Acl{CV}\\
\Acs{CVQKD} & 	\Acl{CVQKD}\\

\end{tabular}

\noindent
\begin{tabular}{ll}
    
\Acs{CW} & \Acl{CW} \\
\Acs{DC} & \Acl{DC} \\
\Acs{DCE} & \Acl{DCE} \\
\Acs{DSC} & 		\Acl{DSC}\\
\Acs{DQC} & 		\Acl{DQC}\\
\Acs{DV} & 		\Acl{DV}\\
\Acs{EIT} & 		\Acl{EIT}\\
\Acs{EPR} & 		\Acl{EPR}\\
\Acs{FDM} &      \Acl{FDM} \\
\Acs{FM} &      \Acl{FM} \\
\Acs{FPGA} &      \Acl{FPGA} \\
\Acs{FWM} &      \Acl{FWM} \\
\Acs{GHZ} &      \Acl{GHZ} \\
\Acs{GKP} &      \Acl{GKP} \\
\Acs{HEMT} &      \Acl{HEMT} \\
\Acs{IQ}  &	\Acl{IQ} \\
\Acs{JJ} &      \Acl{JJ} \\
\Acs{JPA} &      \Acl{JPA} \\
\Acs{JPC} &      \Acl{JPC} \\
\Acs{JRM} &      \Acl{JRM} \\
\Acs{JTWPA} &      \Acl{JTWPA} \\
\Acs{KITWPA} &      Kinetic-inductance \acs{TWPA} \\
\Acs{LO} &      \Acl{LO} \\
\Acs{PCM} &     \Acl{PCM} \\
\Acs{PQM} & 		\Acl{PQM}\\
\Acs{QAM} &     \Acl{QAM} \\
\Acs{QEDyn} & 	\Acl{QEDyn}\\
\Acs{QEC} & 		\Acl{QEC}\\
\Acs{QI} &      \Acl{QI} \\
\Acs{QKD} & 		\Acl{QKD}\\
\Acs{QLAN} & 		\Acl{QLAN}\\
\Acs{QMC} & 		\Acl{QMC}\\
\Acs{QND} & 		\Acl{QND}\\
\Acs{QPU} & 		\Acl{QPU}\\
\Acs{QRAR} & 		\Acl{QRAR}\\
\Acs{QTRL} & 		\Acl{QTRL}\\
\Acs{RF} & 		\Acl{RF}\\
\Acs{RPM} & 	\Acl{RPM}\\
\Acs{SMPD} &  \Acl{SMPD}\\
\Acs{SNSPD} &  \textls[-20]{\Acl{SNSPD}}\\
\Acs{SNR} &  \Acl{SNR}\\
\Acs{SQL} &     \Acl{SQL} \\
\Acs{SQUID} &     \Acl{SQUID} \\
\Acs{TDM} & 		\Acl{TDM}\\
\Acs{TMS} & 		\Acl{TMS}\\
\Acs{TMST} & 		\Acl{TMST}\\
\Acs{TRS} & 		\Acl{TRS}\\
\Acs{TWPA} & \Acl{TWPA}\\
\Acs{TWM} & \Acl{TWM}\\
\Acs{USC} & \Acl{USC}\\
\end{tabular}

\acresetall		

\section{Introduction}
\label{sec:1}

\IEEEPARstart{S}{uperconducting} 
quantum processors are native inhabitants of the microwave domain---their qubit transitions, coherent control, and on-chip interconnects all operate at GHz frequencies~\cite{KKY:19:APRev,E:23:EPJA}. Yet the moment quantum information must leave the chip and travel, the community has almost uniformly reached for optical photons instead~\cite{LCS:23:LSA,ZWJ:26:Nat}. This preference is not arbitrary: optical photons are largely immune to thermal decoherence at room temperature, propagate at light speed with minimal loss over long distances, require no cryogenic infrastructure to preserve their quantum state in transit, and can be routed through a fiber-optic network and component ecosystem already matured by decades of classical telecom deployment~\cite{YLL:23:Nat_Nano,MGM:25:AOT,PLB:25:Nat}. Microwave photons offer none of these advantages outright: their quantum coherence collapses under thermal noise unless cooled to millikelvin temperatures, and no comparable open-air or long-haul transport infrastructure exists for them. This asymmetry, between a microwave-native hardware layer and an optical-native communication layer, is the departure point for this survey: \ac{QMC} asks whether the microwave band can also serve as a communication medium in its own right, and not merely a substrate for local computation.

\subsection{Propagating Quantum Microwaves}
\label{sec:1:A}

\textls[-1]{The roots of this trajectory trace back to the emergence of circuit \ac{QEDyn} in the early 2000s, when researchers realized that superconducting circuits could reproduce the physics of cavity \ac{QEDyn} entirely within the microwave domain~\cite{WSB:04:Nat,BHW:04:PRA,BGG:21:RMP}. In this architecture, artificial atoms built from Josephson junction circuits are strongly coupled to the quantized modes of superconducting resonators, allowing microwave photons to be controlled with a precision once reserved for optical cavities.
As circuit \ac{QEDyn} matured, attention naturally shifted from qubit readout toward a more demanding goal: generating, controlling, and releasing microwave photons as genuine flying qubit carriers instead of confined cavity excitations. This shift was motivated by a fundamental limitation: on-chip cavity photons are well suited to local, intra-chip interactions, but communication and measurement protocols require photons that can escape the resonator and propagate along a transmission line. Converting stored light into traveling light within the microwave band thus became essential, enabling quantum information to be carried either between circuit elements on the same chip or across physically separate chips~\cite{MDM:10:PRL,EBL:11:PRL,BLS:11:NPh}. This reframing of emitted microwave photons, from cavity excitations to \acp{PQM}, marked the next conceptual turning point~\cite{BLS:11:NPh,EBL:11:PRL}. It demanded that the traveling field within a transmission line be studied with the same rigor that quantum optics applies to optical beams, extending to entanglement, higher-order correlations, quadrature and photon statistics, and full state reconstruction.}

\begin{figure*}[t!]
\centering
\includegraphics[width=0.95\linewidth]{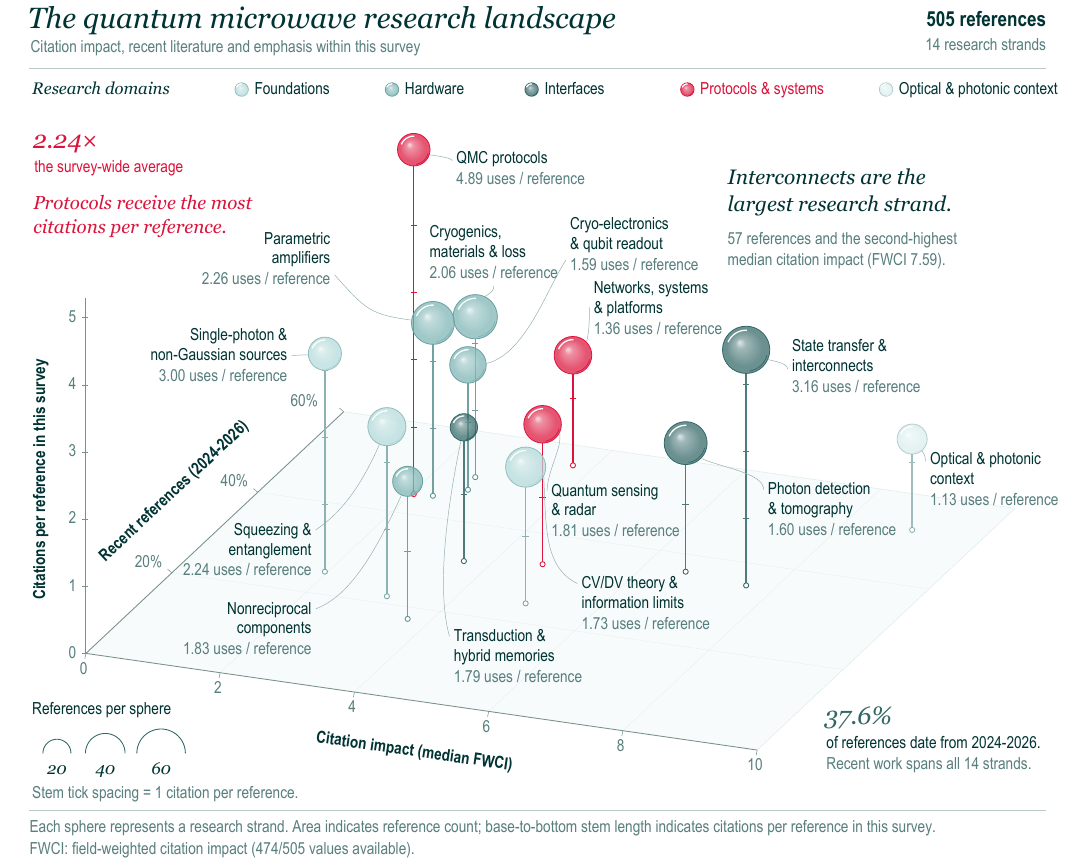}
\caption{Quantum microwave research landscape across the survey's 505 references. Each arc runs from a reference's publication year to its research strand; strand width is proportional to reference count, and arcs for the 190 references from 2024--2026 are drawn in red. Braces group the fourteen strands into five families. The outer profile shows annual counts for 2010--2026.}
\label{fig:1}
\end{figure*}

A pivotal result in this direction showed that open transmission lines can mediate entanglement between superconducting qubits through propagating microwave photons, demonstrating that these traveling photons actively participate in the quantum dynamics rather than serving merely as a passive output channel~\cite{SGS:10:PRB,ELF:12:PRL}. This finding effectively bridged circuit \ac{QEDyn}, originally conceived as a cavity-confined platform, with the emerging field of \ac{PQM} physics as a discipline in itself.
By the 2010s, this field had acquired a clearer identity: \acp{PQM} came to denote traveling microwave fields that are emitted, routed, measured, and exploited outside the cavity, with direct relevance to quantum communication and sensing. Among the methodological advances that enabled this progress, a dual-path reconstruction approach proved particularly significant, offering a practical tomography method for characterizing weak propagating microwave states while accounting for the unavoidable noise introduced during amplification~\cite{MDM:10:PRL,MDD:12:PRL,DMZ:14:NJP}. Subsequent review literature has framed the growth of this field in terms of the broader need for microwave-to-optical conversion~\cite{APP:14:NPh,MSK:20:Nat,HFZ:21:Optica} and long-distance communication between superconducting systems~\cite{ABP:18:NPh,MSK:20:PRL,GVJ:20:NPJ_QI,YRG:25:NPJ_QI}, with later expansion toward sensing~\cite{BGW:15:PRL,BPV:20:SA,CLS:21:PRA,KFR:23:PRAp,ASL:23:PRAp,ADP:23:NPh,DLC:24:NPh,ZWH:26:Nat_Comm}, teleportation~\cite{DFZ:15:EPJ,FRP:21:SA,GCF:22:PRAp}, and quantum networking applications~\cite{GCS:17:NPJ_QI,AYH:25:NPh,YGF:26:PRL,QZW:26:Nat_Elec}.

Despite this rapid physical maturation, the foundational literature on \acp{PQM} has evolved almost exclusively within the circuit \ac{QEDyn} and condensed-matter physics domains. Accordingly, primary research efforts have gravitated toward state generation, coherence preservation, and localized, cryogenic routing (see Fig.~\ref{fig:1}). However, the microwave spectrum is far from uncharted territory for the engineering community; it constitutes the native operating domain of wireless communication theory, built upon decades of robust frameworks for channel modeling, fading phenomena, and link-level analysis. Yet, as the wireless and networking communities begin to embrace quantum communication~\cite{ZFUJSW:23:IEEE_M_WC,ZPFSW:23:IEEE_J_JSAC,KUFDDS:23:IEEE_M_WC,ZKDSW:23:IEEE_J_JSAC,PSUZ:23:IEEE_J_JSAC,TKA:24:IEEE_M_WC,UKS:24:IEEE_J_JSAC,TAK:24:IEEE_J_IOT,PZR:24:IEEE_J_COM,KSP:25:IEEE_J_JSAC,RKC:25:IEEE_J_NSE,KRD:26:IEEE_J_NSE}, academic attention has overwhelmingly converged on optical-frequency free-space and fiber-based paradigms~\cite{CCT:20:IEEE_M_NET,WKS:23:IEEE_J_COML,CPP:24:IEEE_O_ACC,KKG:24:IEEE_J_WCOML,MPF:24:IEEE_J_IT,KKK:25:IEEE_J_JSAC,SCR:25:IEEE_J_JSAC,WRA:25:IEEE_J_COM}. This leaves the microwave band---the very regime communication engineers are uniquely equipped to analyze---largely overlooked from a communication-theoretic standpoint. This intersection of a physically mature yet communication-theoretically underutilized platform, emerging precisely as the telecommunications community pivots toward quantum technologies, creates a compelling and timely gap that this survey aims to address.

\subsection{Why Microwaves for Quantum Communication}
\label{sec:1:B}

\begin{figure}[t!]
\centering
\includegraphics[width=0.95\linewidth]{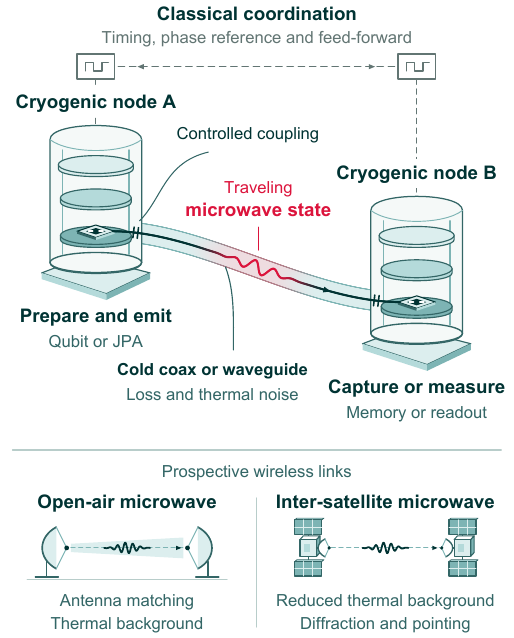}
\caption{Quantum microwave communication, where cryogenic nodes exchange traveling states (in red) alongside a separate classical coordination link. The lower panels depict conceptual terrestrial and inter-satellite links, highlighting the thermal noise, matching losses, and pointing challenges facing wireless deployments.}
\label{fig:2}
\end{figure}

\textls[-1]{Quantum microwave photons operate in the GHz range, with photon energies several orders of magnitude lower than optical photons. This frequency range is natively compatible with superconducting quantum processors \cite{BHW:04:PRA, OPH:18:Sci, MSK:20:PRL, BLW:24:Nat_Comm}, where GHz-scale operation suppresses thermal noise under dilution-refrigerator temperatures while matching the anharmonic transition frequencies of Josephson-junction circuits. This native compatibility makes microwave frequencies the natural choice for both intra-chip communication, via direct coupling through an on-chip cavity bus \cite{MCG:07:Nat, SPS:07:Nat, LMH:18:PRAp, GVJ:20:NPJ_QI}, and inter-chip communication, for example via quantum teleportation \cite{DFZ:15:EPJ, FRP:21:SA, GCF:22:PRAp, ASJ:25:PRX}, enabling \ac{DQC} across superconducting architectures without microwave-to-optical transducers (see Fig.~\ref{fig:2}).
Microwave probe signals also enable \ac{QND} measurement of the qubit state \cite{STK:14:PRL, DRM:20:PRX, GPJ:24:PRAp}, reading out the state with minimal disturbance.
Quantum-correlated microwave fields further offer a detection advantage over classical illumination in noisy, lossy environments \cite{BGW:15:PRL, BPV:20:SA, CLS:21:PRA, ASL:23:PRAp}, with quantum radar as a leading proposed application.}

\textls[-1]{Beyond hardware compatibility, the microwave band also inherits a spectrum ecosystem that optical quantum communication lacks: decades-old International Telecommunication Union (ITU)-regulated frequency allocations, established coexistence rules with classical \ac{RF} services, and mature waveguide, filtering, and impedance-matching design practices. Deploying \ac{QMC} therefore does not require inventing a new spectral or hardware ecosystem from scratch, though open-air and satellite links still face nontrivial regulatory and atmospheric-loss challenges of their own \cite{SFD:18:IEEE_CAMA,GS:22:QJ}.
This positioning establishes \ac{QMC} not as a competitor to optical quantum communication over long-haul fiber or free-space links, but as the natural physical layer for short-range, high-fidelity interconnects, particularly within and between cryogenic data centers housing superconducting \acp{QPU}~\cite{NZL:23:Nat_Elec,SYL:25:PRL,CBD:26:ISCAS}. In this sense, \ac{QMC} fills a role analogous to that of on-chip and rack-scale interconnect fabrics in classical high-performance computing, complementing rather than replacing the long-distance reach of optical quantum networks~\cite{CZG:23:QST}.}

\subsection{Comparison with Optical Quantum Communication}
\label{sec:1:C}

The advantages sketched above come at a cost. The \ac{QMC} operates in the superconducting circuit \ac{QEDyn} band \cite{WSB:04:Nat, BHW:04:PRA, BGG:21:RMP}, four to five orders of magnitude lower in energy than optical photons. Many of the differences between the two modalities follow from this fact, with the thermal vulnerability previewed above being the most consequential example. Thermal noise is characterized by the mean thermal occupation per mode: at room temperature, the low-energy microwave mode carries a large thermal photon population, whereas the high-energy optical mode remains many orders of magnitude closer to the vacuum. This is why microwave quantum signals must operate at millikelvin temperatures \cite{SDS:24:PRXQ, BLW:24:Nat_Comm, PSG:25:APL, YRG:25:NPJ_QI}, while optical channels operate in a near-noiseless environment at room temperature. A recent experiment demonstrated microwave quantum teleportation in a warmer environment, with below-unity fidelity that degrades as the temperature rises \cite{YGF:26:PRL}.

Another difference is that microwave photon detection is not yet as mature as its optical counterpart. Several microwave single-photon detection schemes have been demonstrated \cite{ILK:16:Nat_Comm, BGC:18:PRX, BTP:24:PRAp, OJT:26:SA}, but their performance has remained below the near-unity efficiencies routine for optical detectors \cite{MVS:13:NP, RNN:20:Optica, HLF:23:Optica, SWN:26:PRAp}.
In terms of distance, the quality of a microwave photon depends on its physical channel. For example, if a \ac{TMS} state is distributed to two separated parties via coaxial cable for quantum teleportation, the teleportation fidelity can remain high as long as the cable is kept at a sufficiently low temperature \cite{DFZ:15:EPJ, FRP:21:SA, ASJ:25:PRX, YGF:26:PRL}, which can be costly. Microwave entanglement distribution and \ac{CV} teleportation have also been studied theoretically over both open-air and inter-satellite channels, where the teleportation fidelity degrades with distance: terrestrial links are limited to hundreds of meters by atmospheric absorption and the strong room-temperature thermal background, while inter-satellite links are instead limited mainly by diffraction, since the cold cosmic-microwave-background environment suppresses thermal noise \cite{GCF:22:PRAp, GPS:24:CP}.
In contrast, open-air optical teleportation has been demonstrated over tens to over a hundred kilometers with average fidelity above the classical limit \cite{JRY:10:NP, YRL:12:Nat, MHS:12:Nat}, while ground-to-satellite teleportation has reached the thousand-kilometer scale, still exceeding the classical limit \cite{RXY:17:Nat}.

\textls[-1]{The same channel constraints govern \ac{QKD}: microwave \ac{CV} \ac{QKD} (\acs{CVQKD}) in the open air inherits the distance asymmetry where it is confined to the hundred-meter scale by strong ambience-temperature thermal background noise, unless the channel is kept cryogenic \cite{FKR:23:PRA, FKR:24:Nat_Comm, FXC:25:PRA}. In contrast, open-air optical \ac{QKD} reaches the kilometer scale over terrestrial free-space channels  \cite{GP:23:PRA, CLR:24:Optica, ZLH:26:PRL}. 
This reach comes at the price of atmospheric turbulence and bright daylight  erode the \ac{SNR}. The low-energy microwave signals are almost immune to these effects and operate independently of daylight, at the cost of a reach capped by the thermal background.}

\begin{figure}[t!]
\centering
\includegraphics[width=0.95\linewidth]{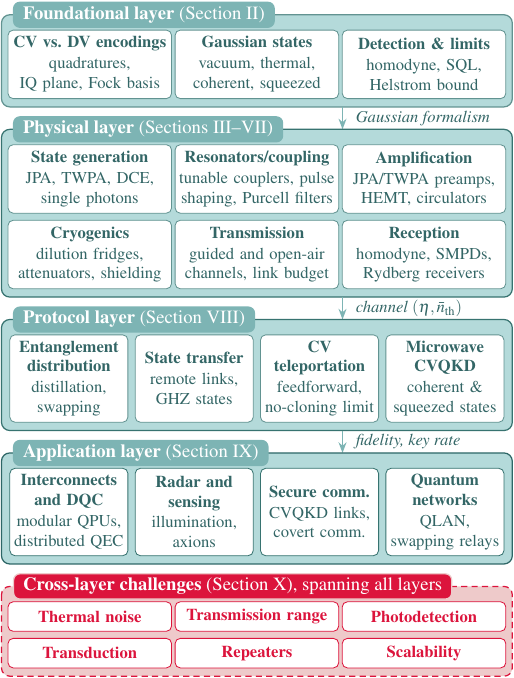}
\caption{Four-layer taxonomy of QMC adopted in this survey.}
\label{fig:3a}
\end{figure}

\subsection{Survey Organization and Taxonomy}
\label{sec:1:D}

To capture the natural abstraction hierarchy of quantum communication systems, this survey is organized around a structured four-layer taxonomy (see Fig.~\ref{fig:3a}). While layered models exist in contemporary literature, they operate from fundamentally distinct vantage points. For instance, one prominent approach applies an Open Systems Interconnection (OSI)-inspired stack to the quantum internet, evaluating entanglement generation, purification, swapping, and routing protocols independently of the physical carrier; however, this framework treats superconducting hardware merely as a \ac{QEC} platform instead of a communication medium~\cite{LZZ:24:IEEE_O_CSTO}. Other works focus squarely on the physical layer, bridging classical and quantum communication engineering across channels, sources, and detectors. Yet, they typically relegate the microwave domain to a localized \ac{DV} endpoint that requires transduction to the optical \ac{CV} regime before any communication-theoretic analysis can occur~\cite{KOB:26:IEEE_O_CSTO}. Lastly, while some surveys explore \ac{PQM} directly, they generally function as physics-centric hardware roadmaps rather than address communication-engineering perspectives~\cite{CZG:23:QST}.

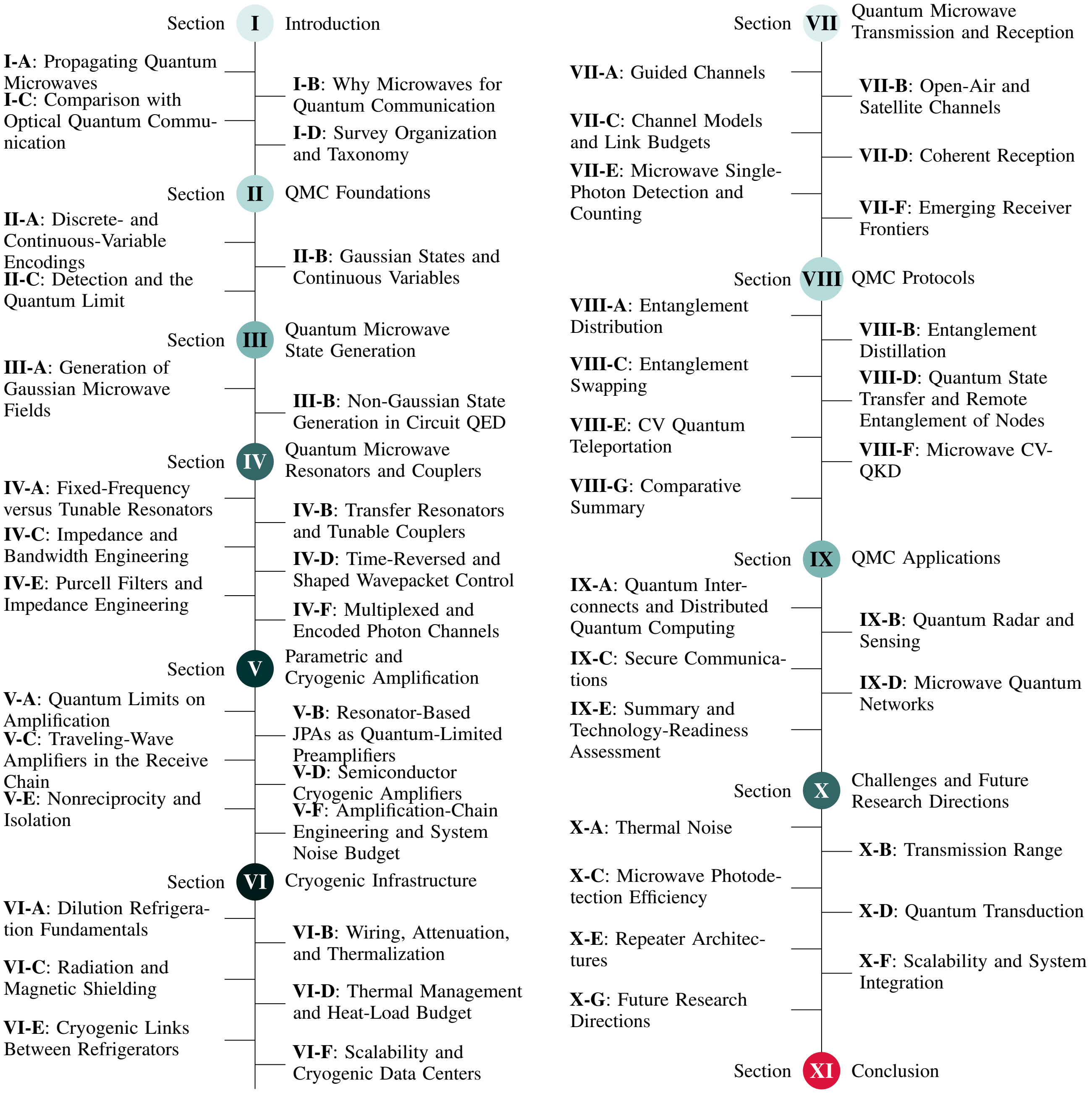
\begin{figure*}[t!]
	\centering
	\resizebox{0.97\linewidth}{!}{
		
		\begin{tikzpicture}[
			font=\small,
			box/.style={draw, font=\itshape},
			scale=1
			]
			
			\tikzstyle{S}=[
			circle, 
			font=\bfseries,
			inner sep=0pt,
			outer sep = 0pt,
			align=center, 
			minimum width=0.6cm
			]
			
			\tikzstyle{L}=[
			align=left,
			text width=3.8cm
			]
			
			\tikzstyle{R}=[
			align=left,
			text width=3.5cm
			]
			
			\draw (0,5)--(0,-12.5);          
			
			\coordinate (S1) at (0, 5);
			\coordinate (1A) at ($(S1)+(-0.5, -0.8)$);
			\coordinate (1B) at ($(1A)+(1, -0.4)$);
			\coordinate (1C) at ($(1B)+(-1, -0.4)$);
			\coordinate (1D) at ($(1C)+(1, -0.4)$);
			
			\draw (1A)-- ++(0.5,0);
			\draw (1B)-- ++(-0.5,0);
			\draw (1C)-- ++(0.5,0);
			\draw (1D)-- ++(-0.5,0);

			\node [S, draw=green5, fill=green5] at (S1) {I};
			\node [anchor= east, align=right] at (S1) {{Section}\quad\,};
			\node [anchor= west, align=left] at (S1) {\quad\,{Introduction}};
			
			\node [R, anchor= east] at (1A) {\textbf{I-A}: Propagating Quantum Microwaves};
			\node [L, anchor= west] at (1B) {\textbf{I-B}: Why Microwaves for Quantum Communication};
			\node [R, anchor= east] at (1C) {\textbf{I-C}: Comparison with Optical Quantum Communication};
			\node [L, anchor= west] at (1D) {\textbf{I-D}: Survey Organization and Taxonomy};

			\coordinate (S2) at ($(1D)+(-0.5, -0.8)$);
			\coordinate (2A) at ($(S2)+(-0.5, -0.8)$);
			\coordinate (2B) at ($(2A)+(1, -0.4)$);
			\coordinate (2C) at ($(2B)+(-1, -0.4)$);
			
			\draw (2A)-- ++(0.5,0);
			\draw (2B)-- ++(-0.5,0);
			\draw (2C)-- ++(0.5,0);
			
			\node [S, draw=green4, fill=green4] at (S2) {II};
			\node [anchor= east, align=right] at (S2) {{Section}\quad\,};
			\node [anchor= west, align=left] at (S2) {\quad\,{QMC Foundations}};
			
			\node [R, anchor= east] at (2A) {\textbf{II-A}: Discrete- and Continuous-Variable Encodings};
			\node [L, anchor= west] at (2B) {\textbf{II-B}: Gaussian States and Continuous Variables};
			\node [R, anchor= east] at (2C) {\textbf{II-C}: Detection and the Quantum Limit};
			
			\coordinate (S3) at ($(2C)+(0.5, -0.8)$);
			\coordinate (3A) at ($(S3)+(-0.5, -0.8)$);
			\coordinate (3B) at ($(3A)+(1, -0.4)$);
			
			\draw (3A)-- ++(0.5,0);
			\draw (3B)-- ++(-0.5,0);

			\node [S, draw=green3, fill=green3] at (S3) {III};
			\node [anchor= east, align=right] at (S3) {{Section}\quad\,};
			\node [anchor= west, align=left] at (S3) {\quad\,{Quantum Microwave}\\ \quad\,{State Generation}};
			
			\node [R, anchor= east] at (3A) {\textbf{III-A}: Generation of Gaussian Microwave Fields};
			\node [L, anchor= west] at (3B) {\textbf{III-B}: Non-Gaussian State Generation in Circuit QED};

			\coordinate (S4) at ($(3B)+(-0.5, -0.8)$);
			\coordinate (4A) at ($(S4)+(-0.5, -0.6)$);
			\coordinate (4B) at ($(4A)+(1, -0.4)$);
			\coordinate (4C) at ($(4B)+(-1, -0.4)$);
			\coordinate (4D) at ($(4C)+(1, -0.4)$);
			\coordinate (4E) at ($(4D)+(-1, -0.4)$);
			\coordinate (4F) at ($(4E)+(1, -0.4)$);
			
			\draw (4A)-- ++(0.5,0);
			\draw (4B)-- ++(-0.5,0);
			\draw (4C)-- ++(0.5,0);
			\draw (4D)-- ++(-0.5,0);
			\draw (4E)-- ++(0.5,0);
			\draw (4F)-- ++(-0.5,0);
			
			\node [S, white, draw=green2, fill=green2] at (S4) {IV};
			\node [anchor= east, align=right] at (S4) {{Section}\quad\,};
			\node [anchor= west, align=left] at (S4) {\quad\,{Quantum Microwave}\\ \quad\,{Resonators and Couplers}}
			;
			
			\node [R, anchor= east] at (4A) {\textbf{IV-A}: Fixed-Frequency versus Tunable Resonators};
			\node [L, anchor= west] at (4B) {\textbf{IV-B}: Transfer Resonators and Tunable Couplers};
			\node [R, anchor= east] at (4C) {\textbf{IV-C}: Impedance and Bandwidth Engineering};
			\node [L, anchor= west] at (4D) {\textbf{IV-D}: Time-Reversed and Shaped Wavepacket Control};
			\node [R, anchor= east] at (4E) {\textbf{IV-E}: Purcell Filters and Impedance Engineering};
			\node [L, anchor= west] at (4F) {\textbf{IV-F}: Multiplexed and Encoded Photon Channels};

			\coordinate (S5) at ($(4F)+(-0.5, -0.8)$);
			\coordinate (5A) at ($(S5)+(-0.5, -0.7)$);
			\coordinate (5B) at ($(5A)+(1, -0.4)$);
			\coordinate (5C) at ($(5B)+(-1, -0.4)$);
			\coordinate (5D) at ($(5C)+(1, -0.4)$);
			\coordinate (5E) at ($(5D)+(-1, -0.4)$);
			\coordinate (5F) at ($(5E)+(1, -0.4)$);
			
			\draw (5A)-- ++(0.5,0);
			\draw (5B)-- ++(-0.5,0);
			\draw (5C)-- ++(0.5,0);
			\draw (5D)-- ++(-0.5,0);
			\draw (5E)-- ++(0.5,0);
			\draw (5F)-- ++(-0.5,0);
			
			\node [S, white, draw=green1, fill=green1] at (S5) {V};
			\node [anchor= east, align=right] at (S5) {{Section}\quad\,};
			\node [anchor= west, align=left] at (S5) {\quad\,{Parametric and}\\ \quad\,{Cryogenic Amplification}};
			
			\node [R, anchor= east] at (5A) {\textbf{V-A}: Quantum Limits on Amplification};
			\node [L, anchor= west] at (5B) {\textbf{V-B}: Resonator-Based JPAs as Quantum-Limited Preamplifiers};
			\node [R, anchor= east] at (5C) {\textbf{V-C}: Traveling-Wave Amplifiers in the Receive Chain};
			\node [L, anchor= west] at (5D) {\textbf{V-D}: Semiconductor Cryogenic Amplifiers};
			\node [R, anchor= east] at (5E) {\textbf{V-E}: Nonreciprocity and Isolation};
			\node [L, anchor= west] at (5F) {\textbf{V-F}: Amplification-Chain Engineering and System Noise Budget};

			\coordinate (S6) at ($(5F)+(-0.5, -0.8)$);
			\coordinate (6A) at ($(S6)+(-0.5, -0.6)$);
			\coordinate (6B) at ($(6A)+(1, -0.4)$);
			\coordinate (6C) at ($(6B)+(-1, -0.6)$);
			\coordinate (6D) at ($(6C)+(1, -0.4)$);
			\coordinate (6E) at ($(6D)+(-1, -0.6)$);
			\coordinate (6F) at ($(6E)+(1, -0.4)$);
			
			\draw (6A)-- ++(0.5,0);
			\draw (6B)-- ++(-0.5,0);
			\draw (6C)-- ++(0.5,0);
			\draw (6D)-- ++(-0.5,0);
			\draw (6E)-- ++(0.5,0);
			\draw (6F)-- ++(-0.5,0);

			\node [S, white, draw=green0, fill=green0] at (S6) {VI};
			\node [anchor= east, align=right] at (S6) {{Section}\quad\,};
			\node [anchor= west, align=left] at (S6) {\quad\,{Cryogenic Infrastructure}};
			
			\node [R, anchor= east] at (6A) {\textbf{VI-A}: Dilution Refrigeration Fundamentals};
			\node [L, anchor= west] at (6B) {\textbf{VI-B}: Wiring, Attenuation, and Thermalization};
			\node [R, anchor= east] at (6C) {\textbf{VI-C}: Radiation and Magnetic Shielding};
			\node [L, anchor= west] at (6D) {\textbf{VI-D}: Thermal Management and Heat-Load Budget};
			\node [R, anchor= east] at (6E) {\textbf{VI-E}: Cryogenic Links Between Refrigerators};
			\node [L, anchor= west] at (6F) {\textbf{VI-F}: Scalability and Cryogenic Data Centers};

			\begin{scope}[xshift=9.3cm]                   
				
				\draw (0,5)--(0,-12.0);                      
				
				\coordinate (S7) at (0, 5);     
				\coordinate (7A) at ($(S7)+(-0.5, -0.8)$);
				\coordinate (7B) at ($(7A)+(1, -0.4)$);
				\coordinate (7C) at ($(7B)+(-1, -0.6)$);
				\coordinate (7D) at ($(7C)+(1, -0.4)$);
				\coordinate (7E) at ($(7D)+(-1, -0.6)$);
				\coordinate (7F) at ($(7E)+(1, -0.4)$);
				
				\draw (7A)-- ++(0.5,0);
				\draw (7B)-- ++(-0.5,0);
				\draw (7C)-- ++(0.5,0);
				\draw (7D)-- ++(-0.5,0);
				\draw (7E)-- ++(0.5,0);
				\draw (7F)-- ++(-0.5,0);

				\node [S, draw=green5, fill=green5] at (S7) {VII};
				\node [anchor= east, align=right] at (S7) {{Section}\quad\,};
				\node [anchor= west, align=left] at (S7) {\quad\,{Quantum Microwave}\\ \quad\,{Transmission and Reception}};
				
				\node [R, anchor= east] at (7A) {\textbf{VII-A}: Guided Channels};
				\node [L, anchor= west] at (7B) {\textbf{VII-B}: Open-Air and Satellite Channels};
				\node [R, anchor= east] at (7C) {\textbf{VII-C}: Channel Models and Link Budgets};
				\node [L, anchor= west] at (7D) {\textbf{VII-D}: Coherent Reception};
				\node [R, anchor= east] at (7E) {\textbf{VII-E}: Microwave Single-Photon Detection and Counting};
				\node [L, anchor= west] at (7F) {\textbf{VII-F}: Emerging Receiver Frontiers};

				\coordinate (S8) at ($(7F)+(-0.5, -1.0)$);
				\coordinate (8A) at ($(S8)+(-0.5, -0.6)$);
				\coordinate (8B) at ($(8A)+(1, -0.4)$);
				\coordinate (8C) at ($(8B)+(-1, -0.6)$);
				\coordinate (8D) at ($(8C)+(1, -0.4)$);
				\coordinate (8E) at ($(8D)+(-1, -0.6)$);
				\coordinate (8F) at ($(8E)+(1, -0.4)$);
				\coordinate (8G) at ($(8F)+(-1, -0.6)$);
				
				\draw (8A)-- ++(0.5,0);
				\draw (8B)-- ++(-0.5,0);
				\draw (8C)-- ++(0.5,0);
				\draw (8D)-- ++(-0.5,0);
				\draw (8E)-- ++(0.5,0);
				\draw (8F)-- ++(-0.5,0);
				\draw (8G)-- ++(0.5,0);			
				
				\node [S, draw=green4, fill=green4] at (S8) {VIII};
				\node [anchor= east, align=right] at (S8) {{Section}\quad\,};
				\node [anchor= west, align=left] at (S8) {\quad\,{QMC Protocols}};
				
				\node [R, anchor= east] at (8A) {\textbf{VIII-A}: Entanglement Distribution};
				\node [L, anchor= west] at (8B) {\textbf{VIII-B}: Entanglement Distillation};
				\node [R, anchor= east] at (8C) {\textbf{VIII-C}: Entanglement Swapping};
				\node [L, anchor= west] at (8D) {\textbf{VIII-D}: Quantum State Transfer and Remote Entanglement of Nodes};
				\node [R, anchor= east] at (8E) {\textbf{VIII-E}: CV Quantum Teleportation};
				\node [L, anchor= west] at (8F) {\textbf{VIII-F}: Microwave CV-QKD};
				\node [R, anchor= east] at (8G) {\textbf{VIII-G}: Comparative Summary};

				\coordinate (S9) at ($(8G)+(0.5, -1.0)$);        
				\coordinate (9A) at ($(S9)+(-0.5, -0.8)$);
				\coordinate (9B) at ($(9A)+(1, -0.4)$);
				\coordinate (9C) at ($(9B)+(-1, -0.6)$);
				\coordinate (9D) at ($(9C)+(1, -0.4)$);
				\coordinate (9E) at ($(9D)+(-1, -0.6)$);
				
				\draw (9A)-- ++(0.5,0);
				\draw (9B)-- ++(-0.5,0);
				\draw (9C)-- ++(0.5,0);
				\draw (9D)-- ++(-0.5,0);
				\draw (9E)-- ++(0.5,0);
				
				\node [S, draw=green3, fill=green3] at (S9) {IX};
				\node [anchor= east, align=right] at (S9) {{Section}\quad\,};
				\node [anchor= west, align=left] at (S9) {\quad\,{QMC Applications}};
				
				\node [R, anchor= east] at (9A) {\textbf{IX-A}: Quantum Interconnects and Distributed Quantum Computing};
				\node [L, anchor= west] at (9B) {\textbf{IX-B}: Quantum Radar and Sensing};
				\node [R, anchor= east] at (9C) {\textbf{IX-C}: Secure Communications};
				\node [L, anchor= west] at (9D) {\textbf{IX-D}: Microwave Quantum Networks};
				\node [R, anchor= east] at (9E) {\textbf{IX-E}: Summary and Technology-Readiness Assessment};

				\coordinate (S10) at ($(9E)+(0.5, -1.0)$);        
				\coordinate (10A) at ($(S10)+(-0.5, -0.6)$);
				\coordinate (10B) at ($(10A)+(1, -0.4)$);
				\coordinate (10C) at ($(10B)+(-1, -0.6)$);
				\coordinate (10D) at ($(10C)+(1, -0.4)$);
				\coordinate (10E) at ($(10D)+(-1, -0.6)$);
				\coordinate (10F) at ($(10E)+(1, -0.4)$);
				\coordinate (10G) at ($(10F)+(-1, -0.6)$);
				
				\draw (10A)-- ++(0.5,0);
				\draw (10B)-- ++(-0.5,0);
				\draw (10C)-- ++(0.5,0);
				\draw (10D)-- ++(-0.5,0);
				\draw (10E)-- ++(0.5,0);
				\draw (10F)-- ++(-0.5,0);
				\draw (10G)-- ++(0.5,0);
				
				\node [S, white, draw=green2, fill=green2] at (S10) {X};
				\node [anchor= east, align=right] at (S10) {{Section}\quad\,};
				\node [anchor= west, align=left] at (S10) {\quad\,{Challenges and Future}\\ \quad\,{Research Directions}};
				
				\node [R, anchor= east] at (10A) {\textbf{X-A}: Thermal Noise};
				\node [L, anchor= west] at (10B) {\textbf{X-B}: Transmission Range};
				\node [R, anchor= east] at (10C) {\textbf{X-C}: Microwave Photodetection Efficiency};
				\node [L, anchor= west] at (10D) {\textbf{X-D}: Quantum Transduction};
				\node [R, anchor= east] at (10E) {\textbf{X-E}: Repeater Architectures};
				\node [L, anchor= west] at (10F) {\textbf{X-F}: Scalability and System Integration};
				\node [R, anchor= east] at (10G) {\textbf{X-G}: Future Research Directions};

				\coordinate (S11) at ($(10G)+(0.5, -1.0)$);      
				
				\node [S, white, draw=red1, fill=red1] at (S11) {XI};
				\node [anchor= east, align=right] at (S11) {{Section}\quad\,};
				\node [anchor= west, align=left] at (S11) {\quad\,{Conclusion}};
				
			\end{scope}                                      
			
		\end{tikzpicture}
	}
	
	\caption{Organization of the survey.}
	\label{fig:3}
\end{figure*}

This survey adopts a layered framework that positions the microwave physical substrate---encompassing state generation, resonators, parametric amplification, cryogenics, and transceivers---beneath the protocol and application layers. In this framework, the microwave-frequency quantum state is engineered as a true communication channel rather than a temporary hardware stage awaiting optical conversion. This layered structure comprises the following.

\begin{enumerate}[1)]

\item

\emph{Foundational Layer:}
This layer establishes the mathematical and theoretical bedrock by contrasting \ac{CV} and \ac{DV} architectures. The layer unifies Gaussian state formalism, quadrature representations, thermal noise properties, and the standard quantum limit into a cohesive reference framework underpinning the subsequent layers.

\item

\emph{Physical Layer:}
This layer delivers an exhaustive analysis of the end-to-end hardware pipeline, detailing state generation, resonators, parametric amplification, cryogenics, and guided or open-air transmission. Here, the propagating microwave field is analyzed directly as the primary quantum information carrier, shifting away from the conventional view of microwaves as a localized \ac{DV} stepping stone awaiting optical transduction.

\item

\emph{Protocol Layer:}
This layer synthesizes the link- and protocol-level frameworks engineered atop the physical substrate, specifically focusing on entanglement distribution, \ac{CV} teleportation, and \ac{CVQKD}. These mechanisms are evaluated through performance metrics directly shaped by the physical-layer constraints.

\item

\emph{Application Layer:}
This layer bridges operational protocols to practical deployment by mapping them across four key domains: quantum interconnects, radar and sensing, secure communications, and quantum networks. Each domain is critically assessed against its distinct performance demands and current technological readiness.

\item

\emph{Cross-Layer Challenges:}
This layer consolidates systemic bottlenecks that span the entire architecture---thermal noise, transmission limits, detection efficiencies, quantum transduction, repeater designs, and scalability---tracing how individual layers compound these hurdles and charting critical trajectories for future research.

\end{enumerate}

The remainder of this survey follows the layered taxonomy outlined above, with the resulting section organization shown in Fig.~\ref{fig:3}. Section~\ref{sec:2} establishes the conceptual and mathematical foundations, contrasting the \ac{CV} and \ac{DV} regimes. The next five sections unpack the complete physical layer stack: Section~\ref{sec:3} reviews on-chip quantum microwave state generation; Section~\ref{sec:4} examines the resonators and coupling structures used to confine and manipulate these fields; Section~\ref{sec:5} details the parametric and cryogenic amplification techniques critical for signal preservation; and Section~\ref{sec:6} outlines the essential cryogenic infrastructure required to sustain millikelvin operational environments. Completing this physical foundation, Section~\ref{sec:7} characterizes the link transmission channels and receiver-side detection chains. Following this hardware and channel framework, Section~\ref{sec:8} transitions to the protocol layer. Section~\ref{sec:9} maps these collective capabilities onto concrete application domains. Finally, Section~\ref{sec:10} synthesizes the cross-cutting challenges and charts future research directions, and Section~\ref{sec:11} concludes the survey.


\section{\ac{QMC} Foundations}
\label{sec:2}

The theoretical foundation of \ac{QMC} is established upon \ac{CV} quantum information, a framework that remains independent of the specific physical platform. The identical mathematical formalism---encompassing quadratures, Gaussian states, and the underlying Fock-space structure---describes any bosonic field, irrespective of whether the information carrier is a microwave photon propagating in a waveguide or an optical photon propagating in free space or fiber~\cite{CZG:23:QST}. Since both systems constitute quantized harmonic-oscillator modes governed by the same canonical commutation relations, they admit the same Gaussian-state description developed in this section~\cite{V:02:FdP,BV:05:RMP,WHT:07:PR,UAA:26:RMP,WPG:12:RMP}. Therefore, \ac{QMC} shares its core theoretical mechanisms with optical \ac{CV} quantum communication, and the formalism introduced below applies to either platform without modification.
The primary distinctions between the two platforms lie in their physical implementation. First, microwave systems typically utilize parametric amplifiers, such as the \ac{JPA}, for squeezing and entanglement generation, whereas optical systems rely on optical squeezers~\cite{YIW:08:APL,ZMD:13:NJP,MOH:15:Sci,UKK:24:Front_Phys,YAM:20:NP}. Second, as discussed in Sections~\ref{sec:1:C} and~\ref{sec:2:B}, microwave systems operate in a thermal-noise regime that is significantly more severe than that of optical frequencies. These platform-specific characteristics are treated as specializations within the shared \ac{CV} framework, rather than deviations from it.

\subsection{Discrete- and Continuous-Variable Encodings}
\label{sec:2:A}
From a communication-systems perspective, \ac{DV} and \ac{CV} encodings originate from a common idea. Both encode information onto the quantum states of a physical carrier~\cite{D:22:IEEE_O_ACC,MLS:24:PRA,UAA:26:RMP}. However, the choice between them is not merely a matter of labeling. Rather, this choice leads to fundamentally different architectural paradigms and engineering constraints. In particular, it changes the underlying Hilbert-space structure, the set of available operations, and the noise model. In turn, these differences determine which protocols can practically approach the channel capacity~\cite{HSH:99:PRA,LFU:17:PRA,KGW:24:QJ,AMP:26:BJP}. Note, however, that this capacity itself is a fixed property of the physical channel, not of the encoding choice. In this regard, the situation is similar to classical communications, where choosing \ac{PCM} instead of analog \ac{FM} changes much more than just the waveform.

The distinction is most concretely seen at the receiver. In \ac{DV} quantum information, a qubit (or qudit) exists in a finite-dimensional Hilbert space. Observables such as photon number produce discrete measurement outcomes: a click, a count, an integer---closer in spirit to a Geiger counter than to a communications receiver~\cite{HOS:14:JPA,SSM:14:JOSAB}. In \ac{CV} quantum information, on the other hand, information is encoded in the quadratures $x$ and $p$ of a bosonic mode such as a propagating microwave field. These quantities are related to the complex field amplitude by $\alpha = \lrA{x+ \imU p}/2$ where $\imU=\sqrt{-1}$, under the normalization fixed in Section~\ref{sec:2:B}~\cite{ALS:10:LPR,FT:20:RMP,FKR:23:PRA}. 
Throughout, we distinguish the quadrature operators $\M{x}$ and $\M{p}$,
which act on the bosonic mode and satisfy the canonical commutation relation, from their measured or mean values $x = \exval{\M{x}}$ and $p = \exval{\M{p}}$,\footnote{In this survey, $\exval{\M{A}}$ denotes the quantum expectation value of an operator $\M{A}$ in the relevant state; for the outcome of a measurement, modeled as a random variable $\RV{X}$, this coincides with the statistical expectation $\exval{\RV{X}} = \EX{\RV{X}}$.}
which are the real-valued coordinates of the constellation point in the \ac{IQ} plane.
Encoding a symbol in \ac{CV} quantum communication is therefore, in essence, placing a constellation point in the \ac{IQ} plane, much as in \ac{QAM}.
This state space is infinite-dimensional in the same sense already familiar from classical signal representation. Just as an arbitrary finite-energy waveform may require an unbounded number of orthonormal basis functions in a Karhunen--Lo\`eve or Gram--Schmidt expansion, a bosonic mode is spanned by the Fock basis $\{\ket{n}\}_{n=0}^{\infty}$, with no upper bound on the photon number $n$. Only now, the expansion coefficients are quantum amplitudes rather than classical ones~\cite{ANV:15:NPh,SBV:25:AQT}.

The corresponding measurement, homodyne or heterodyne detection, reuses the same \ac{LO}-and-mixer front end already found in coherent microwave receivers. A homodyne measurement recovers a single quadrature as a continuous-valued sample, directly analogous to an \ac{ADC} sample~\cite{LLX:21:PRXQ}. A heterodyne measurement, in contrast, recovers both quadratures simultaneously, at the cost of additional noise, mirroring the trade-off familiar from image-reject mixing~\cite{GAC:24:PRL,SER:24:PRL}. This compatibility is, in fact, a large part of the practical appeal of \ac{CV} quantum communication. Unlike \ac{DV} schemes, which typically require single-photon-counting hardware and, in many implementations, cryogenic operation, \ac{CV} protocols can be built almost entirely from components already deployed in standard coherent microwave transceivers. What changes at the quantum level, however, is not the receiver architecture but the noise floor. Even in the complete absence of classical noise, the vacuum itself imposes an irreducible fluctuation on every quadrature measurement, a point developed formally in Section~\ref{sec:2:C}.

This practical appeal carries directly over to the microwave regime, where \ac{CV} encoding is likewise the natural choice. This is because these traveling modes are quantum harmonic oscillators. Their fundamental observables---field quadratures such as amplitude and phase---are continuous and directly measurable with homodyne techniques. In contrast, single-photon detection remains technically difficult at microwave frequencies~\cite{RGS:09:PRL,HMS:09:PRA,RGC:18:PRL,PWP:24:PRXQ,BTP:24:PRAp,MSS:25:arXiv}. Superconducting circuits, moreover, efficiently generate Gaussian states, including squeezed, entangled, and displaced states. They also implement \ac{CV} gates that act directly on these quadratures. In addition, realistic microwave links are well described as Gaussian bosonic channels. For these reasons, encoding information in continuous variables matches both the underlying physics of the carrier and the practical strengths of existing microwave hardware and transmission models.

\subsection{Gaussian States and Continuous Variables}
\label{sec:2:B}

As previously discussed, \ac{CV} quantum information is built on observables with a continuous spectrum, where the quadrature amplitudes $\M{x}$ and $\M{p}$ of a bosonic mode are usually chosen. These two quadratures obey the canonical commutation relation $\lrB{\M{x},\M{p}} = 2\imU$, where $\lrB{\M{A},\M{B}} = \M{A}\M{B} - \M{B}\M{A}$ denotes the commutator of two operators. Within this framework, Gaussian states are those whose quasi-probability distribution (commonly known as the Wigner function) is a Gaussian distribution over phase space \cite{V:02:FdP,BV:05:RMP,WHT:07:PR,WPG:12:RMP,UAA:26:RMP}. As a result, any Gaussian state can be described completely by its first and second statistical moments: the first moments correspond to the vector of mean quadrature values, while the second moments correspond to the covariance matrix that collects the quadrature variances and correlations.
For an $M$-mode system, this property reduces an otherwise infinite-dimensional description to just $2M$ first moments and a $2M\times2M$ covariance matrix. This simplification makes Gaussian states analytically tractable while still encompassing the most experimentally accessible states of the field. The vacuum, thermal, coherent, and squeezed states introduced below are all Gaussian, distinguished from one another only by where each state's distribution sits in phase space and by the shape of its covariance.

Beyond mathematical convenience, Gaussian states are also a practical choice for experimental realization and manipulation. The states themselves can be prepared deterministically, and the Gaussian operations, which are generated by Hamiltonians at most quadratic in the mode operators and map Gaussian states onto other Gaussian states, correspond precisely to the passive and active linear components such as beam-splitter-like couplings, phase shifters, displacements, squeezers, and homodyne detection \cite{GC:02:PRA, OPA:06:PRA, vWG:07:PRA, M:11:PRA, CC:18:PRA}. 

\subsubsection{Vacuum and Thermal States}

The vacuum state acts as the field's ground state and as the reference against which all quadrature noise is measured. In the phase space spanned by the conjugate quadratures $\M{x}$ and $\M{p}$, it is a zero-mean Gaussian state whose Wigner function is a symmetric, isotropic distribution centered at the origin, with a covariance matrix equal to the identity (in this work, we adopt the unit-variance normalization, in which the vacuum variance is $1$ in each quadrature.
The vacuum saturates the Heisenberg uncertainty relation, distributing the minimum allowed uncertainty equally between the two quadratures; therefore, it is also referred to as a pure, minimum-uncertainty state. The vacuum fluctuation defines the noise floor of homodyne and heterodyne detection and serves as the calibration reference for characterizing squeezing, added noise, and channel performance throughout the \ac{CV} communication framework.

\textls[-1]{The thermal state generalizes the vacuum to nonzero temperature. This state, however, remains Gaussian, differing only in that its quadrature variance is inflated to $2\bar{n} + 1$, where
\begin{equation}
\bar{n} = \frac{1}{\exp\lrb{\hbar\omega/\lra{k_\mathrm{B}T}} - 1}
\label{eq:mean_thermal}
\end{equation}
is the mean thermal photon number given by Bose--Einstein statistics. Here, $\hbar$ is the reduced Planck constant, $\omega$ is the angular frequency of the mode, $k_\mathrm{B}$ is the Boltzmann constant, and $T$ is the temperature of the environment; the product $\hbar\omega$ thus represents the energy of a single photon, while $k_\mathrm{B} T$ characterizes the available thermal energy. In this sense, the vacuum is simply the zero-temperature limit of the thermal state. This distinction carries particular weight in the microwave domain. Since microwave photons have energies up to five orders of magnitude below those of their optical counterparts, the ratio $\hbar\omega/\lrA{k_\mathrm{B} T}$ is correspondingly small, placing microwave modes in the regime $\hbar\omega \lesssim k_\mathrm{B} T$ where the thermal energy is comparable to or exceeds the photon energy. In this regime, the exponential in $\bar{n}$ approaches unity and the mean occupation grows large, so that thermal noise is substantial at room temperature and remains non-negligible even at the cryogenic temperatures of a dilution refrigerator. Managing this residual thermal noise is therefore a central challenge for \ac{QMC}.}

\subsubsection{Coherent States}
\textls[-1]{The coherent state is obtained by applying the displacement operator to the vacuum, $\M{D}\lrA{\alpha}\ket{0} = \ket{\alpha}$, thus displacing the vacuum to an arbitrary point in phase space. The displacement operator is defined as
$\M{D}\lrA{\alpha} = \exp\,\lra{\alpha \M{a}^\dagger - \alpha^\ast\M{a}}$, where $\M{a}$ and $\M{a}^\dagger$ are the annihilation and creation operators of the bosonic mode, satisfying $\lrb{\M{a},\M{a}^\dagger}=1$, with $\M{x} = \M{a}+\M{a}^\dagger$ and $\M{p} = -\imU\lra{\M{a}-\M{a}^\dagger}$, and the superscripts $\ast$ and $\dagger$ denote the complex conjugate and Hermitian conjugate, respectively.
The complex amplitude $\alpha$ sets the mean values of the two quadratures as $\exval{\M{x}} = 2\re\lrA{\alpha}$ and $\exval{\M{p}} = 2 \im\lrA{\alpha}$.
The displacement only translates the Wigner function without deforming it, which allows the coherent state to retain the vacuum's covariance. In that sense, the coherent state is still a minimum-uncertainty Gaussian state whose noise is isotropic and equal to the vacuum level in both quadratures. Thus, the coherent state differs from the vacuum only in its nonzero mean. This combination of a tunable, classical-like amplitude and vacuum-limited noise makes the coherent state a natural carrier for \ac{CV} quantum communication, where information is encoded by modulating $\alpha$, that is, by shifting the position of the noise blob in phase space. Coherent-state encoding is currently one of the most experimentally mature \ac{CV} quantum communication protocols~\cite{TFF:11:PRL, AL:14:PRA, PLB:25:Nat, SPD:25:NPJ_QI, ZWJ:26:Nat}, as it requires neither entanglement nor nonclassical resources at the transmitter.}

\subsubsection{Squeezed States}
\textls[-1]{Whereas the coherent state moves the vacuum blob without changing its shape, the squeezed state deforms it. The isotropic vacuum uncertainty is redistributed unequally between the two quadratures, reducing the noise of one quadrature below the vacuum level at the cost of increasing the noise of its conjugate. Under the unit-variance normalization, the two quadrature variances become $e^{-2r}$ and $e^{2r}$, where $r$ is the squeezing parameter, such that their product
remains at the vacuum value. By driving the noise of one quadrature below the vacuum level, the squeezed state enables a measurement precision in
the squeezed quadrature unattainable with classical or coherent-state resources. Furthermore, once two squeezed modes are combined, a \ac{TMS} state can be generated. In the microwave regime, squeezing is performed by the \ac{JPA}, whose parametric interaction reduces the fluctuations of a selected quadrature below the vacuum level and provides a practical route to nonclassical microwave fields \cite{EBL:11:PRL, FPL:18:SR, ERP:22:PRL, QGP:23:NPh}.}

\subsubsection{Two-Mode Squeezed (Entangled) States}
The \ac{TMS} state is generated by combining, at a balanced beam splitter, two single-mode squeezed states of equal squeezing magnitude along mutually orthogonal quadratures (i.e., one in amplitude and the other in phase). The product of this combination is a pair of correlated modes that form the canonical Gaussian entangled state, satisfying
\begin{equation}
\bigl\langle \left(\M{x}_1 - \M{x}_2\right)^2\bigr\rangle
= 
\bigl\langle \left(\M{p}_1 + \M{p}_2\right)^2\bigr\rangle
= 2e^{-2r}.
\end{equation}
\textls[-1]{Both variances start at the vacuum-noise level of 2 for $r=0$, fall below it for any $r>0$, and vanish as $r \to \infty$, corresponding to perfect correlation. Since the strength of the entanglement is set directly by the squeezing parameter $r$, generating strong \ac{CV} entanglement is equivalent to applying strong squeezing to both vacuum states in the pair. These two combinations, $\M{x}_1 - \M{x}_2$ and $\M{p}_1 + \M{p}_2$, commute and can therefore be sharpened simultaneously, with no uncertainty relation preventing their joint suppression. In the microwave regime, \ac{TMS} states can be produced directly on-chip by a \ac{JPA} operated as a nondegenerate amplifier \cite{EBL:11:PRL, FPL:18:SR, ERP:22:PRL, PPV:22:PRAp, QGP:23:NPh, VLM:26:PRB}, which distributes entanglement across two modes and provides the entangled source for \ac{QMC}.}

In isolation, each mode of the \ac{TMS} state carries no local structure of its own. Tracing out one mode leaves the other in a zero-mean, isotropic Gaussian state whose variance is inflated to $2\sinh^2 r + 1 = \cosh 2r$---that is, a thermal state of mean occupation $\sinh^2 r$. The more strongly the two modes are entangled, the more thermal each mode appears once its partner is traced out.

\subsection{Detection and the Quantum Limit}
\label{sec:2:C}

Sections~\ref{sec:2:A} and \ref{sec:2:B} establish two ingredients: the physical receiver front-ends used in \ac{CV} quantum communication, and the vacuum fluctuation that sets their irreducible noise floor. These two ingredients now separate into two distinct questions, familiar from classical receiver design. The first is a question of engineering. Given a specific receiver architecture, such as homodyne or heterodyne detection, what noise floor does it achieve? The second is a question of fundamental limits. Regardless of which measurement is built, what is the best that any physically realizable measurement could achieve? The first question is answered by the \ac{SQL}~\cite{GLM:04:Sci,SSB:14:Sci,HZL:24:APRev}. The second, for the task of discriminating between symbols, is answered by the Helstrom bound~\cite{H:69:JSP,CKS:25:PRA,WCS:25:arXiv,CMC:25:QCNC}. As in classical communications, where the achieved \ac{SNR} at a specific receiver is one thing and the channel capacity is another, these two limits do not coincide. The gap between them is where receiver design does its work.

\subsubsection{Homodyne and Heterodyne Detection}

\textls[-1]{Recall from Section~\ref{sec:2:A} that homodyne detection recovers a single quadrature as a continuous-valued outcome. Heterodyne detection, in contrast, recovers both quadratures simultaneously. This distinction has a direct physical origin. Since $\M{x}$ and $\M{p}$ do not commute, no single measurement can access both with the precision available to each individually. Heterodyne detection circumvents this restriction not by violating the uncertainty relation, but by mixing the signal mode with an ancillary vacuum mode at a beam splitter, in the same manner encountered for the \ac{TMS} state in Section~\ref{sec:2:B}~\cite{OCR:23:Opt_Exp,NDH:25:NPJ_QI,PGB:26:AdvPhot}. The two output ports of this beam splitter then allow the two quadratures to be extracted separately. However, since the ancillary mode is itself in the vacuum state and is not further measured, its fluctuation is unavoidably added to the outcome. Under the unit-variance normalization, this vacuum fluctuation contributes exactly one additional unit of vacuum variance. As a result, heterodyne detection reports both quadratures at twice the noise level of a homodyne measurement of either quadrature alone~\cite{SER:24:PRL,FPG:25:OpticaQ2,NGK:26:arXiv}.}

\textls[-1]{This tradeoff carries over directly to \ac{QI}, where homodyne and heterodyne detection appear in two roles. Coherent-state homodyne detection is the strongest classical strategy when the returned phase is stable or known in advance, while heterodyne detection is preferred against phase-rotating targets, where both quadratures must be retained to maximize the \ac{SNR}~\cite{BPV:20:SA}. The two measurements also serve as the linear building blocks of recently developed practical \ac{QI} receivers. For example, the double-homodyne receiver recovers the signal-idler cross-correlation from the mean-square quadratures at the two output ports of a balanced beam splitter~\cite{JLI:21:PRR}, the hetero-homodyne receiver returns the heterodyne measurement outcome and uses it to condition a homodyne measurement of the idler~\cite{RZS:23:PRAp}, and the correlation-to-displacement module uses heterodyne detection of the noisy outcome to convert the weak correlation into coherent displacement of the idler field~\cite{ASL:23:PRAp}.}

\subsubsection{The Standard Quantum Limit}

\textls[-2]{The \ac{SQL}, also referred to as the shot-noise limit, is the noise floor achieved by these standard receivers when the input is restricted to coherent states~\cite{Z:24:PRL,JXK:24:Sci,YMT:25:PRL}. A homodyne measurement of a coherent state saturates the \ac{SQL} directly, recovering the single quadrature at the vacuum-limited unit variance. A heterodyne measurement, by the mechanism above, reports both quadratures at twice this variance. Crucially, the \ac{SQL} is a limit on coherent-state detection, not on quantum mechanics itself. The squeezed states of {Section}~\ref{sec:2:B} are constructed precisely to violate it, reducing the variance of one quadrature below the unit vacuum variance at the expense of its conjugate. Homodyne detection of a squeezed state along its squeezed quadrature therefore operates below the \ac{SQL}. This example illustrates that the limit reflects a choice of resource---namely, coherent light---rather than an absolute barrier.}

\begin{table*}[t!]
\begin{center}
\caption{
Quantum microwave state generation
}
\label{tab:1}
\begin{tabular}{llll M{0.14}}
\toprule

Class
& Method
& Benchmark
& Limitation
& Reference \\

\midrule
\midrule

\multirow{14}{*}{\makecell[l]{Gaussian}}
& \makecell[l]{JPA\\ (resonator)}
& \makecell[l]{High-purity squeezing; in-place flux\\
  tunability; single- or two-mode operation}
& \makecell[l]{Gain, bandwidth, and dynamic range\\
  coupled by resonance; Kerr-limited saturation}
& \cite{BTV:17:PRAp, KWD:23:PRAp, BOR:24:NPJ_QI} \\

\cmidrule{2-5}

& \makecell[l]{JPC (two-\\resonator, JRM)}
& \makecell[l]{TWM on two physically separate\\
  ports; no pump detuning or beam\\ splitter required}
& \makecell[l]{Resonant bandwidth ceiling;\\ added
  pump-port and ring-bias complexity}
& \cite{BSM:10:Nat, FRP:15:PRL, BPV:20:SA} \\

\cmidrule{2-5}

& J-TWPA
& \makecell[l]{GHz-scale bandwidth; $-11$\,dB
  single-mode\\ and $-7$\,dB two-mode squeezing}
& \makecell[l]{Distributed dielectric loss caps
  squeezing;\\ pump-adjacent gain gap}
& \cite{QGP:23:NPh, GKG:25:PRAp, B:26:PRAp} \\

\cmidrule{2-5}

& KI-TWPA
& \makecell[l]{Octave-spanning bandwidth; $>25$\,dB
  gain;\\ added noise $\approx 0.27$\,quanta}
& \makecell[l]{Loss from long lines;\\ gain ripple}
& \cite{MAV:22:PRAp, FSS:24:APLQ, M:26:PRAp} \\

\cmidrule{2-5}

& DCE
& \makecell[l]{Seedless, cavity-free two-mode\\
  squeezing from the vacuum}
& \makecell[l]{Weak correlations; thermal fragility\\
  restricts operation to millikelvin}
& \cite{WJP:11:Nat, JJW:13:PRA, BPR:14:PRA} \\

\cmidrule{2-5}

& \makecell[l]{DC-biased\\ Josephson}
& \makecell[l]{Kerr-free scaling to high entanglement\\
  brightness; THz-extensible}
& \makecell[l]{Low-frequency bias-voltage noise}
& \cite{RPD:19:PRL, PMD:21:PRX, SMG:25:PRAp} \\

\midrule

\multirow{3}{*}{\makecell[l]{Non-\\Gaussian}}
& \makecell[l]{Pulsed circuit\\ QED}
& \makecell[l]{Deterministic single-photon emission;\\
  arbitrary temporal shaping; 99\% efficiency}
& \makecell[l]{Reset-time dead time;\\ carrier and
  local-oscillator leakage}
& \cite{HSG:07:Nat, PHE:14:PRX, LBB:21:NPJ_QI} \\

\cmidrule{2-5}

& \makecell[l]{CW-driven\\ circuit QED}
& \makecell[l]{Always-on Wigner-negative stream;\\
  logarithmic negativity $>0.08$}
& \makecell[l]{Non-Gaussianity carved by
  post-detection\\ filtering; bias-power sensitivity}
& \cite{QSJ:18:PRL, LSQ:21:PRL, SJQ:21:PRR} \\

\bottomrule
\end{tabular}
\end{center}
\end{table*}


\subsubsection{The Helstrom Bound and the Limit of Decision}

\textls[-1]{The \ac{SQL} concerns the precision of estimating a continuous quantity. In a communication system, however, the relevant question is usually one of decision: given a received state, which of a finite set of symbols was transmitted? This decision problem is a hypothesis-testing problem. The transition from estimation to decision therefore requires a separate quantum limit~\cite{H:68:IEEE_J_IT,H:69:JSP,M:24:arXiv}. Consider two candidate states $\ket{\psi_0}$ and $\ket{\psi_1}$ sent with prior probabilities $q_0$ and $q_1$. 
The minimum achievable error probability over any physically realizable measurement is then set by the Helstrom bound, with correct-decision probability
\begin{equation}
\Prob{\mathrm{correct}} 
= 
\frac{1}{2}
\lrA{1+\sqrt{1-4q_0q_1 \size{\!\braket{\psi_0|\psi_1}\!}^2}}.
\end{equation}
 
This bound plays, for the task of decision, the same role that the channel capacity plays for the task of coding~\cite{HK:74:IEEE_J_IT,CFG:22:Entropy}. It is not achieved by any particular receiver, but rather defines the target that receiver design seeks to approach.}

\textls[-1]{Standard receivers do not, in general, reach this target. Direct, homodyne, and heterodyne detection of coherent-state symbols each yield an error probability strictly above the Helstrom bound. Closing this gap requires receivers purpose-built for discrimination rather than for quadrature estimation, such as photon-counting receivers with displacement and feedback~\cite{CMG:07:Nat,DB:22:NPJ_QI,CKS:25:PRA}, which approach the Helstrom bound for coherent-state symbols in a manner analogous to how coding gain closes the distance to Shannon capacity in classical systems.}

\section{Quantum Microwave State Generation}
\label{sec:3}

\textls[0]{Every protocol discussed in later sections of this survey ultimately depends on the availability of nonclassical microwave light. Entanglement distribution, teleportation, and \ac{CV}-\ac{QKD} all require a physical source capable of producing squeezed, entangled, or otherwise nonclassical states at microwave frequencies. This section surveys the superconducting-circuit techniques developed for this purpose. Two broad classes of resource states are considered. The first class comprises Gaussian states, including squeezed, entangled, and displaced states, generated through parametric processes that are quadratic in the field operators. The second class comprises non-Gaussian states, which are required for tasks such as entanglement distillation and universal quantum computation, and which instead rely on the intrinsic nonlinearity of superconducting qubits. Table~\ref{tab:1} outlines a comparison of quantum microwave state generation methods, focusing on their principles, performance benchmarks, and key limitations.}

\subsection{Generation of Gaussian Microwave Fields}
\label{sec:3:1}

Gaussian states form the primary resource for \ac{CV}-\ac{QMC}. Squeezed, entangled, and displaced states are all Gaussian, and each can be generated through parametric processes native to superconducting circuits. Unlike the non-Gaussian sources discussed in Section~\ref{sec:3:2}, these Gaussian sources rely on interactions that are quadratic in the field operators. This quadratic structure is what keeps the generated states within the Gaussian class. This subsection surveys four device families that generate Gaussian microwave light. Resonator-based \acp{JPA} offer the most mature and widely deployed architecture. \Acp{TWPA} trade circuit simplicity for broader bandwidth and higher dynamic range. The \ac{DCE} generates entanglement directly from the quantum vacuum through boundary modulation, without requiring an external seed field. \Ac{DC}-biased Josephson sources instead exploit inelastic Cooper-pair tunneling as the underlying parametric mechanism. Each approach is examined in turn, with attention to the physical mechanism, achievable performance, and the trade-offs that govern practical deployment.

\subsubsection{Resonator-Based \acp{JPA}}

\begin{figure*}[t!]	
\centering
\includegraphics[width=0.98\textwidth]{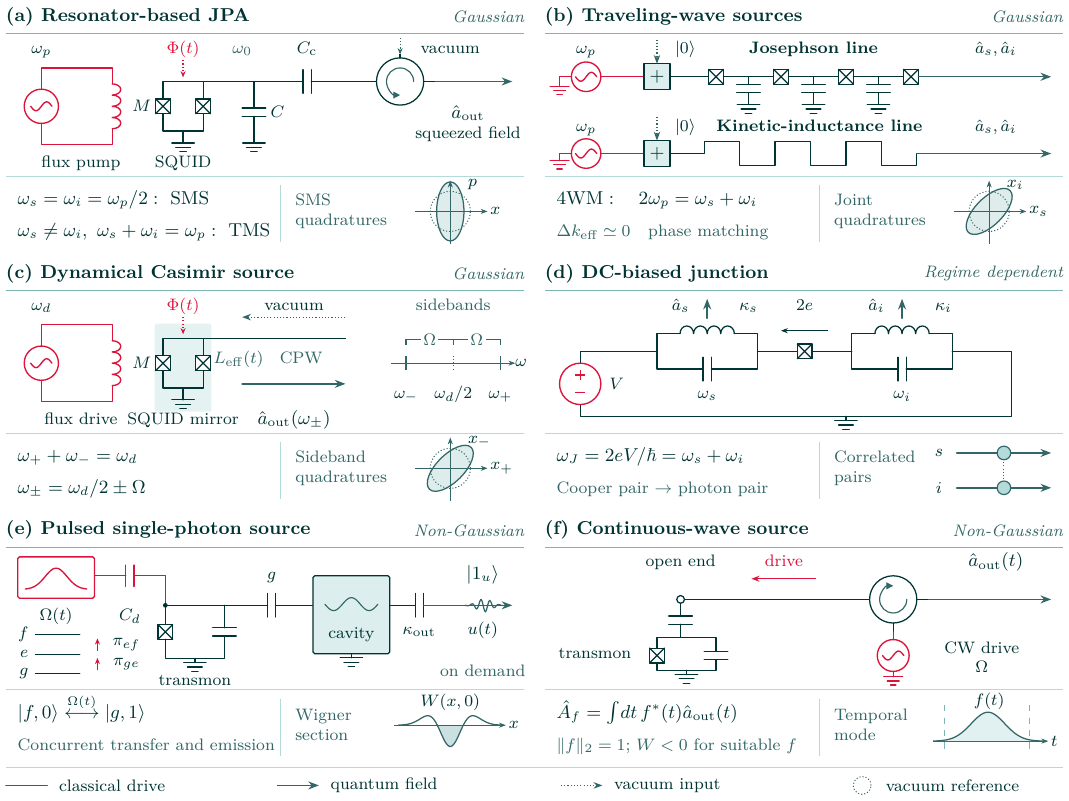}
\caption{Quantum microwave sources: (a) resonator-based JPA, (b) traveling-wave sources, (c) dynamical Casimir source, (d) DC-biased junction, (e) pulsed
  single-photon source, and (f) continuous-wave source.}
\label{fig:4}
\end{figure*}

\textls[-1]{A \ac{JPA} is a superconducting nonlinear microwave device based on Josephson junctions embedded in a resonant circuit. Its nonlinear, dissipationless inductance is modulated by a strong microwave pump. When used as an amplifier, the \ac{JPA} operates by parametrically transferring energy from the pump to a weak input signal, increasing the signal amplitude in the process while maintaining the added noise at the quantum limit (see Fig.~\ref{fig:4}(a)).
There are two regimes that determine the characteristics of the output of the \ac{JPA}: in the degenerate case, the pump frequency is chosen to be twice the resonance frequency of a single microwave mode; in the non-degenerate case, the pump frequency is set equal to the sum of two distinct microwave mode frequencies. For the degenerate regime, the pump energy is converted into pairs of photons at half the pump frequency, both occupying the same resonant mode. The generated field exhibits single-mode squeezing, where the noise of one quadrature is reduced at the cost of increasing the noise of its conjugate quadrature. In contrast, for the non-degenerate regime, the parametric interaction produces correlated photon pairs, known as the signal and the idler. In this regime, the \ac{JPA} acts as a source of \ac{TMS} microwave radiation.}

\textls[-1]{The generation of the squeezed microwave field by the \ac{JPA} can be described by the following Hamiltonian operator: 
\begin{equation}
    \M{\mathcal{H}}_\mathrm{m}/\hbar = \Delta\M{a}^{\dagger}\M{a} + \frac{\chi}{2} \lrA{\M{a}^{\dagger 2} + \M{a}^{2}}
\label{eq:dpa}
\end{equation}
where $\Delta$ is the detuning between the signal and half the pump, $\chi$ is set by the pump strength, and the term $\M{a}^{\dagger 2} + \M{a}^{2}$ represents the pairwise creation and annihilation of photons, which squeezes the field.
The amount of squeezing achievable is capped by the Josephson nonlinearity. The full junction potential adds higher-order corrections beyond~\eqref{eq:dpa}---mainly a Kerr term---that limit the attainable squeezing, degrade measurement efficiency, and distort the output away from a clean Gaussian state \cite{EW:14:EPJ,BTV:17:PRAp, ZWT:23:Superc_ST}.}

A separate ceiling comes from ordinary internal dissipation, such as the loss due to dielectric interfaces and other microscopic channels unrelated to the Josephson nonlinearity itself. This dissipation limits both the maximum squeezing level and the purity of the resulting state~\cite{MCM:05:PRL, WAG:15:APL, BOR:24:NPJ_QI, ZGH:24:PRX, MSG:25:AIP_Adv}. 
Unlike the Kerr limit, this ceiling is set by fabrication and materials quality. Recent improvements in surface treatment and junction fabrication have pushed the internal quality factor high enough to generate squeezed states with high purity~\cite{WYL:22:Nat_Mat, BOR:24:NPJ_QI, HHY:25:PRB, MSG:25:AIP_Adv}.
The resonant enhancement that makes the JPA's squeezing possible is also what caps its bandwidth~\cite{YIW:08:APL, CDG:10:RMP}. For a single-pole resonator, gain and bandwidth are locked together, such that any increase in gain narrows the usable band proportionally. One way around this coupling is to broaden the match between the resonator and the line: instead of matching at just one frequency, 
extra capacitors and inductors are added to create several coupled resonances rather than one, spreading the high-gain response over a wider band~\cite{MWB:14:APL, NA:22:PRXQ, KWD:23:PRAp, QNL:24:PRR, PHP:25:APL}.

Dynamic range has the same root cause as the squeezing limit: as more photons build up in the resonator, the Josephson nonlinearity pulls the resonance off frequency, causing the gain to drop~\cite{BTV:17:PRAp,PDM:19:PRAp}. The remedy is to spread the nonlinearity across an array of junctions or \acp{SQUID}, whereby each one sees a smaller share of the nonlinear response. 
\ac{SQUID}-array resonators have reached noticeably higher dynamic range than single-junction designs at the same gain~\cite{PDM:19:PRAp,KWD:23:PRAp, WOS:23:APL, KIv:26:arXiv}. The same principle applies to devices built around a ring of junctions instead of a single loop. By biasing the ring at a point where the leading nonlinear terms cancel, and further diluting the nonlinearity with extra linear inductance, it is possible to 
push the saturation power even higher~\cite{CLL:20:PRA,LCH:20:PRA,ASC:26:PRXQ}. 

\textls[-1]{The design of the resonator-based \ac{JPA} is simple and mature: one nonlinear element in one resonator, tunable in place with an external flux. As discussed earlier, sufficiently clean fabrication can now produce squeezed states of high purity~\cite{WYL:22:Nat_Mat, BOR:24:NPJ_QI, HHY:25:PRB, MSG:25:AIP_Adv}, matching networks widen the bandwidth without touching the saturation power \cite{MWB:14:APL, NA:22:PRXQ, KWD:23:PRAp, QNL:24:PRR, PHP:25:APL}, and diluting the nonlinearity across an array~\cite{PDM:19:PRAp,KWD:23:PRAp, WOS:23:APL, KIv:26:arXiv} or a ring~\cite{CLL:20:PRA,LCH:20:PRA,ASC:26:PRXQ} of junctions raises the saturation power largely on its own. 
However, none of these improvements escapes the basic constraint of a resonator. Since the signal circulates many times before leaving, gain, bandwidth, and dynamic range stay coupled, thereby improving one usually means added complexity rather than improving all three at once~\cite{MOH:15:Sci, ERP:21:APL}.}

\textls[-1]{Beyond amplification and squeezing, a resonator-based \ac{JPA} can also generate entanglement directly, in two general ways.
The first route detunes the pump away from twice the resonator frequency, splitting the down-converted photon pairs onto two distinct frequencies within the same mode~\cite{EBL:11:PRL, ESM:14:PRL}. The second route instead keeps the pump degenerate, producing an ordinary single-mode squeezed vacuum, and combines it with an ordinary vacuum input on a microwave beam splitter to produce two entangled outputs on separate ports, at the same frequency~\cite{MDD:12:PRL, FPL:18:SR}.
A related but architecturally distinct device replaces the single resonator with two separate resonators, one for the signal and one for the idler, coupled through a shared nonlinear ring of four Josephson junctions, known as a \ac{JRM}. Since the ring geometry breaks inversion symmetry, the interaction proceeds through \ac{TWM}, with the pump driving a nonresonant common mode at the sum frequency of the signal and idler resonators. The signal and idler are then generated directly on two separate physical ports, without requiring any additional pump detuning or a beam splitter~\cite{BSM:10:Nat, FRP:15:PRL, BPV:20:SA, ASJ:25:PRX}. This two-resonator device, sometimes called a \ac{JPC}, is a distinct device family from the single-resonator \ac{JPA}.}

\subsubsection{Traveling-Wave Parametric Amplifiers}

While a resonator-based \ac{JPA} offers quantum-limited noise, its resonant cavity structure fundamentally limits its operation to a very narrow bandwidth (typically a few MHz) and low saturation-power levels. \acp{TWPA} overcome these limitations by distributing the parametric process along a long transmission line, rather than confining it to a single resonant mode. Two device families realize this principle. The Josephson \ac{TWPA} (\acs{JTWPA}) relies on the nonlinear inductance of a chain of Josephson junctions. The kinetic-inductance \ac{TWPA} (\acs{KITWPA}) instead relies on the intrinsic kinetic inductance of a superconducting thin film, without requiring Josephson junctions at all (see Fig.~\ref{fig:4}(b)). Both architectures trade the compact footprint and mode-matching simplicity of a resonator for substantially wider bandwidth and higher dynamic range. 

\paragraph*{\ac{JTWPA}}

The \ac{JTWPA} distributes the parametric process along a long transmission-line chain of thousands superconducting Josephson juctions~\cite{MOH:15:Sci, GB:17:NPJ_QI, FGE:21:Meas_Sens}. This traveling-wave architecture provides GHz-range bandwidth and much higher dynamic range, allowing the generation of high-flux, broadband quantum states. To generate a microwave \ac{TMS} state, a strong classical pump wave is injected at frequency $\omega_\mathrm{p}$ into the \ac{JTWPA} alongside the quantum vacuum state. This strong pump wave interacts with the nonlinear inductance of the junctions, triggering a parametric process known as \ac{FWM}. To make this process highly efficient, \ac{RPM} can be implemented by embedding tiny resonators along the transmission line of the \ac{JTWPA}~\cite{OMS:14:PRL,MOH:15:Sci,GB:17:NPJ_QI,QGP:23:NPh,RKN:24:J_Appl_Phys}. These resonators adjust the travel speeds of the waves to keep them phase-matched.

\textls[-1]{Despite the improvements \ac{RPM} offers over a bare transmission line, embedding resonators still ties the strongest phase-matched gain to the pump frequency itself, leaving an unusable gap in the gain right where the pump sits \cite{B:26:PRAp}.
Recent work has tackled this limitation from several angles. One approach tunes the sign of the junctions' own nonlinearity, whereby the pump-induced phase mismatch cancels the chip's natural dispersion instead. This approach pushes the strongest gain away from the pump, allows free pump retuning, and avoids the impedance mismatches a resonator would introduce \cite{B:26:PRAp}.
A separate geometric strategy shows that simply changing how junctions are spaced within each repeating unit strengthens the underlying nonlinear interaction itself, boosting gain and bandwidth without touching phase matching, albeit at the cost of a smaller usable power range~\cite{GYN:25:PRAp}.
The usable power range has been extended through a different route: building the amplifier from \ac{RF}-\acp{SQUID} rather than plain Josephson junctions allows the device's linear and nonlinear properties to be set independently, breaking the usual trade-off between power handling and device length~\cite{GKG:25:PRAp}.
The same style of transmission line can also block backward-traveling signals without an active pump, by chaining two phase-matched sections around a one-way filter, removing the need for bulky magnetic isolators between the amplifier and the qubit~\cite{KB:26:PRX}.
Finally, the dielectric material forming the amplifier's capacitors has been identified as a source of added noise and brief microwave echoes after strong pulses, caused by microscopic defects and motivating both better dielectrics and active suppression techniques~\cite{BGP:25:PRAp}.}

\textls[-1]{The distributed architecture makes the \ac{JTWPA} an efficient source of squeezed and entangled microwave light. Since the nonlinear interaction is spread over thousands of junctions rather than one resonant mode, squeezing can be generated over a bandwidth in the GHz range instead of the few tens of MHz typical of a resonator-based \ac{JPA}, and a single device can produce many frequency-separated entangled pairs at once~\cite{GB:17:NPJ_QI}. A dual-pump dispersion-engineered \ac{JTWPA} has demonstrated single-mode squeezing beyond $-11$\,dB and two-mode squeezing averaging close to $-7$\,dB out to roughly 1.5\,GHz of signal-idler separation~\cite{QGP:23:NPh}. However, this performance still falls short of resonator-based squeezers though. Since the signal picks up loss from every junction and capacitor along the line rather than a single cavity, dielectric loss sets a hard limit on achievable squeezing and causes it to saturate at high pump power. Parasitic wave-mixing processes left over from imperfect dispersion engineering can also generate extraneous idler tones that add noise instead of squeezing~\cite{QGP:23:NPh}.}

\paragraph*{\ac{KITWPA}}

\textls[-1]{The \ac{KITWPA} implements the same distributed traveling-wave amplification principle as the \ac{JTWPA}, but uses the intrinsic nonlinear kinetic inductance of a long superconducting transmission line instead of discrete Josephson junctions. Typical devices pattern high-kinetic-inductance materials such as NbTiN, TiN, or WSi into microstrip or coplanar transmission lines several tens of centimeters long on chip, engineered for a characteristic impedance near 50\,$\Omega$ and reduced phase velocity to enhance the parametric interaction~\cite{FSS:25:PRAp,HGV:26:PRAp}. The current-dependent kinetic inductance plays the role of a Kerr nonlinearity, supporting both \ac{TWM} (with \ac{DC} bias) and \ac{FWM} (without \ac{DC} bias), whereby a strong pump tone transfers energy to weak signal and idler waves distributed along the line~\cite{EP:17:PRB,GKS:20:APL,FSS:24:APLQ}.}

\textls[-1]{Dispersion engineering in \acp{KITWPA} is achieved by periodically loading the transmission line, for example by modulating its capacitance or inductance in a repeating unit cell, to shape its metamaterial band structure and maintain phase matching between pump, signal, and idler over multi-GHz bandwidths~\cite{EP:17:PRB,M:26:PRAp}. Implementations based on NbTiN microstrip and inverted microstrip lines have demonstrated power gains exceeding 20--25\,dB over several GHz of bandwidth: a 4--8\,GHz device using four-wave mixing reports more than 20\,dB gain with a 1-dB compression point near $-58$\,dBm measured at 15\,dB gain, while dispersion-engineered artificial transmission-line designs reach gains above 25\,dB over bandwidths beyond 3\,GHz~\cite{FSS:24:APLQ,M:26:PRAp}. Sub-GHz variants fabricated from TiN microstrip lines operate in a frequency-translating mode and achieve tunable gains up to about 22\,dB over roughly 450--850\,MHz, illustrating that the same architecture can be pushed to lower frequencies by increasing the electrical length of the line. Since the nonlinear element is a continuous film rather than a junction array, \acp{KITWPA} naturally offer higher saturation powers and dynamic range, with reported input-referred 1\,dB compression points around $-58$\,dBm to $-68$\,dBm and intermodulation limits significantly above those of comparable \acp{JTWPA}~\cite{GVW:24:JLTP,FSS:25:PRAp}.}

The \ac{KITWPA} is a structurally promising but empirically unproven squeezed and entangled state generator. Its advantages are largely inherited from its amplifier performance, rather than from demonstrated state quality. In particular, its octave-spanning gain bandwidth exceeds that of \acp{JTWPA}. Its high saturation power ($-58$\,dBm to $-68$\,dBm) permits stronger pumping without gain compression. Its near-quantum-limited added noise, as low as approximately 0.27\,quanta, approaches the vacuum limit. In addition, its junction-free, single-layer fabrication yields higher reproducibility than \acp{JTWPA}, and its resilience to magnetic fields (up to 0.35\,T) and elevated temperatures (approximately 3\,K) affords greater flexibility for integration with field-sensitive experiments~\cite{MAV:22:PRAp}. However, its track record in nonclassical light generation remains thin. Only a single, non-peer-reviewed demonstration of 8\,dB single-mode vacuum squeezing exists, with no reported broadband two-mode squeezing or entanglement---unlike \acp{JTWPA}, which have already demonstrated both. This gap stems from mechanisms that specifically degrade squeezing. Long propagation lengths accumulate loss across many wavelengths. Periodic-loading-induced gain ripple behaves as added loss, which limits surviving squeezing. Weak nonlinearity per unit length forces a worse squeezing-per-loss trade-off than in \acp{JTWPA}. Pump-related concerns compound these issues: historically higher pump powers raise the risk of pump-induced heating, and the conventional \ac{FWM} operating mode complicates pump filtering relative to \ac{TWM}. In sum, the promised advantage of the \ac{KITWPA} lies chiefly in its bandwidth and robustness, while its central limitation---the absence of a peer-reviewed two-mode squeezing or entanglement result---remains the decisive factor for its suitability in \ac{CV}-\ac{QMC} entanglement distribution.

\subsubsection{Dynamical Casimir Effect Generation}
The \ac{DCE} is the parametric amplification of the quantum noise floor using a time-varying boundary impedance~\cite{JJW:09:PRL,JJW:10:PRA,WJP:11:Nat}. A flux-modulated \ac{SQUID} boundary acts electrically as a time-varying terminating impedance, imposing a linear, time-periodic boundary condition on the transmission line (see Fig.~\ref{fig:4}(c)). A static termination would yield only ordinary passive reflection. Driving the inductance of the \ac{SQUID} at microwave frequency $\omega_\mathrm{d}$, however, opens an active frequency-conversion channel between the incoming and outgoing field operators:
\begin{equation}
    \M{a}_{\mathrm{out}}\lrA{\omega} = R\lrA{\omega}\M{a}_{\mathrm{in}}\lrA{\omega} + C\lrA{\omega}\M{a}_{\mathrm{in}}^{\dagger}\lrA{\omega_\mathrm{d}-\omega}
    \label{eq:dce_in_out_op}
\end{equation}
where $R\lrA{\omega}$ is the reflection coefficient and $C\lrA{\omega} \propto \lrA{\delta L_{\mathrm{eff}}/v}\sqrt{\omega\lrA{\omega_\mathrm{d}-\omega}}$ is the parametric conversion gain induced by the pump, with $\delta L_\mathrm{eff}$ the modulation amplitude of the SQUID's effective boundary length (equivalently, the equivalent mirror-displacement amplitude) and $v$ the propagation velocity. Bosonic commutation relations enforce $\size{R\lrA{\omega}\!}^2 - \size{C\lrA{\omega}\!}^2 = 1$, which implies $|R|^2 > 1$: the reflection coefficient exceeds unity gain, with the excess power supplied by the pump.

This mixing relation is mathematically equivalent to a two-mode squeeze operator acting on sideband pairs symmetric about the half-pump frequency: $\M{b}_\pm = \M{a}_{\mathrm{out}}\lrA{\omega_\mathrm{d}/2 \pm \Delta\omega}$, where $\Delta\omega$ is the offset from $\omega_\mathrm{d}/2$, with squeezing parameter $\tanh r = \Size{C\lrA{\omega}/R\lrA{\omega}}$. Acting on the vacuum, this operator generates a two-mode squeezed vacuum state with average photon occupancy
\begin{equation}
\Exval{\M{N}_{+}} = \Exval{\M{N}_{-}} = \sinh^2 r
\end{equation}
where $\M{N}_\pm = \M{b}_\pm^{\dagger}\M{b}_\pm$ is the photon number operator of each sideband mode.
The upper and lower sidebands are perfectly correlated: photons are generated strictly in pairs. In this way, the \ac{DCE} parametrically up-converts the underlying quantum noise floor, translating uncorrelated zero-point fluctuations into highly phase-coherent, entangled sideband signals.

\textls[-1]{The journey of the \ac{DCE} as a generator of microwave quantum states unfolds in three main phases. It begins as a pure theory and then evolves into an engineering proposal: Moore's 1970 prediction remains unrealized for decades until it is finally demonstrated that a \ac{SQUID}-terminated waveguide can mimic the required relativistic mirror motion~\cite{JJW:09:PRL,JJW:10:PRA}, which was then experimentally observed in 2011~\cite{WJP:11:Nat}. A Josephson-metamaterial demonstration confirmed that the photons emerged correlated as two-mode squeezed vacuum~\cite{JJW:13:PRA}. Starting a second phase in which the effect is re-harnessed as a source of intentional entanglement, theoretical studies show that DCE-generated photon pairs are themselves entangled~\cite{BPR:14:PRA} and that this entanglement can be transferred to superconducting qubits, producing Bell and \ac{GHZ}-like states~\cite{FSL:14:PRL}. This line of work then extended into the \ac{USC} and \ac{DSC} regimes, where the same \ac{DCE}-driven protocol yields entangled polaritons (a Bell state in \ac{USC}) and a two-mode squeezed polaritonic state in \ac{DSC}~\cite{RFE:16:PRB}.
The third phase, from 2020 onward, focuses on characterizing the robustness of the entangled source in external noise~\cite{LZZ:20:QIP,LZZ:20:IJTP,DLV:20:PRD}, then quantifying its robustness and information content (\ac{EPR} directivity, teleportation fidelity, Gaussian discordance and entanglement degradation under noise). It then evaluates the scalability to multipartite entanglement across connected waveguides~\cite{ZLZ:21:QIP} and dual cavities~\cite{VDL:22:PRA}. Theoretically, the \ac{DCE} also appears in general optomechanical cavities, with microwave circuits as one target application~\cite{AD:24:Phys_Scr,MQS:24:PhysA}, and this overview extends into an open proposal to eventually bridge the entanglement of microwave and optical photons~\cite{MRM:25:SciPostPhys}.}

\textls[-1]{From a system design perspective, the \ac{DCE} provides a unique architecture for seedless, cavityless signal generation. This capability is achieved by directly converting the quantum vacuum noise floor through boundary impedance modulation. Compared to traditional \acp{JPA}, this approach offers key advantages as well as distinct physical trade-offs. In terms of performance, the
open-transmission-channel \ac{DCE} configuration circumvents the stringent gain-bandwidth constraints of resonant cavity-based \acp{JPA}. As a result, it enables the generation of broadband, traveling-wave, phase-coherent signals. This mechanism has been theoretically extended to qubits, polaritons, and optomechanical systems to support multi-port routing and multi-user network topologies. These extensions are all analyzed using a mature set of covariance-matrix noise models and teleportation constraints.
However, since boundary modulation operates in a weakly perturbative regime, the output \ac{SNR} and the resulting quantum correlation strength remain very low compared to high-gain, actively pumped \acp{JPA}. Furthermore, these fragile quantum phase correlations are highly susceptible to thermal noise. Under realistic conditions, thermal photons quickly overwhelm the quantum signal, limiting genuine quantum operation to millikelvin temperatures. Moreover, in the limit of a resonant cavity, the \ac{DCE} mathematically reduces to a standard degenerate parametric amplifier operating below its oscillation threshold, offering no clear benefit over a mature and optimized \ac{JPA}. In addition, practical implementation still requires high-frequency \ac{RF} flux modulation, a \ac{SQUID} with a high self-resonant (plasma) frequency, and the large cooling costs of a dilution refrigerator.}

\subsubsection{\ac{DC}-Biased Josephson Sources}
\textls[-1]{Another promising approach to generating entangled microwave radiation employs a \ac{DC}-biased Josephson junction connected in series with microwave cavities, which has been shown to produce antibunched microwave photons \cite{RPD:19:PRL, MLR:21:PRR}. Physically, the bias voltage is tuned such that the energy released by a single tunneling Cooper pair is resonant with the combined energy of one photon in each of the two coupled resonators (see Fig.~\ref{fig:4}(d)). Energy conservation then forces every inelastic tunneling event to create a photon pair, one in each mode, simultaneously. This process is the microwave analogue of spontaneous parametric down-conversion, and since the photons are always created in correlated pairs, the two itinerant output beams emerge in an entangled, \ac{TMS} state. It has also been theoretically demonstrated that such Josephson-photonics devices allow the generation of multipartite microwave entanglement \cite{LA:24:PRA}, along with the exploration of other degrees of freedom, such as \ac{CV} versus \ac{DV} encodings, and the classification of the resulting states as fully entangled or biseparable \cite{DKA:17:NJP}. In a further extension of this approach, coupling the junction to high-impedance resonators has been proposed for strongly non-Gaussian entangled photon states \cite{PMD:21:PRX}.}

\textls[-1]{Compared to the \ac{JPA}, the \ac{DC}-biased Josephson system does not suffer from the Kerr nonlinearities that govern amplifier saturation, making it comparatively easier to drive the system to higher photon numbers and thus enabling higher entanglement brightness \cite{PMD:21:PRX}. However, transforming the \ac{DC}-biased Josephson circuit into a source of entangled beams that can be used for practical \ac{CV} protocols still requires maintaining the stability of the squeezed two-mode quadrature over sufficiently long timescales. This stabilization can be achieved by significantly reducing the low-frequency noise of the bias voltage, for example by using a Shapiro voltage step of an additional Josephson junction \cite{SMG:25:PRAp}.
Looking ahead, since the underlying process is a \ac{DC}-driven Cooper-pair tunneling event rather than a resonantly pumped parametric process, using superconducting electrodes with a larger energy gap, such as NbN in place of aluminum, has been proposed as a means of extending this entanglement generation toward the THz regime \cite{PMD:21:PRX}. Moreover, the absence of a stable phase reference, while a limitation for phase-sensitive \ac{CV} protocols, is not an obstacle for phase-insensitive applications; the \ac{DC}-biased source has accordingly been highlighted as a candidate two-photon source for \ac{QI} \cite{PMD:21:PRX, DHP:25:PRB}.}

\subsection{Non-Gaussian State Generation in Circuit \ac{QEDyn}}
\label{sec:3:2}

\textls[-2]{Generating non-Gaussian signal resources in propagating microwave channels is a fundamental requirement for \ac{CV} quantum communication protocols. In particular, this requirement holds for protocols that seek to outperform classical or Gaussian-limited networks~\cite{W:21:PRXQ}. Gaussian operations, however, can be efficiently simulated classically. For this reason, non-Gaussian wavepackets are indispensable for critical networking tasks such as quantum entanglement distillation and error-corrected quantum repeater architectures. Circuit \ac{QEDyn} provides a highly controllable hardware platform for this task~\cite{CLB:20:NPh}. By exploiting the extreme, engineerable nonlinearity of superconducting qubits, and by optimizing their directional coupling to open transmission lines, single-photon quantum excitations can be directly converted into propagating, nonclassical wavepackets~\cite{XZS:22:PRL,AAA:26:ResEng}.}

\textls[0]{Several distinct strategies exist for harnessing this circuit nonlinearity. These strategies are categorized primarily by the transmitter's temporal mode. Pulsed (on-demand) schemes trigger discrete, packetized emissions from an excitation temporarily stored in the qubit. This scheme guarantees an exact single-photon signal limit per clock cycle. However, this guarantee comes at the expense of duty cycle and repetition-rate constraints~\cite{HSG:07:Nat,PdT:16:Nat_Comm,FWC:17:PRAp,HKD:25:PRAp,LBB:21:NPJ_QI,PHE:14:PRX,TMV:24:SR,MSW:25:PRXQ,YNO:19:PRA,LRC:21:SA,YSL:25:PRA,KPR:19:PRAp,LWB:23:Chip}. Conversely, \ac{CW}-driven schemes exploit steady-state resonance fluorescence or parametric nonlinearity to generate an always-on stream of non-Gaussian microwave signals. This approach trades absolute temporal synchronization for a continuous, uninterrupted data rate~\cite{QSJ:18:PRL,SLQ:19:PRA,LSQ:21:PRL,SJQ:21:PRR}.}  

\subsubsection{Pulsed Deterministic Generation}
Pulsed deterministic generation is first realized on-chip in a circuit \ac{QEDyn} architecture~\cite{HSG:07:Nat}. A transmon-type qubit is placed at the voltage antinode of an impedance-matched transmission-line cavity with strongly asymmetric input/output coupling (see Fig.~\ref{fig:4}(e)). As a result, spontaneous emission is funneled almost entirely out of the low-Q output waveguide, optimizing directional power transfer. In this scheme, a classical microwave control pulse transfers exactly one excitation from the qubit into a single traveling-wave photon packet per trigger. The qubit is first driven into its excited state. This excitation is achieved using a direct $\pi$-pulse, a parametric Raman transfer through an auxiliary level~\cite{PdT:16:Nat_Comm,FWC:17:PRAp}, or a diabatic Landau--Zener sweep~\cite{HKD:25:PRAp}. This stored energy is then released into an open transmission line via an asymmetric coupling network~\cite{FWC:17:PRAp,LBB:21:NPJ_QI}. In this way, the excitation preferentially leaks outward into the propagating channel rather than relaxing internally.

\textls[-2]{Since the qubit operates as a strictly two-level system, it enforces a hard single-excitation limit. That is, the source is inherently amplitude-blockaded, emitting zero or one photon per trigger and strictly suppressing multi-photon noise~\cite{LBE:11:PRL,LBB:21:NPJ_QI,TNK:26:arXiv}. This deterministic behavior renders the output non-Gaussian. A primary \ac{RF} engineering challenge in these schemes is isolating the high-power triggering pulse from the weak, single-photon output channel. Any carrier feedthrough or \ac{LO} leakage into the signal band directly degrades the quantum state's purity. The system's maximum repetition rate is accordingly limited by the recovery time, namely, the reset and re-excitation time, of the qubit.
Initial demonstrations fix the emitted wavepacket's bandwidth to the cavity linewidth, with drive and emission sharing the same spectral channel. Subsequent designs, however, decouple excitation from emission. This decoupling is
achieved by using a modulated microwave pump to induce a second-order, parametric $f_{0}g_{1}$ transition, thereby bypassing the transmon-cavity ground manifold. Here, $f_{0}g_{1}$ denotes the $\ket{f,0} \to \ket{g,1}$ transition, with $f$ and $g$ the qubit's second-excited and ground states, and $0$ and $1$ the photon number in the emitted mode.
As a result, arbitrary amplitude and phase pulse-shaping becomes possible, analogous to on-chip arbitrary waveform generation, using only microwave \ac{IQ} control~\cite{PHE:14:PRX,TMV:24:SR}.}

\textls[-4]{A structurally distinct transmitter architecture instead capacitively couples a frequency-tunable transmon directly to the open end of a semi-infinite transmission line, using the line's reflective boundary as a mirror. An active-cancellation pulse, phase-shifted by $180^\circ$, suppresses the reflected control pulse by 33.5\,dB. This design yields a narrowband (300\,kHz) and widely tunable (600\,MHz tuning range around a 5.2\,GHz carrier) source, with up to 99\% quantum efficiency~\cite{LBB:21:NPJ_QI,MSW:25:PRXQ}.
In parallel, a platform-agnostic theoretical mechanism for deterministic Fock-state generation was proposed. This mechanism circumvents the need for strong physical nonlinearity. Simultaneous single-photon and two-photon drives are applied to a weakly Kerr-nonlinear cavity in a displaced frame. This combination produces an effective nonlinear single-photon drive whose strength scales with displacement amplitude rather than bare physical nonlinearity. As a result, photon blockade becomes possible even when the Kerr shift is far below the cavity loss rate, converting the cavity leakage into a genuine propagating Fock-state wavepacket with an exponential temporal profile~\cite{YNO:19:PRA,LRC:21:SA,YSL:25:PRA}.}

\textls[-1]{This parametric transfer approach is later combined with a frequency-agile resonator, by embedding a \ac{SQUID} in a coplanar waveguide cavity. This embedding enables a flux-tunable carrier frequency alongside the modulated transition. In turn, the transmitter's capability is extended to time-bin-encoded photonic qubits and multi-level qudits~\cite{KPR:19:PRAp,LWB:23:Chip}.
More recently, coherent microwave excitation is replaced altogether by diabatic Landau--Zener transitions. A charge or flux qubit is driven via a rapid frequency sweep across an avoided crossing, generating an excited state without a drive tone at the signal frequency. This scheme completely eliminates carrier feedthrough into the output port. It also enables frequency control across two full octaves, 
from 3\,GHz or lower to 12\,GHz or higher}~\cite{HKD:25:PRAp}.

\textls[-1]{Pulsed transmitters offer several advantages: structural protection against multi-photon noise, arbitrary temporal pulse-shaping once excitation and emission are decoupled, and wideband carrier tunability with efficiencies up to 99\%. However, these systems face severe limitations. The repetition rate is fundamentally capped by the qubit's reset time, imposing a cyclic dead time. Furthermore, carrier leakage remains a chronic front-end engineering challenge, requiring complex spectral or active-cancellation strategies. Finally, intrinsic efficiency is subject to drift over time due to low-frequency flux noise and dephasing. In addition, the multi-port geometries required for decoupled control and emission channels increase fabrication overhead.}

\subsubsection{Continuous-Wave Drive Generation}

Pulsed transmitters produce clean, discrete wavepackets. However, they suffer from slow generation rates, reduced average throughput, and timing overhead~\cite{LWB:23:Chip}. Probabilistic approaches such as photon subtraction, by contrast, rely on post-selected measurements on a Gaussian input. As a result, these approaches yield non-Gaussian resources only randomly. \ac{CW}-driven nonlinear quantum emitters have recently emerged as an alternative approach to generating continuous, propagating, Wigner-negative microwave signals. This architecture explores whether the intrinsic nonlinearity of a \ac{CW}-driven two-level system, combined with a reflective boundary, can produce a nonclassical signal stream deterministically and continuously. In circuit \ac{QEDyn}, this scheme is realized either as a driven transmon qubit coupled to an open waveguide or as a driven Kerr parametric oscillator. Either implementation provides a compact, deterministic transmitter that eliminates timing overhead.

\textls[-1]{The underlying operational mechanism relies on a \ac{CW}-driven transmon qubit coupled to the open end of a coplanar waveguide, acting as an atom in front of a mirror (see Fig.~\ref{fig:4}(f)). When the drive power is biased to a precise critical threshold, the coherently reflected component of the input signal undergoes destructive interference and is suppressed. What remains, propagating continuously down the waveguide, is the incoherent, quantum-correlated spontaneous emission from the qubit. This mechanism has been established through a series of theoretical and experimental milestones from 2018 to 2021. It begins with numerical predictions of steady-state Wigner negativity in resonance fluorescence~\cite{QSJ:18:PRL}, followed by assessments of its robustness against phase noise and decoherence~\cite{SLQ:19:PRA}.
An on-chip experimental demonstration isolates specific temporal windows of this continuous stream using a time-domain filtering function. The signal's quantum state is then reconstructed using phase-sensitive homodyne \ac{IQ}-demodulation, that is, tomography. This setup achieves up to 99\% fidelity to theory. It also verifies a negative Wigner function, with Wigner logarithmic negativity exceeding 0.08, establishing the output as genuinely non-Gaussian~\cite{LSQ:21:PRL}. This approach has since been generalized to Kerr-nonlinear cavities~\cite{SJQ:21:PRR}. For these reasons, \ac{CW} circuit \ac{QEDyn} sources are positioned as promising, always-on resource generators for \ac{CV}-\ac{QMC} networks.

\ac{CW}-driven transmitters offer several advantages. They eliminate the cyclic dead time of pulsed schemes. They operate near unit conversion efficiency with negligible leakage from higher-level excitations. They also permit asynchronous receiver architectures, in which a user can dynamically select and demodulate arbitrary time slots within the continuous stream. However, these advantages are offset by major system-level trade-offs. The non-Gaussian wavepacket is not structurally discrete, but must instead be carved out via post-detection filtering at the receiver. Consequently, the achieved non-Gaussian character is highly sensitive to the choice of filter function, creating a strict trade-off between the temporal filter window and state purity. In addition, maintaining the operating point requires extremely precise bias-power stability to ensure carrier cancellation. Moreover, dissipation is intrinsic to the signal generation process itself. Finally, this technology represents a much less mature engineering paradigm than its pulsed counterparts.}

\begin{table*}[t!]
\begin{center}
\caption{
Quantum microwave resonators and coupling structures
}
\label{tab:2}
\begin{tabular}{llll M{0.14}}
\toprule

\makecell[l]{Design\\ objective}
& Structure
& \makecell[l]{Demonstrated\\ performance}
& \makecell[l]{Residual\\ impairment}
& Reference \\

\midrule
\midrule

\multirow{7}{*}{\makecell[l]{Spectral\\ overlap}}
& \makecell[l]{SQUID-tuned\\ resonator}
& \makecell[l]{Over 200\,MHz tuning, faster\\ than the photon lifetimes}
& \makecell[l]{Low-frequency flux noise;\\ added bias line}
& \cite{PNM:08:JLTP, SWP:08:APL, LWB:23:Chip} \\

\cmidrule{2-5}

& \makecell[l]{Dispersive\\ qubit pulling}
& \makecell[l]{Alignment without a dedicated\\ resonator tuning element}
& \makecell[l]{Alignment tied to the\\ qubit operating point}
& \cite{KMW:18:Nat, MSK:20:PRL} \\

\cmidrule{2-5}

& \makecell[l]{Multi-pole\\ coupled-CPW\\ front-end}
& \makecell[l]{Fourth-order offset infidelity;\\ match below $-15$\,dB}
& \makecell[l]{Bode--Fano trade of depth for\\ bandwidth; response fixed\\ at fabrication}
& \cite{HZR:21:NPJ_QI, MWM:26:PRAp} \\

\midrule

\multirow{10}{*}{\makecell[l]{Temporal-mode\\ overlap}}
& \makecell[l]{Parametric drive on\\ multilevel qubits}
& \makecell[l]{Absorption above 98\%; arbitrary\\ on-chip envelope synthesis}
& \makecell[l]{AC Stark pulling; pump\\ leakage into the emitter}
& \cite{PHE:14:PRX, ZPB:15:PRA, KMW:18:Nat} \\

\cmidrule{2-5}

& \makecell[l]{Dedicated\\ tunable coupler}
& \makecell[l]{Absorption above 99\%;\\ process fidelity above 94\%}
& \makecell[l]{Modulation rate capped by\\ the intercavity coupling}
& \cite{YCS:13:PRL, WYC:14:PRL, YEA:23:PRAp} \\

\cmidrule{2-5}

& \makecell[l]{Phase-conjugated\\ catch-and-release}
& \makecell[l]{Unity absorption once release and\\ catch profiles match, versus a fixed\\ ceiling under static coupling}
& \makecell[l]{Residual chirp breaking\\ phase conjugation}
& \cite{CZK:97:PRL, K:11:PRB, SSS:14:PRA} \\

\cmidrule{2-5}

& \makecell[l]{Passive and\\ mode-selective\\ absorption}
& \makecell[l]{Strong discrimination between matched\\ and orthogonal temporal modes;\\ independent subchannels}
& \makecell[l]{36.8\%--40\% backscattering\\ at an undriven receiver}
& \cite{FMA:22:PRA, FDK:24:PRA, KDF:25:arXiv} \\

\midrule

\multirow{3}{*}{\makecell[l]{Bandwidth-\\coherence\\ decoupling}}
& \makecell[l]{Cascaded\\ Purcell filter}
& \makecell[l]{Transparent at $f_\mathrm{r}$, rejecting at $f_\mathrm{q}$;\\ ports filtered independently}
& \makecell[l]{Additional series section\\ and chip footprint}
& \cite{JSM:14:PRL, SMK:15:PRA, KMW:18:Nat} \\

\cmidrule{2-5}

& \makecell[l]{Intrinsic\\ Purcell filter}
& \makecell[l]{Comparable rejection, smaller footprint;\\ extensible to multiplexed readout}
& \makecell[l]{Notch fixed at fabrication;\\ no \textit{in situ} correction}
& \cite{SKI:22:PRAp, SYW:24:PRXQ, SMS:25:PRXQ} \\

\midrule

\multirow{4}{*}{\makecell[l]{Loss\\ heraldability}}
& \makecell[l]{Time-bin\\ encoding}
& \makecell[l]{88--93\% transfer fidelity over a\\ 0.9\,m link; 91\% loss-corrected}
& \makecell[l]{Sequential bins\\ halve the rate}
& \cite{KPR:19:PRAp, IKS:20:NPJ_QI, LWB:23:Chip} \\

\cmidrule{2-5}

& \makecell[l]{Frequency-bin and\\ multimode encoding}
& \makecell[l]{Erasure-corrected fidelity\\ above 60\%; cluster states of\\ up to four logical qubits}
& \makecell[l]{Low raw fidelity; transfer\\ fidelity of 0.62 (multimode)}
& \cite{WWC:25:arXiv, SMM:26:arXiv, WMS:26:PRXQ} \\

\bottomrule
\end{tabular}
\end{center}
\end{table*}


\section{Quantum Microwave Resonators and Couplers}
\label{sec:4}

\ac{QMC} relies on \ac{CPW} resonators, flux-tunable couplers, and band-pass filtering networks. Together, these elements control the emission, routing, and capture of itinerant photons across 50-$\Omega$ transmission lines. High-fidelity node interfacing hinges on engineering these front-end coupling structures to resolve a fundamental circuit trade-off. On one hand, external loading rates $\kappa_\mathrm{e}\lrA{t}$, which set the rate at which photons leak from a resonator into the transmission line, are dynamically modulated, and multi-pole resonator transfer functions are synthesized, for wavepacket shaping and frequency-offset tolerance. On the other hand, frequency-selective Purcell filters are required to shield stationary qubits from channel-induced decay. Table~\ref{tab:2} outlines a comparison of quantum microwave resonators and coupling structures, focusing on their design objectives, structures, engineering quantities, demonstrated performance, and residual impairments.

\subsection{Fixed-Frequency versus Tunable Resonators}
\label{sec:4:1}

\textls[-1]{A standard planar microwave resonator used for pulse emission or capture is characterized by three primary front-end parameters. The first is an unloaded, or internal, quality factor, reflecting dielectric and conductor losses. The second is a loaded, or external, quality factor, determined by its coupling to the 50-$\Omega$ transmission line. The third is a center resonance frequency $f_\mathrm{r}$, fixed during fabrication. When deployed in a \ac{QMC} link between remote network nodes, rather than simply serving as a local storage or readout element, this baseline fixed-frequency architecture introduces two severe link-budget bottlenecks.}

First, efficient energy capture of a propagating microwave wavepacket at a receiver front-end requires the incoming pulse to be time-symmetric. An exponentially decaying pulse profile emitted from a static loading network, by contrast, suffers from an absorption limit~\cite{CZK:97:PRL}. Synthesizing a time-symmetric temporal envelope therefore requires dynamically modulating the external coupling rate $\kappa_\mathrm{e}\lrA{t}$ during emission~\cite{PHE:14:PRX,WYC:14:PRL}. Second, lithographic tolerances and material non-uniformities cause chip-to-chip variations in $f_\mathrm{r}$. As a result, nominally identical node front-ends rarely exhibit the required carrier-frequency overlap without \textit{in situ} spectral correction.
Tunable resonators address both requirements by enabling fast electrical control of $f_\mathrm{r}$ and effective line coupling in real time. The standard implementation terminates a \ac{CPW} resonator with a \ac{SQUID}, which acts as a flux-tunable inductor.
This flux tuning shifts the center frequency on timescales significantly faster than the cavity photon lifetime~\cite{SWP:08:APL,PNM:08:JLTP}.

\textls[-1]{Two representative node-to-node transfer architectures highlight how this dynamic tuning is utilized.

\begin{enumerate}
    \item \emph{Parametric Memory-Line Interfacing:}
     Remote cavity memories are coupled to a transmission line via a communication mode whose effective coupling rate is parametrically modulated to synthesize an arbitrary temporal wavepacket~\cite{FRP:15:PRL,ABP:18:NPh}. Residual center-frequency offsets between sender and receiver nodes are compensated using a dedicated mechanical tuning mechanism at the receiver.
    \item \emph{Dispersive Frequency Alignment:} Transmon qubits across separate chips are interfaced via intermediate transfer resonators. Frequency alignment is achieved by tuning the qubit's transition frequency, which dispersively pulls the resonator's center frequency into resonance. Photon emission and time-reversed capture are then mediated via parametric drives~\cite{KMW:18:Nat,MSK:20:PRL}.
\end{enumerate}
Together, these approaches demonstrate that frequency-agile elements can modulate the bare center frequency, the line coupling rate, or both simultaneously, depending on whether the link mismatch is spectral or temporal in origin.

An alternative, passive strategy avoids dynamic on-chip tuning elements altogether. This strategy instead treats the resonator as an effective band-pass filter that shapes the coupling between the qubit, that is, the emitter, and the transmission line~\cite{JSM:14:PRL,SMK:15:PRA}. Here, the emitter couples to waveguide modes near $f_\mathrm{r}$, with the effective spectral density of states defined by the filter's transfer function~\cite{MSW:25:PRXQ}. By applying an off-resonant microwave drive within this passband, a signal packet can be launched into the line even when the direct emitter transition is detuned from $f_\mathrm{r}$.
However, the tuning range of this off-resonant approach is strictly bounded by the 3-dB bandwidth of a single-pole resonator. To overcome this limitation without active tuning circuits, multi-pole transfer resonators can be implemented instead. By cascading coupled \ac{CPW} stages, the combined network provides a wide, flat passband that absorbs sender-receiver frequency offsets across tens of MHz without requiring active flux bias lines~\cite{MWM:26:PRAp}. The design principles underlying such multi-pole interfaces, and the fundamental limits they face, are examined in Section~\ref{sec:4:3}.}

\subsection{Transfer Resonators and Tunable Couplers}
\label{sec:4:2}
\textls[-1]{The signal generation architectures discussed in Section~\ref{sec:4:1} share a common \ac{RF} front-end topology. Energy stored in a qubit excitation is transferred to a resonator, whose external loading rate $\kappa_\mathrm{e}$ to the transmission line dictates the release rate into the output channel. A static loading rate $\kappa_\mathrm{e}$ yields a simple exponential pulse decay. Achieving time-reversed, high-fidelity absorption at a receiver node, however, requires the emitted wavepacket to exhibit a time-symmetric envelope~\cite{CZK:97:PRL}. Synthesizing such tailored waveforms therefore requires dynamic pulse shaping, in which the instantaneous output coupling rate $\kappa_\mathrm{e}\lrA{t}$ is continuously modulated over the course of emission.

Two primary circuit strategies are utilized to engineer a time-dependent coupling rate $\kappa_\mathrm{e}\lrA{t}$. The first strategy generates dynamic coupling directly from the qubit's multilevel structure. Here, an auxiliary classical microwave drive induces effective parametric coupling between a higher-lying qubit transition and the resonator mode. Shaping the amplitude and phase, that is, the \ac{IQ} envelope, of this control tone enables arbitrary wavepacket synthesis without adding extra physical components to the chip~\cite{SSS:14:PRA,ZPB:15:PRA}. This mechanism underlies the deterministic state transfer and parametric conversion schemes discussed above~\cite{PHE:14:PRX,KMW:18:Nat,ABP:18:NPh}. The second strategy, in contrast, inserts a dedicated active coupling element---typically a flux-driven \ac{SQUID} or tunable transmon---directly between the emitting qubit and a secondary mode permanently coupled to the waveguide. Modulating this coupler alters the emission rate externally. In this way, the emitter is isolated from the strong pump tones and AC Stark frequency pulling associated with internal driving schemes~\cite{YEA:23:PRAp,NBC:24:PRAp,YKS:25:PRL}.
In either approach, the maximum modulation rate of $\kappa_\mathrm{e}\lrA{t}$ is physically constrained. Driving the dynamic coupler beyond the underlying inter-cavity coupling strength induces coherent ringing, that is, Rabi oscillations, between internal modes before the signal escapes. This ringing distorts the intended smooth envelope into a multi-lobed wavepacket. The usable pulse-shaping bandwidth is therefore strictly set by the physical coupling strength available in the device.}

\subsection{Impedance and Bandwidth Engineering}
\label{sec:4:3}

\textls[-1]{Achieving high-fidelity transmission between physically separated quantum nodes requires satisfying two matching conditions that govern different physical regimes of the interconnect.

\begin{enumerate}
    \item \emph{Characteristic Channel Impedance Matching ($Z_0$ Alignment):} Every physical segment of the interconnecting link---transmission line traces, chip launchers, wirebonds, and coaxial connectors---must present a uniform real characteristic impedance ($Z_0 = 50\,\Omega$) to minimize return loss ($S_{11} \to -\infty$).\footnote{The scattering parameter $S_{ij}$ denotes the ratio of the wave emerging from port $i$ to that incident on port $j$.}  
     Impedance discontinuities trigger parasitic standing waves, Fano interference, and phase distortion across the propagating wavepacket~\cite{WZJ:22:PRR}. This condition is a broadband, link-level requirement.
    \item \emph{Spectral Overlap Matching (Transfer Function Alignment):} The band-pass response of the sender and receiver terminals must share identical carrier frequencies, bandwidths, and temporal mode envelopes~\cite{WC:12:PRL,CYG:26:arXiv}. This is a narrowband, node-level requirement governed by the pole structure of each terminal's input impedance ($S_{22,\mathrm{tx}}$ and $S_{11,\mathrm{rx}}$).
\end{enumerate}
Violating spectral overlap causes the signal wavepacket to reflect off the receiver terminal even when the interconnecting 50-$\Omega$ cable is perfectly reflectionless.}

\begin{figure}[t!]
\centering
\includegraphics[width=0.98\linewidth]{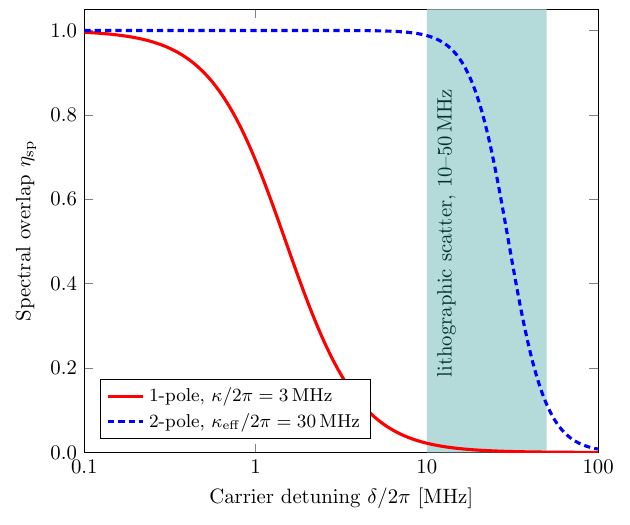}
\caption{Spectral overlap $\eta_\mathrm{sp}$ versus carrier detuning $\delta$ for a single-pole receiver ($\kappa/2\pi = 3$\,MHz, solid) and a maximally flat two-pole receiver ($\kappa_\mathrm{eff}/2\pi = 30$\,MHz, dashed). The shaded band marks typical lithographic frequency scatter of planar resonators (10--50\,MHz).}
\label{fig:5}
\end{figure}

Quantitatively, the link transfer efficiency $\eta_\mathrm{sp}$ is bounded by the spectral overlap between the emitted wavepacket $f\lrA{\omega}$ and the receiver terminal's transfer function $g\lrA{\omega}$:
\begin{equation}
    \eta_\mathrm{sp} = \Size{\int f^*\lrA{\omega} g\lrA{\omega}  d\omega}^2.
    \label{eq:spectral_overlap}
\end{equation}
For a single-pole receiver with a 3-dB bandwidth $\kappa$ detuned by $\delta$ from the carrier frequency (both in angular frequency), the spectral mismatch infidelity scales as $(2\delta/\kappa)^2$ near resonance (see Fig.~\ref{fig:5}).
Since planar superconducting resonators exhibit typical fabrication-induced frequency scatters of 10--50\,MHz due to lithographic tolerances and kinetic inductance variations~\cite{KSB:20:ARC,HZR:21:NPJ_QI}, while single-pole Purcell-limited linewidths $\kappa/2\pi$ are often on the order of a few MHz, a carrier detuning $\delta$ can exceed the node bandwidth by an order of magnitude, causing near-complete.

To mitigate this mismatch without active tuning, multi-pole filter synthesis can be applied to the node front-end. By cascading two coupled \ac{CPW} resonators with inter-stage coupling $J$, the single Lorentzian pole splits into a second-order band-pass response with normal modes separated by $2J$. Under the maximally flat Butterworth condition ($J \approx \kappa_\mathrm{e}/2$), the passband exhibits a flat top, reducing the absorption degradation caused by frequency offset $\delta$ to order $(\delta/\kappa_{\mathrm{eff}})^4$, where $\kappa_{\mathrm{eff}}$ denotes the effective bandwidth of the two-pole passband, while providing steep out-of-band roll-off (40\,dB/decade).   
This multi-pole approach exploits the Bode--Fano matching limit: it trades an unnecessarily deep, narrowband impedance match at a single unstable frequency for a flat, acceptable match ($S_{11} < -15$\,dB) across a wide passband that accommodates lithographic tolerances~\cite{MWM:26:PRAp}. In \ac{CV} links, this robustness is particularly vital: any absorption loss $1-\eta$, with $\eta$ the end-to-end channel transmissivity, acts as a beam splitter that injects vacuum or thermal noise into the quantum channel, directly degrading the distributed squeezing level.

\subsection{Time-Reversed and Shaped Wavepacket Control}
\label{sec:4:4}

\begin{figure}[t!]
\centering
\includegraphics[width=0.95\linewidth]{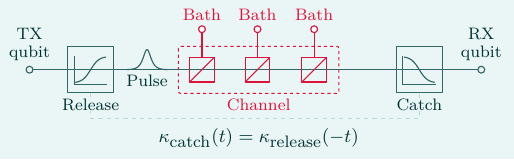}
\caption{Time-reversal-symmetric state transfer, where the transmitter qubit releases a time-symmetric (sech-shaped) wavepacket through a coupling rate $\kappa_\mathrm{release}(t)$ that rises as a bounded Fermi step. The receiver absorbs it with the time-reversed profile $\kappa_\mathrm{catch}(t)=\kappa_\mathrm{release}(-t)$. Channel loss, depicted in red, is modeled as cascaded beam splitters coupling the propagating mode to thermal baths.}
\label{fig:6}
\end{figure}

\textls[-1]{Deterministic routing, storage, and absorption of itinerant microwave photons across circuit \ac{QEDyn} networks represent a classic communications matched-filtering problem. Stationary transmons act as fixed terminals. Single-photon wavepackets propagating along \ac{1D} \acp{CPW} serve as transmitted \ac{RF} carrier waveforms~\cite{PHE:14:PRX,YZZ:18:Opt_Exp,LSL:24:AdvDevInst}. Unassisted radiative decay, however, yields an asymmetric exponential envelope. This asymmetry creates a filter-mismatch condition at an undriven, passive receiver. As a result, complete destructive interference on reflection is prevented, inducing an intrinsic backscattering loss of 36.8\% to 40\%~\cite{KDF:25:arXiv,DDJ:26:arXiv,UAT:25:PRA}. To achieve unity transfer fidelity, modern architectures instead apply \ac{TRS}~\cite{YCS:13:PRL,WYC:14:PRL,SSS:14:PRA} and dynamic pulse pre-distortion. This approach is the quantum analogue of matched-filter receiver design~\cite{CZK:97:PRL}. Governed by input-output theory~\cite{GC:85:PRA}, exact absorption requires the incoming envelope to be the time-reversed, phase-conjugated copy of the receiver's own emission, $f_\mathrm{catch}\lrA{t} = f^*_\mathrm{release}\lrA{-t}$; for a real, time-symmetric envelope, this condition reduces to the coupling-rate condition $\kappa_\mathrm{catch}\lrA{t} = \kappa_\mathrm{release}\lrA{-t}$ shown in Fig.~\ref{fig:6}. Amplitude symmetry $\Size{f\lrA{-t}} = \Size{f\lrA{t}}$ alone is insufficient, however, since residual chirp or AC Stark shifts render $f$ complex, and the catch terminal then also reproduces the time-reversed frequency trajectory, not merely the coupling-rate profile. Without such dynamic control, a receiver with static coupling absorbs at most a shape-dependent fraction of the incoming wavepacket: 0.541 for the natural decaying exponential, 0.79--0.80 for the symmetric exponential and sech profiles, 0.801 for the Gaussian profile, and unity only for the rising exponential~\cite{K:11:PRB,SMK:15:PRB,SSS:14:PRA,PP:26:arXiv,LLW:22:NanoLett,SAL:09:EPL}. This result imposes a core trade-off. On one side is time-domain control boundedness, exemplified by the sech profile's Fermi-step catch rate, with an optimal bandwidth ratio $\beta=2$ that avoids a $\beta=1$ control divergence, where $\beta$ is the ratio of the coupling bandwidth to the intrinsic pulse bandwidth. On the other side is frequency-domain spectral compactness, exemplified by the Gaussian profile's diverging tail.}

Hardware realizations of the dynamic coupling-rate control $\kappa_\mathrm{e}\lrA{t}$ bridge these shaping laws to physical \ac{RF} front-ends. \ac{SQUID}-based tunable couplers achieve time-reversed coherent-state capture with absorption above 99\% and receiver fidelity above 97\%~\cite{YCS:13:PRL,PSR:14:APL,WYC:14:PRL}. All-microwave, cavity-assisted Raman ($f_0 g_1$) driving, in contrast, provides full \ac{IQ} amplitude and phase pulse shaping without additional coupler components. This approach yields absorption above 98\%, sub-200-ns process fidelities above 80\%, and remote entanglement at tens of kHz~\cite{PHE:14:PRX,ZPB:15:PRA,KMW:18:Nat}. Advanced parametric couplers equipped with explicit \ac{IQ} dispersive-shift compensation now reach process fidelities above 94\%~\cite{YEA:23:PRAp}. These approaches are complemented by frequency-tunable and broadband fixed-frequency transfer circuits~\cite{MSW:25:PRXQ,MWM:26:PRAp}, direct time-reversed loading onto artificial atoms~\cite{LLW:22:NanoLett}, and chiral waveguide-\ac{QEDyn} nodes refined via reinforcement learning~\cite{KAS:23:NPh,AYH:25:NPh}. These component-level advances, in turn, enable multi-node network demonstrations spanning cryogenic links, cavity memories, and modular quantum processors~\cite{ABP:18:NPh,CZN:18:PRL,LLC:19:NPJ_QI,MSK:20:PRL,ZCB:21:Nat,SSK:23:Nat,NZL:23:Nat_Elec,GYC:24:PRL,QLH:25:SciBull}.

\textls[-1]{Link-budget bottlenecks and non-idealities have driven the 2024--2026 research frontier toward alternatives to strict time-reversal. These include finite pulse truncation, transfer-resonator bandwidth ceilings with $\beta \ge 1$, carrier frequency offset, waveguide dispersion, non-Markovian standing-wave effects~\cite{PPR:22:PRAp,PPJ:23:QST}, and propagation and circulator insertion loss of 0.3--1.0\,dB/km~\cite{KWM:17:EPJ}. Recent paradigms exploit dispersion-engineered passive pulse mirroring~\cite{KDF:25:arXiv}, coherent perfect absorption at virtual absorbing exceptional points~\cite{FMA:22:PRA,FDK:24:PRA}, and temporal-mode multiplexing. This last approach demonstrates mode-selective absorption above 0.89 for matched modes, versus below 0.13 for orthogonal modes, with a $40\times$ selectivity ratio over a 30-m link~\cite{BRS:15:PRX,PPG:24:PRR,SMM:26:arXiv,HSG:26:arXiv}. Crucially, extending this framework to \ac{CV} signals follows directly from input-output linearity. Here, temporal-mode mismatch acts as a beam splitter of transmissivity $\eta_\mathrm{ov} = \size{\!\braket{f_\mathrm{rx}|f_\mathrm{tx}}\!}^2$, the time-domain counterpart of the spectral overlap $\eta_\mathrm{sp}$ in
\eqref{eq:spectral_overlap}, attenuating the signal variance
by the factor $\eta_\mathrm{ov}$ and adding $\lra{1-\eta_\mathrm{ov}}$ units of vacuum noise, where $f_\mathrm{rx}$ and $f_\mathrm{tx}$ are the receiver and transmitter temporal modes. This equivalence renders wavepacket shaping error formally equivalent to channel attenuation. This principle underpins multiphoton release from cavity memories~\cite{FRP:15:PRL,PAB:17:NPh}, Schmidt-mode matching in transducers~\cite{Z:24:PRR}, and parallel implementations across spin-ensemble memories~\cite{ASJ:13:NJP,GJK:14:PRX}, phononic links~\cite{BSZ:19:Sci,CQY:25:Nat_Comm}, and optical cavity \ac{QEDyn}~\cite{MKL:19:PRL}.}

\subsection{Purcell Filters and Impedance Engineering}
\label{sec:4:5}

\textls[-1]{The transfer-resonator architectures discussed previously favor a wide passband, that is, a low loaded quality factor. A broad, flat transfer function provides frequency-mismatch tolerance against sender-receiver fabrication offsets. It also supports higher signal modulation bandwidths. However, this strong loading degrades the qubit outside active communication windows. A resonator strongly coupled to a 50-$\Omega$ transmission line to facilitate efficient wavepacket release also exposes the idle qubit to an enhanced relaxation path into that same line, known as Purcell loss~\cite{MSW:25:PRXQ,MWM:26:PRAp}. Left unmitigated, this parasitic decay couples the qubit's energy relaxation time, $T_1$, directly to the channel loading bandwidth. This coupling prevents independent optimization of coherence and link speed.

This design conflict is overcome by cascading an impedance-engineered filter between the resonator and the transmission line to synthesize a frequency-dependent load spectrum. The filter's scattering parameters are engineered to present low insertion loss, $S_{21} \approx 0$\,dB, at the resonator frequency $f_\mathrm{r}$, for unimpeded wavepacket emission and capture. At the same time, the filter presents high out-of-band rejection, $S_{21} \rightarrow -\infty$ and $S_{11} \approx 0$\,dB, at the qubit frequency $f_\mathrm{q}$, to suppress the emitter's relaxation channel~\cite{JSM:14:PRL,SMK:15:PRA}. In deterministic node architectures, both the readout port and the transfer port are equipped with dedicated Purcell filters. Each is characterized independently via its transmission spectrum $S_{21}$~\cite{KMW:18:Nat}.

A more compact variant integrates this frequency-selective response directly into the resonator's coupling topology, rather than inserting a separate series filter section. Such intrinsic Purcell filters achieve high out-of-band rejection at $f_\mathrm{q}$ with a significantly smaller chip footprint. This approach has been extended from single-qubit readout networks~\cite{SKI:22:PRAp} to nonlinear filter responses~\cite{SYW:24:PRXQ} and multiplexed readout topologies across shared feedlines~\cite{SMS:25:PRXQ}. Combining a multi-pole band-pass response with an intrinsic Purcell notch filter allows the resonator to be engineered with a wide 3-dB bandwidth for shaped wavepacket transmission, while preserving long qubit idle lifetimes, $T_1$~\cite{MSW:25:PRXQ,MWM:26:PRAp}. This combination demonstrates that communication bandwidth and idle coherence are not competing constraints, but separately optimized figures of merit, once the load impedance $Z_\mathrm{L}\lrA{\omega}$ seen by the qubit is treated as a front-end synthesis parameter.}

\subsection{Multiplexed and Encoded Photon Channels}
\label{sec:4:6}

\textls[-1]{Multiplexed and encoded channels in microwave quantum links leverage additional physical degrees of freedom, namely, frequency, time, and temporal-mode orthogonality, to increase aggregate link throughput. They also embed hardware-level error detection across interconnects joining superconducting processors~\cite{KPR:19:PRAp,LWB:23:Chip}. In circuit \ac{QEDyn} communication links, single-photon wavepackets propagating along \acp{CPW} act as \ac{RF} carrier signals for state transfer and remote entanglement distribution. However, these itinerant signals are uniquely vulnerable to channel attenuation and dielectric loss. Absorbing a single photon in transit destroys the underlying quantum information, without triggering a physical erasure flag at the receiver. Multiplexing and quantum state encoding mitigate this bottleneck by mapping the transmitted state across orthogonal mode spaces, such as \ac{FDM} bins, \ac{TDM} slots, or mutually orthogonal temporal pulse envelopes, rather than relying on a single, fragile Fock-state pulse. Distributing the signal across these orthogonal subchannels enables the receiver front-end to execute non-destructive parity or occupancy checks. This capability converts unheralded signal loss into heraldable erasure errors that can be flagged and corrected at the network layer~\cite{KPR:19:PRAp,IKS:20:NPJ_QI,LWB:23:Chip,YKS:25:PRL,WWC:25:arXiv,SMM:26:arXiv,WMS:26:PRXQ}.

Eight representative works shape a transmon qubit's drive-induced, Raman-type transitions to release itinerant microwave photons carrying loss-detectable encoded qubits, aimed at linking remote superconducting chips. Time-bin encoding via the $\ket{f,0} \to \ket{g,1}$ transition, is first introduced for heralded state transfer and entanglement, achieving fidelities of approximately 88--93\% and 82--92\% over a 0.9-m link~\cite{KPR:19:PRAp}. This encoding is subsequently characterized at a single node using \ac{JPA}-based, bin-switched heterodyne tomography, reaching 91\% loss-corrected fidelity and showing that no shared phase reference between nodes is required~\cite{IKS:20:NPJ_QI}. A \ac{SQUID}-tuned source with over 200\,MHz of tunability is then added, demonstrating that encoded fidelity above 92\% survives large efficiency swings, from 82.8\% to 38.6\% off-resonance~\cite{LWB:23:Chip}. A quantum switch built on the same platform coherently routes such photons between paths while preserving the encoded state, at 98\% process fidelity, and heralds entanglement between a control qubit and the flying photon~\cite{LBW:24:PRAp}. Most recently, sequential bins are traded for simultaneous ones via a hybridized coupler-qubit emitter, doubling the transmission rate at 94.9\% process fidelity~\cite{YKS:25:PRL}.}

\textls[-1]{The remaining three works generalize this toolkit. Time-bin encoding has been extended to $k$ bins for microwave-optical transduction, showing that entanglement-swapping fidelity rises with additional bins through redundancy---from 0.75 to 0.98 in the clean case, and from 0.66 to 0.89 in the presence of thermal noise~\cite{WWC:25:arXiv}. Time-bin encoding has similarly been expanded to four Gram--Schmidt-orthogonalized temporal modes for multiplexed channels, achieving absorption above 0.89 for matched modes versus below 0.13 for orthogonal modes, and a transfer fidelity of 0.62~\cite{SMM:26:arXiv}. Finally, frequency-bin encoding and time-multiplexing have been fused within a single four-level transmon, driving two simultaneous Raman transitions, $f_0 g_1$ and $h_0 e_1$, per time bin, to build loss-protected one-dimensional cluster states of up to four logical qubits. Here, $h_0e_1$ denotes the $\ket{h,0} \to \ket{e,1}$ transition, with $h$ and $e$ the third- and first-excited transmon states. This approach reaches above 50\% raw fidelity and above 60\% erasure-corrected fidelity, with entanglement persisting across seven to eleven logical qubits~\cite{WMS:26:PRXQ}.}

\begin{table*}[t!]
\begin{center}
\caption{
Technology stack for quantum microwave amplification
}
\label{tab:3}

\begin{tabular}{M{0.15} M{0.38} M{0.32} M{0.14}}

\toprule
Technology & Key metrics & Cost incurred & Reference \\
\midrule
\midrule

Degenerate JPA
& Zero added noise in principle along the pumped quadrature; large amplification/de-amplification extinction ratio
& Conjugate quadrature inaccessible;\newline phase reference must be locked in advance
& \cite{VSS:11:PRL, PSV:22:PRAp, ZWT:25:arXiv} \\
\midrule

Nondegenerate JPA/JPC
& Both quadratures recovered simultaneously;\newline natural front end for heterodyne reception
& Half-photon added-noise floor imposed\newline by commutator preservation
& \cite{CCJ:12:PRA, BPV:20:SA, RZS:23:PRAp} \\
\midrule

Paired-JPC active interferometer
& Sensitivity set by interference between correlated arms, not single-amplifier noise
& Two matched nondegenerate devices\newline and phase-stable arms required
& \cite{FRM:12:PRL, LCC:22:PRAp} \\
\midrule

J-TWPA
& GHz-scale instantaneous bandwidth serving a full multiplexed bank from one device;\newline $\approx 20$\,dB single-stage gain
& Aggregate tone power drives compression; intermodulation products land in-band as readout crosstalk
& \cite{MOH:15:Sci, FSL:18:PRAp, RKL:23:PRAp} \\
\midrule

KI-TWPA
& System noise well below a semiconductor-anchored chain; measurable multi-qubit readout fidelity gain\newline on substitution
& Port mismatch reflects and re-amplifies the forward wave at signal frequency;\newline unremovable by filtering
& \cite{RBF:18:APL, CHG:25:IEEE_J_ASC, KB:26:PRX} \\
\midrule

InP HEMT
& Tens of dB of broadband gain at a few kelvin noise temperature; second-stage noise divided by\newline preamplifier gain
& Added noise one to two orders of magnitude above the quantum limit; dissipation bounded by intermediate-stage cooling power
& \cite{KSK:19:EPJ, SVM:21:RSI, ZSS:24:IEEE_MTT} \\
\midrule

SiGe heterojunction bipolar transistor
& Noise within roughly a kelvin of HEMT parts at milliwatt dissipation; process admits CMOS integration
& Still short of ultra-low-power InP HEMT research devices on noise and dissipation
& \cite{ZRB:24:IEEE_MWTL, KRW:25:IEEE_MTT} \\
\midrule

Ferrite circulator
& Broadband, drive-free,\newline commercially procurable baseline
& Magnetic bias demands qubit shielding;\newline loss ahead of first gain caps recoverable\newline SNR and quantum efficiency
& \cite{PHE:14:PRX, WVC:21:PRAp, MWM:26:PRAp} \\
\midrule

Modulated-coupling circulator
& Synthetic angular-momentum bias from\newline time-modulated intermode coupling;\newline realized on-chip in superconducting circuitry
& Dedicated modulation drive lines into the refrigerator; no gain to offset the loss preceding the first amplifier
& \cite{SCA:13:Nat_Comm, ESS:14:NPh, KLC:15:PRAp} \\
\midrule

Frequency-conversion and delay circulator
& Reciprocity broken without resonant physics;\newline wide tunability at low insertion loss;\newline bandwidth engineerable by design
& Same drive-line and insertion-loss burden as other modulated schemes
& \cite{RCH:17:PRL, CRK:17:PRX, CRL:19:PRAp} \\
\midrule

Flux-biased Josephson ring circulator
& Aharonov--Bohm routing under dc control alone; single-flux-quantum bias via a micron-scale loop; insertion loss approaching a ferrite
& Strongly power-dependent scattering matrix saturating far below driven devices;\newline sensitive to quasiparticle poisoning
& \cite{MGV:18:PRL, LMN:21:PRR, KLP:25:PRR} \\
\midrule

Directional JRM-based amplifier
& Gain and circulation from one device;\newline switchable \textit{in situ} between circulation, conversion,\newline and directional amplification
& Gain and isolation coincide only over a $\sim$10\,MHz window set by mode linewidths
& \cite{ASF:13:PRX, SHN:15:PRX, AJB:21:PRXQ} \\
\midrule

Multi-path interferometric isolator-amplifier
& Unwanted direction canceled by interference\newline between paired nondegenerate mixers;\newline recovers high measurement efficiency
& Resonant bandwidth ceiling inherited from constituent mixers
& \cite{ABJ:18:QST, ABJ:19:Nat_Comm, LRP:21:PRL} \\
\midrule

Pumped-isolation TWPA
& Broadband gain and reverse isolation in one line; counter-propagating pump upconverts backward\newline signals out of band
& Isolation conditional on the pump and absent when idle; residual conversion returns out-of-band noise
& \cite{ZT:21:PRAp, MME:25:Nat_Elec, RFL:25:Nat_Elec} \\
\midrule

Passive reflectionless-filter TWPA
& Reverse isolation a property of the line, not the pumping; survives pump-off, permitting dark idling between readouts
& Isolation bandwidth set by the embedded\newline filter and conversion-stage design
& \cite{KB:26:PRX} \\
\midrule

Chain accounting
& $Y$-factor calibration against the cascade relation; system-referred noise within a few times the SQL on full chains; preamplifier-alone contribution near the limit
& Calibrated cryogenic source required; inter-stage attenuation must be referred to\newline a common plane
& \cite{BTH:18:APL, SVM:21:RSI, GKG:25:PRAp} \\

\bottomrule
\end{tabular}

\end{center}
\end{table*}


\section{Parametric and Cryogenic Amplification}
\label{sec:5}

Every receiver front end discussed previously presupposes that a propagating microwave field, however faint, survives intact until it reaches a demodulation stage. In practice, a state leaving a quantum microwave channel carries at most a few photons. Any subsequent stage of room-temperature electronics, in contrast, operates on signals many orders of magnitude stronger. Bridging this gap requires amplification. However, amplification cannot be added without cost. Every stage between the channel output and the final measurement leaves its own mark on the recovered quantum statistics~\cite{BTH:18:APL,GKG:25:PRAp}. The amplification chain between these two points therefore forms an integral part of the measurement process.

Several device families introduced in Section~\ref{sec:3:1} reappear here as key elements of this amplification chain, now operating as amplifiers rather than sources. A resonator-based \ac{JPA} or a \ac{TWPA} used as a source converts pump photons and vacuum fluctuations into a new nonclassical state~\cite{MDD:12:PRL,GB:17:NPJ_QI,QGP:23:NPh}. The same device used as a preamplifier instead accepts an already-prepared state at its input. It must then raise the power of this state without corrupting the quantum correlations~\cite{OMS:14:PRL,MWB:14:APL,MOH:15:Sci,FSL:18:PRAp}. Physically, this preamplification is realized as a short cascade. A parametric preamplifier is co-located with the sample at the base temperature of a dilution refrigerator. A cryogenic semiconductor amplifier follows at an intermediate temperature stage. Room-temperature demodulation electronics complete the chain~\cite{A:20:IEEE_M_MW,KSK:19:EPJ,GSH:25:Chip}. Table~\ref{tab:3} summarizes the technology stack for quantum microwave amplification, focusing on its key metrics and costs incurred.

\subsection{Quantum Limits on Amplification}
\label{sec:5:1}

\textls[-1]{Section~\ref{sec:2:C} establishes the \ac{SQL} as a statement about detection: given a fixed measurement strategy, coherent-state inputs cannot be resolved below the vacuum variance. A linear amplifier raises a related but distinct question concerning generation: given an input with a mean value, can a device that amplifies that mean value be built without adding noise of its own? For amplifiers that treat both signal quadratures equally, the answer is no~\cite{C:82:PRD}.} 

Consider a linear, phase-preserving amplifier: one that amplifies both quadratures of an input field by the same power gain $G$ without preference for either. Bosonic field operators satisfy $\lrb{\M{a}_{\mathrm{out}}, \M{a}_{\mathrm{out}}^{\dagger}} = 1$ at every stage of the chain, and a bare rescaling $\M{a}_{\mathrm{out}} = \sqrt{G}\,\M{a}_{\mathrm{in}}$ violates this commutator for any $G \neq 1$. The output field therefore acquires a second, independent contribution:
\begin{equation}
 \M{a}_{\mathrm{out}} = \sqrt{G}\,\M{a}_{\mathrm{in}} + \sqrt{G-1}\,\M{h}^{\dagger}
\label{eq:phase_preserving_amp}
\end{equation}
\textls[-1]{where $\M{h}$ is an auxiliary mode internal to the amplifier, uncorrelated with the input, whose presence restores the canonical commutation relation~\cite{CDG:10:RMP}. Even when $\M{h}$ is prepared in vacuum, the output still carries excess noise beyond the input's own vacuum fluctuations, quantified by the number of quanta added per unit bandwidth, referred to the input. In the high-gain limit, this added noise is bounded from below by half a photon~\cite{BSM:10:Nat,CCJ:12:PRA}. The bound holds for any phase-preserving amplifier, independent of its physical implementation.} 

\begin{figure}[t!]	
\centering
\includegraphics[width=0.95\linewidth]{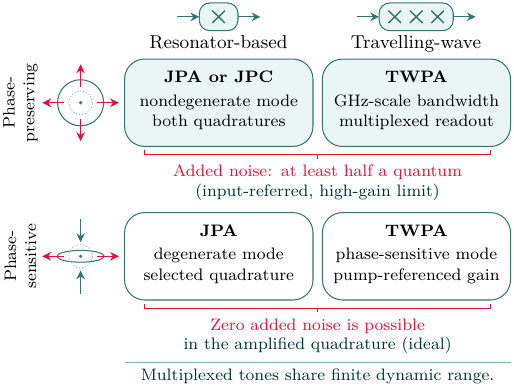}
\caption{\textls[-1]{Design space of quantum-limited preamplification, with rows fixing the quadrature treatment (and hence the noise floor, independently of implementation) and columns fixing the device architecture (and hence the bandwidth and channel count).}}
\label{fig:7}
\end{figure}

A phase-sensitive amplifier instead singles out one quadrature and squeezes its conjugate, exactly as the degenerate \ac{JPA} does when generating squeezed vacuum~\cite{C:82:PRD, BGG:21:RMP}. In this configuration, the idler is tuned into degeneracy with the signal, and hence the auxiliary mode $\M{h}$ in \eqref{eq:phase_preserving_amp} is no longer an independent vacuum: its fluctuations become correlated with those of the input, and the two contributions interfere destructively along the quadrature selected by the pump. The resulting phase-dependent gain, and the deamplification of the conjugate quadrature, are directly observable as a large extinction ratio between the two~\cite{QGP:23:NPh, GKG:25:PRAp}. Along that quadrature, a phase-sensitive amplifier can in principle add zero noise, at the unavoidable cost of reduced gain along the orthogonal quadrature. This asymmetry has been verified directly on a traveling-wave device operated in both configurations, with its phase-sensitive gain and deamplification measured against its phase-preserving gain on the same frequency channel~\cite{ERP:22:PRL,PPV:22:PRAp,GKG:25:PRAp}. Fig.~\ref{fig:7} maps these two limits onto the resonator-based and traveling-wave device families of Sections~\ref{sec:5:2} and~\ref{sec:5:3}, showing that the noise floor is fixed by the quadrature treatment alone while the architecture governs bandwidth and channel count.

An amplifier operating at or near the phase-preserving bound is termed quantum-limited. In current implementations, the noise contributed by a full amplification chain still falls short of this ideal. Chains built around a bare cryogenic semiconductor amplifier alone can exceed the half-photon limit by more than an order of magnitude~\cite{HZT:14:APL}, whereas chains anchored by a near-quantum-limited parametric preamplifier typically bring the total added noise down to within a few photons of the ideal~\cite{SVM:21:RSI,CHG:25:IEEE_J_ASC}. This gap between the two cases is the central motivation for placing a near-quantum-limited preamplifier as early in the chain as possible~\cite{BTH:18:APL,MOH:15:Sci}.

\subsection{Resonator-Based JPAs as Quantum-Limited Preamplifiers}
\label{sec:5:2}

Section~\ref{sec:3:1} distinguishes degenerate and nondegenerate operation of a resonator-based \ac{JPA} by the state each produces: single-mode squeezed vacuum in the first case, a correlated signal-idler pair in the second. This is also the distinction between a phase-sensitive and a phase-preserving amplifier. When the same device is operated as a preamplifier, it inherits both roles. 
The degenerately driven \ac{JPA} as a preamplifier is only useful when the quadrature carrying the relevant information is known in advance~\cite{A:20:IEEE_M_MW, BGG:21:RMP}, which is similar to the situation in homodyne detection. In this case, a local oscillator phase locked to the amplified quadrature recovers a signal that has acquired no added noise from the preamplifier stage, at the cost of leaving the orthogonal quadrature inaccessible. Physically, this amounts to the squeezing operation, but now applied to an input field rather than to vacuum~\cite{VSS:11:PRL,PSV:22:PRAp,ZWT:25:arXiv}. 

\textls[-1]{If a \ac{JPA} is driven nondegenerately, it treats both quadratures alike, making it the natural preamplifier for heterodyne detection where both quadratures are recovered simultaneously and no prior knowledge of which one carries the signal is assumed~\cite{GKM:17:Phys_Rep}. The \ac{JPC} has been used directly in this capacity, generating a signal-idler pair that is subsequently split across a heterodyne-based receiver chain~\cite{BPV:20:SA,RZS:23:PRAp}. Since a \ac{JPC} performs the same two-mode operation whether it is generating entanglement or amplifying an existing state, it can also be inserted a second time further along the chain, replacing the passive beam splitter with an actively pumped one. Connecting two nominally identical \acp{JPC} in this way forms an active interferometer where the first generates \ac{TMS} vacuum and the second recombines it after one arm has interacted with the signal to be measured~\cite{FRM:12:PRL}. This process lowers the recovered noise level through the destructive interference between the two correlated arms rather than through the added noise of a single amplifier alone \cite{FRM:12:PRL,LCC:22:PRAp}.}

\subsection{Traveling-Wave Amplifiers in the Receive Chain}
\label{sec:5:3}

The same distributed architecture that gives the \ac{JTWPA} and \ac{KITWPA} GHz-scale gain bandwidth as sources also pays off directly on the receiver side. A single traveling-wave preamplifier can service many frequency-multiplexed readout tones at once, where a resonator-based \ac{JPA} would need one device per channel. This capability is recognized from the earliest \ac{JTWPA} demonstrations, which project that more than twenty qubits can share a single amplifier without significant loss of readout fidelity~\cite{MOH:15:Sci}. The \acp{KITWPA} have since been used to the same end, demonstrating a measurable improvement in multi-qubit readout fidelity from the wide instantaneous bandwidth alone~\cite{CHG:25:IEEE_J_ASC}. 
This capacity is not without cost. Every tone sharing the line also shares the amplifier's finite dynamic range, and hence the saturation and array-dilution strategies surveyed in Section~\ref{sec:3:1} directly set how many channels a given device can carry before its performance degrades. Packing more tones into a fixed dynamic range brings them close enough in power that the same nonlinearity responsible for gain also mixes them together. This effect is known as intermodulation distortion. This mixing has been shown to generate measurable crosstalk between multiplexed readout tones, degrading qubit-state discrimination fidelity as the amplifier is driven toward saturation, with detuning the readout tones further from the pump identified as a practical mitigation~\cite{RKL:23:PRAp}.

\textls[-2]{A further complication specific to the traveling-wave geometry is that any impedance mismatch at the output reflects a fraction of the amplified forward wave back through the device. This backward wave re-emerges at the input at a level that can match or exceed the original signal~\cite{KB:26:PRX}. Since this backward wave lies at the same frequency as the signal itself, it cannot be removed by filtering, and in a receive chain it also threatens to feed amplifier-stage noise back onto the sample under measurement.}

\subsection{Semiconductor Cryogenic Amplifiers}
\label{sec:5:4}

A near-quantum-limited preamplifier does not remove the need for further gain. Its own output power is bounded by the same dynamic-range constraints discussed in Section~\ref{sec:5:3}, and the signal it delivers is still too weak to survive the remaining run of the hardware without acquiring substantial additional noise of its own. A second amplification stage is required to close this gap. This role is filled by a broadband, phase-insensitive semiconductor amplifier, most commonly built from \ac{HEMT} technology \cite{B:26:PRAp,KB:26:PRX}, placed at an intermediate cryogenic stage of the dilution refrigerator \cite{KSK:19:EPJ}.

Treated purely by its terminal characteristics, a cryogenic \ac{HEMT} amplifier supplies substantially more raw gain than a parametric preamplifier can sustain in a single stage. This gain comes at the cost of an added noise number that remains orders of magnitude above the quantum limit, as confirmed by direct Y-factor characterization of \ac{HEMT} readout chains in recent \ac{TWPA} experiments \cite{B:26:PRAp,KB:26:PRX}. 
For a preamplifier of power gain $G_1$ and added noise $N_1$ followed by a \ac{HEMT} stage of added noise $N_2$, the total noise referred to the system input combines the preamplifier noise with the second-stage noise suppressed by $G_1$:

\begin{equation}
N_{\mathrm{sys}} \approx N_1 + \frac{N_2}{G_1}.
\label{eq:hemt_noise_suppression}
\end{equation}
\textls[-1]{This relation also serves in practice to disentangle a preamplifier's own noise contribution from that of its \ac{HEMT} readout chain. Provided the preamplifier supplies enough gain, a comparatively noisy \ac{HEMT} stage contributes only a small fraction of a photon to the total system noise. 
This suppression is why the chain ordering allows the system to approach the preamplifier's own near-quantum-limited performance \cite{SVM:21:RSI,CHG:25:IEEE_J_ASC}.}

The SiGe heterojunction bipolar transistor amplifier offers an alternative technology for this second stage. Historically noisier than the best \ac{HEMT} designs \cite{MB:17:IMS}, recent SiGe implementations have closed much of this gap while dissipating a small fraction of the DC power \cite{ZRB:24:IEEE_MWTL}, an advantage that grows more pressing as multiplexed readout scales to larger qubit counts and the available cooling power at the intermediate stage becomes the binding constraint \cite{KSK:19:EPJ}.
A complete SiGe-based receiver has already been used to replace an established \ac{HEMT}-based readout chain outright \cite{KRW:24:IMS}.

\begin{figure}[t!]	
\centering
\includegraphics[width=0.98\linewidth]{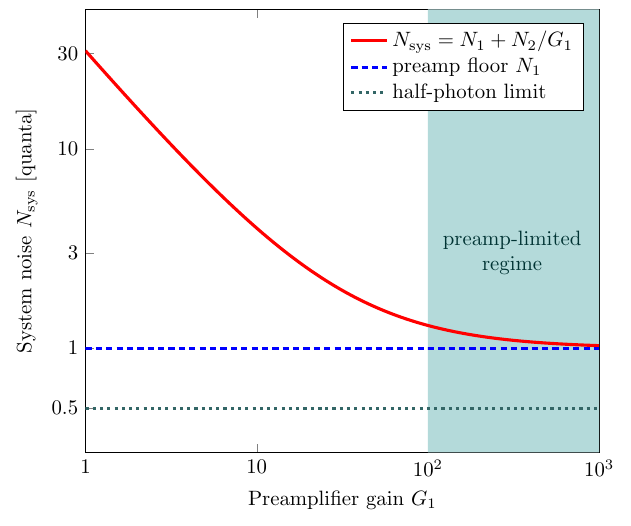}
\caption{System noise referred to the channel
output for representative $N_1=1$ and $N_2=30$ quanta: a preamplifier gain
of 20\,dB or more suppresses the semiconductor stage to a fraction of a
photon, leaving $N_{\mathrm{sys}}$ within about a quantum of $N_1$.}
\label{fig:8}
\end{figure}

\subsection{Nonreciprocity and Isolation}
\label{sec:5:5}

Every amplifier discussed so far in this section is reciprocal: it amplifies noise traveling backward through it just as readily as it amplifies the signal traveling forward. Left unaddressed, this backward gain path lets amplifier noise flow directly onto the sample under measurement, corrupting the very state the amplification chain exists to preserve. The conventional remedy is a nonreciprocal component, a circulator or isolator, inserted between the sample and each amplification stage to break this symmetry.
Conventional circulators achieve this nonreciprocity using a strong, static magnetic field applied to a ferrite element, a mechanism entirely external to the superconducting circuitry it protects. The resulting components are bulky, require magnetic shielding of the very qubits or memories they serve, and are typically stacked several deep within a single readout chain \cite{KB:26:PRX}. 
Even a single, well-specified cryogenic circulator's insertion loss is not negligible against the total loss budget of a channel that starts at the few-photon level. In a state-transfer link built around such a device, the circulator's own loss can rival every other loss mechanism in the link combined \cite{MWM:26:PRAp}.
Stacked across the several circulators a typical chain requires, this loss becomes a direct, first-order reduction in the recovered \ac{SNR} and quantum efficiency.

This cost has motivated a sustained effort to realize nonreciprocity directly within superconducting circuitry, without any applied magnetic field. Several device families have emerged, distinguished by what breaks the time-reversal symmetry in place of the ferrite's magnetic bias. 
One family folds the isolation function into the amplification stage itself. The \ac{JRM}-based mixer underlying the \ac{JPC} can, with an appropriate choice of pumped and idle modes, be configured to amplify in only one direction, acting simultaneously as a preamplifier and a circulator \cite{ASF:13:PRX,ASS:14:PRL,SHN:15:PRX}. A single reconfigurable device of this kind has been shown capable of switching in situ between pure circulation, frequency conversion, and directional amplification, and a related approach achieves broadband isolation purely through frequency conversion \cite{LRP:17:PRAp,RKS:17:PRAp},
with multi-path interferometric variants extending the same principle \cite{ABJ:18:QST}. Deployed directly in place of a conventional circulator within a qubit readout chain, this approach recovers high measurement efficiency by avoiding the loss a passive circulator would otherwise impose \cite{LRP:21:PRL}.

\textls[-2]{A second family achieves circulation without net gain, by modulating the coupling between otherwise degenerate resonator modes in time rather than by parametric amplification. Much as a nonreciprocal optical medium can be built from a moving grating rather than a static magneto-optic material, modulating the coupling amplitude and phase between two modes at the right frequency creates an effective synthetic rotation that a signal follows in one direction but not the other. This modulated-coupling approach is first demonstrated on-chip \cite{KLC:15:PRAp} and later extended to a widely tunable, higher-isolation circulator \cite{CRK:17:PRX}.}

A third family dispenses with any microwave drive whatsoever. Much as a
semiconductor diode passes current in one direction using only a fixed
bias rather than a magnetic field, a ring of Josephson junctions biased by
a purely \ac{DC} current at its center exhibits nonreciprocal microwave
scattering directly, the static current itself supplying the
symmetry-breaking role that a magnetic field plays in a conventional
circulator \cite{MGV:18:PRL}. Since no pump tone or gain medium is
involved, this passive approach circumvents the dynamic-range and saturation
constraints that limit the parametrically driven devices above, and a
refined version of the same design has since pushed insertion loss toward
levels competitive with a conventional ferrite circulator while
substantially relaxing its fabrication tolerances \cite{KLP:25:PRR}.

\textls[-1]{A fourth approach folds isolation directly into the traveling-wave
amplifier geometry. Two recent traveling-wave devices combine broadband
parametric gain with reverse isolation within the same distributed
structure, moving well past the narrow instantaneous bandwidth of earlier
nonreciprocal amplifiers \cite{MME:25:Nat_Elec,RFL:25:Nat_Elec}, while a passive
variant achieves reverse isolation as an intrinsic property of the
amplifying line itself, requiring no additional nonreciprocal element at
all \cite{KB:26:PRX}.
Across all four families, the shared objective is to replace the
fixed, unconditional insertion loss that a magnetic circulator imposes with
an on-chip alternative whose loss, footprint, and bandwidth can be
engineered together with the amplifier it protects.}

\subsection{Amplification-Chain Engineering and System Noise Budget}
\label{sec:5:6}
 
\textls[-1]{The preceding subsections treat each stage of the measurement chain separately: quantum-limited preamplification 
(Sections~\ref{sec:5:1}--\ref{sec:5:3}), the semiconductor stage that follows it (Section~\ref{sec:5:4}), and the nonreciprocal components separating them (Section~\ref{sec:5:5}). What matters for \ac{QMC}, however, is not any one stage's performance but the noise added by the chain as a whole, referred back to the channel output. 
The two-stage relation of \eqref{eq:hemt_noise_suppression} is a special case of the standard
quantum-mechanical cascade formula. For a chain of $n$ stages, each with
power gain $G_i$ and its own added noise $N_i$ referred to its own input,
the total system noise referred to the first stage is}
\begin{equation}
N_{\mathrm{sys}} =
\sum_{i=1}^{n}\frac{N_i}{\prod_{j<i}G_j},
\label{eq:generalized_cascade}
\end{equation}
the quantum analog of the classical Friis formula for cascaded noise
figures \cite{CDG:10:RMP}. Fig.~\ref{fig:8} evaluates
\eqref{eq:hemt_noise_suppression} as a function of the preamplifier gain, showing that
20\,dB or more of first-stage gain suppresses the semiconductor contribution
to a fraction of a photon and leaves $N_{\mathrm{sys}}$ set almost entirely
by the preamplifier's own added noise. This expression draws no distinction between a stage that amplifies and one that attenuates. 
An isolator or a length of lossy cable is simply a stage with $G_i<1$, and it enters the same sum on the same footing as the parametric and 
semiconductor amplifiers around it. Consequently, the same conclusion that governs amplifier ordering governs loss placement as well. 

\begin{figure}[t!]	
\centering
\includegraphics[width=0.95\linewidth]{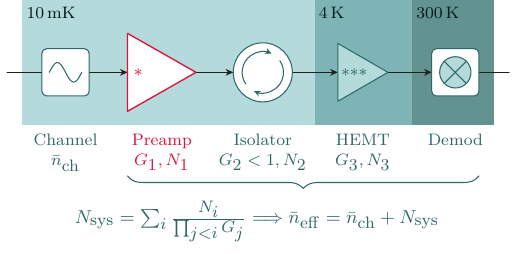}
\caption{\textls[-3]{Amplification chain across the cryostat temperature ladder, in which
the isolator enters \eqref{eq:generalized_cascade} on the same footing as the
amplifiers as a stage with $G_i<1$, and the whole chain collapses onto the
single effective occupation of \eqref{eq:effective_occupation}.}}
\label{fig:9}
\end{figure}

\textls[-1]{Expressed this way, $N_{\mathrm{sys}}$ is already in the same currency as
the channel description of Section~\ref{sec:2:B}. The added-noise number
$N_i$ is defined in Section~\ref{sec:5:1} as a count of quanta referred to
the input, precisely the same quantity that separates a thermal state's
variance from the vacuum. A field leaving the channel with mean thermal
occupation $\bar{n}_{\mathrm{ch}}$, equal to $\lrA{1-\eta}\bar{n}_\mathrm{th}$ for a vacuum input to the channel of Section~\ref{sec:7:3} and passing through the entire
measurement chain is therefore indistinguishable, referred back to the
channel output, from a thermal state of occupation}
\begin{equation}
\bar{n}_{\mathrm{eff}} = \bar{n}_{\mathrm{ch}} + N_{\mathrm{sys}}
\label{eq:effective_occupation}
\end{equation}
with the corresponding vacuum-referenced variance $2\bar{n}_{\mathrm{eff}}+1$
of Section~\ref{sec:2:B} \cite{BV:05:RMP,WPG:12:RMP}. However many stages of
gain and loss the chain contains, the entire engineered chain therefore collapses
to a single number added directly onto the channel's own thermal
occupation. Fig.~\ref{fig:9} shows the chain this analysis describes, with the
attenuating and amplifying stages placed across the cryostat temperature
ladder and the brace marking the reduction of \eqref{eq:generalized_cascade}
to \eqref{eq:effective_occupation}.

\begin{table*}[t!]
\begin{center}
\caption{
Cryogenic stage summary for QMC signal delivery
}
\label{tab:4}

\begin{tabular}{lllll M{0.1}}

\toprule
Stage
& \makecell[l]{Typical\\ temperature}
& \makecell[l]{Dominant\\ heat load}
& Mitigation
& \makecell[l]{Practical\\ constraint}
& Reference \\
\midrule
\midrule

\makecell[l]{Outer\\ vacuum can}
&
300\,K
&
\makecell[l]{Radiative influx from\\ ambient environment}
&
\makecell[l]{Vacuum jacket;\\ outermost radiation shield}
&
\makecell[l]{Sets the reference blackbody\\ load for every downstream stage}
&
\cite{KSK:19:EPJ} \\

\midrule

\makecell[l]{Still/\\ 50\,K shield}
&
$\sim$50\,K
&
\makecell[l]{Radiative load from\\ 300\,K stage; conduction\\ along wiring}
&
\makecell[l]{Copper radiation shield;\\ stainless-steel or\\ cupronickel input coax}
&
\makecell[l]{Line-of-sight aperture\\ must stay within a\\ cm$^2$-scale budget}
&
\cite{KSK:19:EPJ, BVT:11:Cryogenics} \\

\midrule

4\,K stage
&
4\,K
&
\makecell[l]{Conduction; active\\ dissipation of first\\ 20\,dB attenuator;\\ pulse-tube vibration}
&
\makecell[l]{Superconducting NbTi\\ coax below $T_\mathrm{c}$;\\ per-stage heat-sinking}
&
\makecell[l]{Vibration from\\ cryogen-free pulse tubes\\ perturbs phase reference}
&
\cite{RHW:25:EPJ, QZW:26:Nat_Elec, YGF:26:PRL, KPC:24:Nat_Comm} \\

\midrule

Cold plate
&
100\,mK
&
\makecell[l]{Active dissipation of\\ second 20\,dB attenuator\\ ($\sim$10\,$\mu$W)}
&
\makecell[l]{Distributed (not lumped)\\ attenuation; CR-110/\\ Esorb-230 IR filters}
&
\makecell[l]{Cooling power scales\\ as $T^2$; budget tightens\\ sharply below this stage}
&
\cite{DBF:22:EPJ, YLP:17:J_Appl_Phys} \\

\midrule

\makecell[l]{Mixing\\ chamber}
&
\makecell[l]{10--20\,mK\\ (GHz qubits);\\ $\sim$2\,mK floor}
&
\makecell[l]{Radiative leakage through\\ $\mu$m$^2$-scale apertures;\\ residual attenuator dissipation}
&
\makecell[l]{Innermost IR-tight can;\\ filtered coaxial feedthroughs;\\ final 20\,dB attenuator}
&
\makecell[l]{Cooling power only tens\\ to hundreds of $\mu$W\\ total at this stage}
&
\cite{ZDd:22:Cryogenics, WRP:25:JINST, RHC:11:J_Appl_Phys} \\

\midrule

\makecell[l]{Sub-mK\\ extension}
&
$<$2\,mK
&
\makecell[l]{Residual conductive/\\ radiative floor of\\ dilution stage}
&
\makecell[l]{Continuous nuclear\\ demagnetization}
&
\makecell[l]{Required only for MHz-\\frequency (fluxonium) qubits;\\ cyclic duty limits scale}
&
\cite{BGM:24:JPCS, ARJ:23:PRAp, KPJ:25:Cryogenics} \\

\bottomrule
\end{tabular}

\end{center}
\end{table*}

\section{Cryogenic Infrastructure}
\label{sec:6}

Every stage between the mixing chamber and the outside world is a potential source of thermal photons, loss, and decoherence for the propagating microwave mode. Cryogenic infrastructure is therefore not a peripheral engineering concern. It is an integral part of the \ac{QMC} link budget, and each physical imperfection in this chain ultimately manifests as an increase in effective environment occupation or a reduction in transmissivity. Table~\ref{tab:4} summarizes the cryogenic stages for signal delivery in \ac{QMC}, focusing on their typical temperatures, dominant heat loads, mitigations, and practical constraints.

\subsection{Dilution Refrigeration Fundamentals}
\label{sec:6:1}

Dilution refrigeration remains the standard technology for reaching millikelvin temperatures in superconducting quantum systems. Its operation rests on the finite solubility of  $^{3}\mathrm{He}$ in $^{4}\mathrm{He}$, which persists at 6.6\% even as temperature approaches zero~\cite{ZDd:22:Cryogenics,KHS:25:PRAp}. This finite solubility ensures that the dilution process never saturates, unlike evaporative cooling schemes that stall as vapor pressure collapses exponentially. The resulting cooling power scales quadratically with the mixing-chamber temperature. As a consequence, every order-of-magnitude reduction in base temperature costs two orders of magnitude in available cooling power. This scaling law governs nearly all subsequent design choices, from heat-exchanger geometry to the practical floor of approximately 2\,mK for conventional dilution refrigerators~\cite{ZDd:22:Cryogenics}.

\textls[-1]{The required operating temperature is set directly by the target qubit frequency. Ground-state occupation of a microwave mode demands that thermal photon number remain small, which in turn requires temperature to scale linearly with frequency, at approximately 7\,mK/GHz for a thermal occupation of $10^{-3}$. This relation explains the standard 10--20\,mK operating point for GHz-frequency transmon qubits. It also explains two emerging directions in opposite regimes. At higher qubit frequencies, near 20\,GHz, the thermal requirement relaxes substantially, enabling simpler refrigeration architectures operating near 200\,mK. At lower frequencies, such as those of fluxonium qubits in the MHz range, sub-millikelvin cooling becomes necessary, motivating continuous nuclear demagnetization as a complement to dilution refrigeration. In both cases, cooling power and parasitic heat loads require careful balancing across a multi-stage temperature ladder, since radiative and conductive loads fall far more slowly than the $T^2$ cooling power as temperature decreases~\cite{BGM:24:JPCS,RTB:24:PRAp,WRP:25:JINST}.}

Practical implementation therefore reduces to a budgeting problem distributed across each stage of this ladder. Radiative loads scale as the fourth power of the warmest visible surface, making line-of-sight shielding the dominant design constraint at the coldest stages. Conductive loads scale quadratically with temperature, mirroring the cooling power itself, and hence link conductance is sized against the anticipated heat load at each plate. Additional temperature-independent contributions, including vibration from pulse-tube cryocoolers and slow heat release from unannealed metal, further constrain the achievable base temperature in practice. Together, these considerations account for the persistent gap between nominal plate temperature and the effective temperature experienced by a mounted qubit, and they motivate continued development along two directions: nuclear demagnetization for sub-millikelvin operation, and simplified, higher-temperature refrigeration for higher-frequency qubit architectures~\cite{CCC:24:Front_Phys,RHW:25:EPJ}.
 
\subsection{Wiring, Attenuation, and Thermalization}
\label{sec:6:2}
 
\begin{figure}[t!]
\centering
\includegraphics[width=0.98\linewidth]{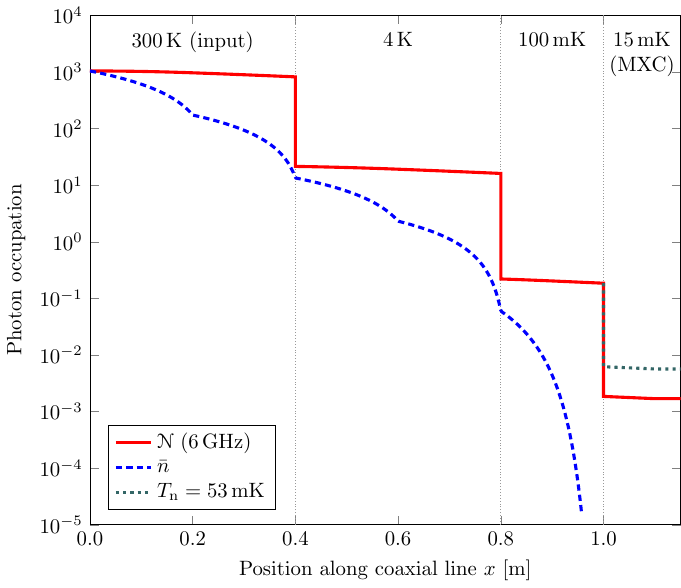}
\caption{Photon occupation at 6\,GHz along a staged, attenuated coaxial line (300\,K to the mixing chamber (MXC)). The occupation $\mathscr{N}$ (solid red) is stepped down by 20\,dB attenuators at the 4\,K, 100\,mK, and MXC stages and relaxes toward the local Bose--Einstein occupation $\bar{n}$ (dashed blue) along the cables. The dotted green line shows the higher floor reached when the MXC attenuator sits at an effective noise temperature of $T_{\mathrm{n}}=53$\,mK}
\label{fig:10}
\end{figure}

\textls[-3]{The dominant strategy for suppressing thermal photon population on control and readout lines is a staged attenuation chain distributed across the fridge's temperature ladder, rather than a single lumped attenuator at the mixing chamber. A recursive radiative-transfer formalism captures this behavior~\cite{DBF:22:EPJ}. Photon occupation $\mathscr{N}\lrA{z,\omega}$ evolves continuously along each coax segment with per-length attenuation $\gamma_{\mathrm{dB}}\lrA{\omega}$ in dB/m toward the local Bose--Einstein occupation $\bar{n}\lrA{\omega,T}$ of \eqref{eq:mean_thermal}} via
\begin{equation}
\frac{\partial\mathscr{N}\lrA{z,\omega}}{\partial z} 
= 
\frac{\ln10}{10}
\gamma_{\mathrm{dB}}\lrA{\omega}
\lrB{\bar{n}\lrA{\omega,T\lrA{z}} - \mathscr{N}\lrA{z,\omega}}.
\label{eq:coax_occupation_transport}
\end{equation}
Discrete resets occur at each attenuator stage of linear power attenuation $\Lambda$, given by
\begin{equation}
\mathscr{N}_{\mathrm{out}} = \frac{1}{\Lambda} \mathscr{N}_{\mathrm{in}}+ \frac{\Lambda-1}{\Lambda}  \bar{n}\lrA{\omega,T}
\label{eq:attenuator_reset}
\end{equation}
where $\mathscr{N}_{\mathrm{in}}$ and $\mathscr{N}_{\mathrm{out}}$ are the values of $\mathscr{N}\lrA{z,\omega}$ immediately before and after the attenuator.
This framework is applied to a representative six-stage ladder (300\,K $\to$ 6\,mK), with 20\,dB attenuators distributed at the 4\,K, cold plate, and mixing chamber stages (see Fig.~\ref{fig:10})~\cite{DBF:22:EPJ}. As a result, the 82--110\,GHz noise photon flux is reduced from $\sim 8.5 \times 10^7$ photons/s (unattenuated) to $\sim 1.4 \times 10^3$ photons/s. 

The formal quantum-information completion of this same physics is supplied separately~\cite{SV:21:EPJP}. An attenuation stage is represented as a Gaussian completely positive map acting on the quadrature vector:
\begin{equation}
\begin{bmatrix}
\M{x}\\ \M{p}
\end{bmatrix}
\to
\sqrt{\eta}
\begin{bmatrix}
\M{x}\\ \M{p}
\end{bmatrix}
+
\sqrt{1-\eta}
\begin{bmatrix}
\M{x}_\mathrm{th}\\ \M{p}_\mathrm{th}
\end{bmatrix}
\label{eq:gaussian_attenuation_map}
\end{equation}
with transmissivity $\eta$ and a thermal ancilla whose quadratures $\M{x}_{\mathrm{th}}$ and $\M{p}_{\mathrm{th}}$ carry occupation $\bar{n}_\mathrm{th} = \bar{n}\lrA{\omega,T}$, rather than a single photon count, that is, \eqref{eq:mean_thermal} evaluated at the temperature of the environment in which the loss occurs. With $\eta = 1/\Lambda$, \eqref{eq:gaussian_attenuation_map} is the covariance-matrix form of the scalar reset \eqref{eq:attenuator_reset}. This formulation captures something occupation-number accounting cannot: coherence loss. The quantum-limited attenuator ($\bar{n}_\mathrm{th} = 0$) preserves the smoothest coherence trajectory across $\eta$, while any finite-temperature stage accelerates coherence decay~\cite{SV:21:EPJP}---a distinction invisible to a pure radiometry treatment, since each warm-stage attenuator degrades quantum coherence, not just classical noise power. Custom CR-110/Esorb-230 absorptive low-pass filters push this suppression further toward $\partial\mathscr{N}/\partial t \ll 1$, targeting frequencies above the aluminum Cooper-pair-breaking gap (82\,GHz) where standard attenuators lack characterized performance. A separate study targets the attenuator's own thermal design~\cite{YLP:17:J_Appl_Phys}: thin-film NiCr attenuators with silver hot-electron heatsinks reach a noise temperature floor of $T_{\mathrm{n}} \le 53$\,mK, validated via qubit dephasing measurements against a \ac{3D} transmon and directly confirming that resistor self-heating---not just Johnson noise---sets the practical attenuation limit at millikelvin stages.

\textls[0]{While attenuation chains manage thermal photon injection through controlled, staged loss, an alternative strategy avoids this injection altogether by eliminating loss at the source. Superconducting NbTi coax appears in this context primarily as a near-lossless microwave channel rather than as a thermalization component. This role is motivated by the same loss-equals-noise logic that governs attenuation chains. In one approach, quantum signals are routed between spatially separated dilution refrigerators through NbTi cable, with run lengths of 1\,m and beyond (rated at 1\,dB/km)~\cite{QZW:26:Nat_Elec,YGF:26:PRL}. This choice is specific: superconductivity below $T_\mathrm{c}$ suppresses both resistive (Ohmic) heating and, critically, the thermal photon injection that a lossy normal-metal line would introduce via the beam-splitter mechanism. This behavior is situated within a broader scaling argument~\cite{RHW:25:EPJ}. For high-density signaling in large qubit-count processors, replacing normal-metal (cupronickel) coax with superconducting cable below its transition temperature is identified as the single highest-leverage intervention for reducing both static (thermal conduction) and active (resistive) heat load on the mixing chamber stage. This replacement is feasible for stages below 4\,K. It is more effective than optimizing cable geometry or material grade within the normal-conducting design space.}

Even with a low-loss transmission medium in place, thermal photons can still reach the cold stage by leaking in from warmer surroundings. This leakage is treated via two complementary channels: free-space (radiative) leakage and guided-mode leakage through wiring. Both are governed by the same Bose--Einstein/Stefan--Boltzmann physics. However, each requires distinct mitigation. On the free-space side, radiative loading is quantified by
\begin{equation}
P_{\mathrm{rad}} = \sigma A \epsilon T^4
\label{eq:radiative_heat_load}
\end{equation}
with $\sigma$ the Stefan--Boltzmann constant, $A$ the exposed surface area, and $\epsilon$ its emissivity, from which concrete area budgets per stage are derived~\cite{WRP:25:JINST}. Mere hundreds of $\mu\mathrm{m}^2$ of unshielded line-of-sight to a 300-K surface exhausts a nanowatt-scale heat budget. In contrast, several $\mathrm{cm}^2$ is tolerable from the still stage. This asymmetry motivates a multi-stage, offset-aperture shield design. The same logic is applied experimentally in a sub-Kelvin Fabry--Perot cavity study~\cite{BGM:24:JPCS}, using cylindrical aluminum shields at each stage (bypassing only the mixing chamber plate) to hold radiated infrared power at the cavity below 1\,$\mu$W, safely under the 100\,mK cooling power budget. On the guided-mode side, this problem is treated as the coaxial analog of the same physics~\cite{DBF:22:EPJ}. Without infrared filtering, unattenuated thermal photons above the superconducting gap propagate down the coax itself rather than through free space. In this view, the stage-resolved photon-flux model introduced above is essentially a leakage budget computed mode-by-mode rather than surface-by-surface.

The same attenuation channel, read the other way, provides a rigorous single-mode description of leakage itself \cite{SV:21:EPJP}: the output mode inherits population from a thermal ancilla at the warmer stage's occupation $\bar{n}_\mathrm{th}$, weighted by $(1-\eta)$---precisely the mechanism the pulse-tube shielding and Fabry--Perot radiation-budget studies manage geometrically (via line-of-sight area) rather than formally. This framework goes one step further than the engineering-focused treatments by deriving closed-form entropy production for this leakage during a subsequent thermalization step. It therefore quantifies not only how many stray photons leak in from a warmer stage, but how much irreversible entropy that leakage generates once the mode re-thermalizes downstream, e.g., at the mixing chamber. None of the engineering-focused studies compute this quantity; it is a genuinely new quantitative axis that this formalism adds.

\subsection{Radiation and Magnetic Shielding}         
\label{sec:6:3}

The attenuation and filtering chain of Section~\ref{sec:6:2} suppresses noise that arrives along the signal lines, but the device remains exposed to radiation coupling through free space. Cryostats therefore nest a series of radiation shields, typically copper cans thermally anchored at the 50\,K and 4\,K stages, that intercept blackbody photons emitted by the warmer stages before they reach the cold plate~\cite{KSK:19:EPJ,BVT:11:Cryogenics,VN:23:EP4265987,CCG:11:APL}. The innermost enclosure, mounted at the mixing chamber, is an infrared-tight can housing the device and its immediate circuitry; apertures are restricted to filtered coaxial feedthroughs, whereby photons well above the operating band cannot reach the chip~\cite{RHC:11:J_Appl_Phys,HCR:12:APL,MPI:25:APRev,GWL:24:Nat_Comm}. This shielding is not a marginal precaution. Stray infrared radiation breaks Cooper pairs and generates quasiparticles in the superconducting film, which manifest as excess loss and reduced coherence~\cite{BWL:11:APL,MNB:12:APL,CP:22:MQT,PZY:22:Nat_Comm,LMY:26:arXiv}. From the communication-theoretic standpoint adopted throughout this survey, such radiative leakage enters the channel model exactly as the attenuator chain does: as an additional thermal-loss mechanism raising the effective environment occupation seen by the propagating mode~\cite{WPG:12:RMP}.

Magnetic shielding addresses a distinct vulnerability. Superconducting circuits respond to flux at the level of a single flux quantum, and ambient or geomagnetic fields are sufficient to nucleate vortices in the superconducting film, shifting resonance frequencies and introducing dissipation~\cite{SHD:09:PRB,NP:14:PRL,BAP:25:APL}. Mitigation is layered. A high-permeability enclosure of mu-metal or Cryoperm surrounds the sample space, redirecting external \ac{DC} and low-frequency field lines away from the protected volume; the permeability of these alloys typically increases as the temperature drops, improving their effectiveness at 4\,K and below~\cite{SCC:13:SRF,WGC:15:SRF,LWJ:24:JLTP,HDL:26:NIMA}. Within it, a superconducting shield of lead or aluminum expels residual flux by the Meissner effect once cooled below its critical temperature~\cite{MPI:25:APRev,GWL:24:Nat_Comm,ZAR:25:PRAp,Y:24:PhD}. The combination of redirection and expulsion routinely brings the residual field at the device to the microtesla scale or lower. Consistency demands that all nearby hardware, including mounts, fasteners, connectors, and attenuators, be specified in non-magnetic form~\cite{H:13:PhD}. Ferrite-based circulators and isolators are a deliberate exception and are discussed as part of the receive chain in Section~\ref{sec:5:5}.

While this shielding is conventionally motivated by qubit coherence, its relevance to \ac{QMC} is broader. The Gaussian sources of Section~\ref{sec:3:1} and the coupling structures of Section~\ref{sec:4:2} are themselves flux-biased: the \ac{JPA} sets its squeezing angle and gain through a \ac{SQUID} loop~\cite{YIW:08:APL,ZMD:13:NJP,PFX:19:Nat_Comm}, and tunable resonators and couplers set their center frequency and external coupling rate the same way~\cite{KKY:19:APRev,CL:07:APL}. Stray field on these elements does not merely dephase a stationary qubit; it drifts the operating point of the squeezer and the coupler, degrading the purity of the generated state and the spectral overlap condition of Section~\ref{sec:4:3}. Magnetic shielding is accordingly a link-budget parameter for \ac{QMC}, not solely a coherence-preservation measure.

\subsection{Thermal Management and Heat-Load Budget}
\label{sec:6:4}

The cooling power available at the mixing chamber is severely limited, typically tens to a few hundred microwatts at base temperature; hence, every element introduced into the cryostat must be accounted for in a heat-load budget~\cite{AGD:22:AISys,JM:24:IEEE_J_JLT,SBT:26:arXiv,JBR:26:Nat_Elec,K:26:arXiv}. The load on a given stage arises from three contributions: passive conduction along coaxial and \ac{DC} wiring and structural supports; active dissipation in attenuators, bias resistors, and the drive power deliberately absorbed on input lines; and radiative influx from warmer stages, already suppressed by the shields of Section~\ref{sec:6:3}. Cryogenic wiring is engineered against the first of these through material selection. Input coaxial lines are commonly stainless steel or cupronickel, whose thermal conductivity is orders of magnitude below that of copper at cryogenic temperatures, while the coldest segments of output lines use superconducting NbTi, which combines negligible insertion loss below its transition temperature with low thermal conductivity in the superconducting state~\cite{YLP:17:J_Appl_Phys,YHZ:19:APL,KSK:19:EPJ,RHW:25:EPJ,KHC:26:JLTP,SBT:26:arXiv}. Each line is additionally heat-sunk at every stage it traverses, whereby the conducted load is removed incrementally where cooling power is abundant rather than arriving intact at the mixing chamber.
 
\textls[-1]{Active dissipation is dominated by the attenuator chain itself, and its distribution across stages is constrained on both sides. A drive tone applied at 0\,dBm to a line carrying the 60\,dB of attenuation required in Section~\ref{sec:6:2} illustrates this constraint, split as 20\,dB at each of the 4\,K, 100\,mK, and mixing-chamber stages. Since the attenuation is cascaded, the first attenuator absorbs almost the entire incident milliwatt, and each subsequent stage sees a power already reduced by two orders of magnitude: the 100\,mK and mixing-chamber attenuators dissipate on the order of ten microwatts each. The cascade thus deposits the bulk of the heat where cooling power is measured in watts, which is precisely the intent. Even so, ten microwatts per line is a substantial fraction of the mixing-chamber budget, which is why the attenuation at base is often reduced relative to an even split, and why duty-cycled or gated drive schemes are used to hold the time-averaged dissipation well below its peak value~\cite{YHZ:19:APL,KSK:19:EPJ,RHW:25:EPJ,VCG:22:ESSCIRC}. The design rule that emerges is to thermalize noise as early as possible without exceeding the capacity of any single stage, subject to the constraint that the final attenuator still deliver a mode occupation $\mathscr{N}_\mathrm{out} \ll 1$ at the device.}

Meeting these budgets at scale is not simply a matter of adding cooling capacity, since the dominant precooling technology carries a coupled penalty. Cryogen-free systems rely on pulse-tube coolers for the 4\,K stage. The oscillating gas flow that produces their cooling power also produces mechanical vibration. This vibration modulates device and cable geometry, thereby introducing a non-thermal noise contribution that degrades coherence and, in the present context, perturbs the phase reference on which coherent reception depends~\cite{KLD:16:RSI,KPC:24:Nat_Comm,BPA:26:PRAp}. Supplementary sub-Kelvin stages such as adiabatic demagnetization refrigeration offer a compact, cryogen-free route to sub-Kelvin operation, though their cyclic duty limits them to short-duration or small-scale use~\cite{ARJ:23:PRAp,KPJ:25:Cryogenics}. The resulting engineering problem is therefore two-sided: increasing cooling capacity and suppressing vibrational disturbance at once. Section~\ref{sec:6:6} addresses how this tension scales to the line counts demanded by large processors.

\begin{figure}[t!]
\centering
\includegraphics[width=0.95\linewidth]{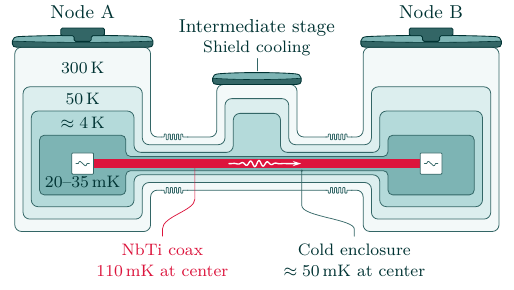}
\caption{Superconducting NbTi coaxial link between two dilution refrigerators (Nodes~A and B) via an intermediate 50\,mK stage. The near-lossless cable, depicted in red, routes the quantum signal (white wave packet) between nodes without the thermal photon injection of a lossy normal-metal line.}
\label{fig:11}
\end{figure}

\subsection{Cryogenic Links Between Refrigerators}
\label{sec:6:5}

The preceding subsections treat the cryostat as a self-contained node. Extending \ac{QMC} beyond a single processor requires joining such nodes, and the thermal argument of Section~\ref{sec:2:B} forbids the obvious approach: a microwave mode traversing a room-temperature waveguide acquires a thermal occupation of order $10^{3}$, destroying any quantum correlation it carries. Direct microwave interconnection therefore demands that the channel itself remain cold along its entire length. The enabling implementation is a superconducting transmission line, typically NbTi coaxial cable, routed through a vacuum-insulated tube whose radiation shields are continuous with those of the cryostats it joins \cite{SSK:23:Nat,NZL:23:Nat_Elec}. Low-loss variants based on pure aluminum coax with on-chip impedance transformers have independently demonstrated quality factors approaching $8.1\times10^{5}$, comparable to the transmon qubits they connect~\cite{NZL:23:Nat_Elec}. Intermediate cooling is supplied either by extending the shield stages of the terminal cryostats or, for longer spans, by a dedicated cryocooler servicing the midpoint of the run.

Demonstrations of this architecture have progressed from meter-scale links joining two dilution refrigerators \cite{MSK:20:PRL} to spans of tens of meters (see Fig.~\ref{fig:11}), and have established deterministic state transfer, remote entanglement generation, and teleportation between qubits residing in physically separate cryostats \cite{MSK:20:PRL,YRG:25:NPJ_QI,ZCB:21:Nat}. A 64-meter cable bus with an ultralow loss of 0.32\,dB/km has been used to demonstrate deterministic teleportation of quantum states and entangling gates between distant superconducting chips, extending the achievable link length by more than an order of magnitude relative to earlier meter-scale demonstrations \cite{QLH:25:SciBull}. In a representative three-cryostat configuration, two nodes separated by several meters are joined by NbTi coaxial cable held near 50\,mK at the midpoint by an intermediate cooling stage, with the terminal nodes at 20--35\,mK \cite{YRG:25:NPJ_QI}. The most consequential finding of this line of work is negative: entanglement across the link survives deliberate warming of the central span to the order of 1\,K. Provided the cable remains superconducting, NbTi retains its transition temperature near 9\,K, and provided it stays shielded from external radiation, the residual thermal occupation of the propagating mode remains negligible even well above the base temperature of the terminal nodes \cite{YRG:25:NPJ_QI}. The stringent millikelvin requirement thus applies to the transmitting and receiving nodes, not to the channel connecting them, which relaxes the cryogenic overhead of a microwave link by a substantial margin. The corresponding channel characterization, namely the loss per unit length and the residual mode occupancy that together define the guided-channel transmissivity, is developed in Section~\ref{sec:7:1}.

Practical deployment nonetheless remains constrained. The combined thermal mass of a multi-cryostat assembly extends cooldown times to the order of days, and the mechanical tolerances of a rigid, thermally contracting cable run grow demanding with length \cite{BDG:22:J_Appl_Phys,QLH:25:SciBull}. These considerations confine all-microwave links to laboratory and, prospectively, intra-facility distances, consistent with the positioning of \ac{QMC} as a short-range, high-fidelity interconnect established in Section~\ref{sec:1:B}. The alternative, transducing microwave states to optical frequencies for transmission through room-temperature fiber, removes the cryogenic constraint on the channel entirely but introduces the conversion efficiency, bandwidth, and added-noise penalties examined as a cross-layer bottleneck in Section~\ref{sec:10:4}. For the modular architectures surveyed in Section~\ref{sec:9:1}, in which superconducting processors are distributed across a small number of refrigerators within one facility, the all-microwave link avoids transduction loss altogether and is presently the more direct route \cite{NZL:23:Nat_Elec}.

\subsection{Scalability and Cryogenic Data Centers}
\label{sec:6:6}

The per-line loads of Section~\ref{sec:6:4} scale linearly with processor size, and this scaling is the constraint that ultimately bounds a single cryostat. Purpose-wired dilution refrigerators are demonstrated operating on the order of fifty qubits at base temperature, with thermal projections placing the ceiling for one cryostat in the range of hundreds to roughly a thousand qubits before cooling capacity and physical feed-through space become binding \cite{KSK:19:EPJ,RHW:25:EPJ}. Two responses are being pursued. The first relocates control generation into the cryostat: cryogenic complementary metal-oxide-semiconductor (CMOS) drive circuits operating at 4\,K synthesize qubit control tones \textit{in situ} and fan out to many channels from a single chip, replacing one room-temperature coaxial line per qubit at a cost of tens of milliwatts per channel, which is tolerable against the watt-scale cooling power available at that stage but which becomes the new limiting resource at large channel counts \cite{PIv:18:IEEE_J_JSSC,XPv:21:Nat,UGI:24:PRXQ}. The second reduces the line count directly through frequency- and time-multiplexed control and readout, exploiting the same orthogonal mode spaces surveyed for encoded photon channels in Section~\ref{sec:4:6}, and through chip-scale replacements for the bulky discrete microwave components that presently dominate the cryostat's usable volume \cite{HAR:18:PRAp,ZT:21:PRAp}. Neither response removes the ceiling so much as raises it, which is what motivates the modular alternative: distributing a computation across several refrigerators joined by the cryogenic links of Section~\ref{sec:6:5}, enabling system size to scale with the number of nodes rather than with the cooling budget of any one of them. The cryostat, on this trajectory, ceases to be a passive laboratory environment and becomes an active platform integrating quantum and classical hardware, whose interconnect requirements are taken up as an application in Section~\ref{sec:9:1}.

\section{Quantum Microwave Transmission and Reception}
\label{sec:7}
While microwave frequencies are widely used in classical communication systems, \ac{QMC} presents unique transmission challenges that necessitate specialized approaches. Unlike classical signals, where thermal noise merely degrades the \ac{SNR}, quantum microwave photons operating at room temperature encounter a substantial thermal photon background that fundamentally threatens the preservation of quantum coherence and entanglement. At microwave frequencies around 5\,GHz, the thermal photon occupancy at room temperature (300\,K) reaches approximately 1,250 photons per mode, in stark contrast to optical frequencies where thermal effects are negligible. This thermal background introduces decoherence mechanisms that destroy quantum correlations, necessitating sophisticated transmission strategies and environmental control measures.

The transmission of quantum microwave states occurs through two primary channels: guided propagation within cryogenic infrastructure and open-air propagation for distributed quantum networks. Each approach presents distinct engineering challenges, from maintaining superconducting properties in guided systems to managing atmospheric losses and impedance matching in wireless transmission. This section examines the theoretical foundations and practical implementations of quantum microwave transmission, analyzing the fundamental limits imposed by environmental factors and presenting strategies for preserving quantum information across various transmission media. Table~\ref{tab:5} compares guided and open-air \ac{QMC} transmission channels, focusing on their media, typical losses, dominant $\bar{n}_\mathrm{th}$ sources, and practical ranges.

\begin{table*}[t!]
\begin{center}
\caption{
Comparison of guided and open-air microwave transmission channels
}
\label{tab:5}

\begin{tabular}{lllll M{0.1}}

\toprule
Channel
& Medium
& \makecell[l]{Typical loss}
& \makecell[l]{Dominant $\bar{n}_\mathrm{th}$ source}
& \makecell[l]{Practical range}
& Reference \\
\midrule
\midrule

\makecell[l]{Guided\\ (coax)}
&
\makecell[l]{Superconducting\\ NbTi coaxial cable}
&
\makecell[l]{$\sim$1\,dB/km\\ near 5--6\,GHz}
&
\makecell[l]{Cryogenic environment; $<$1\,K\\ adds $<$1 photon over km scale}
&
\makecell[l]{Dense intra-cryostat\\ wiring; km scale at 1\,K}
&
\cite{KWM:17:EPJ, YRG:25:NPJ_QI, MJS:25:PRA} \\

\midrule

\makecell[l]{Guided\\ (waveguide)}
&
\makecell[l]{Aluminum WR90\\ waveguide}
&
\makecell[l]{$<$1\,dB/km (8--12\,GHz);\\ $\eta\gtrsim0.999$ over 5\,m}
&
\makecell[l]{Cryogenic environment\\ ($<$20\,mK operation)}
&
\makecell[l]{Inter-cryostat runs; rigid,\\ bulky, large cross-section}
&
\cite{MSK:20:PRL, SSK:23:Nat} \\

\midrule

\makecell[l]{Open-air,\\ terrestrial}
&
\makecell[l]{Free space,\\ ambient atmosphere}
&
\makecell[l]{Atmospheric absorption\\ $<10^{-2}$\,dB/km (clear air)}
&
\makecell[l]{300\,K blackbody;\\ $\bar{n}_\mathrm{th}\approx1.25\times10^3$ at 5\,GHz}
&
\makecell[l]{Hundred-meter scale;\\ thermal-limited}
&
\cite{LRS:20:AQT, FJT:23:PRAp, FKR:23:PRA} \\

\midrule

\makecell[l]{Open-air,\\ inter-satellite}
&
\makecell[l]{Free space,\\ near-vacuum path}
&
\makecell[l]{Negligible\\ absorptive loss}
&
\makecell[l]{Cosmic microwave background;\\ $\bar{n}_\mathrm{th}\approx10$ at 5\,GHz}
&
\makecell[l]{Aperture-limited,\\ pointing-limited} 
&
\cite{GCF:22:PRAp, GPS:24:CP} \\

\bottomrule
\end{tabular}

\end{center}
\end{table*}

\subsection{Guided Channels}
\label{sec:7:1}

\begin{figure}[t!]	
\centering
\includegraphics[width=0.95\linewidth]{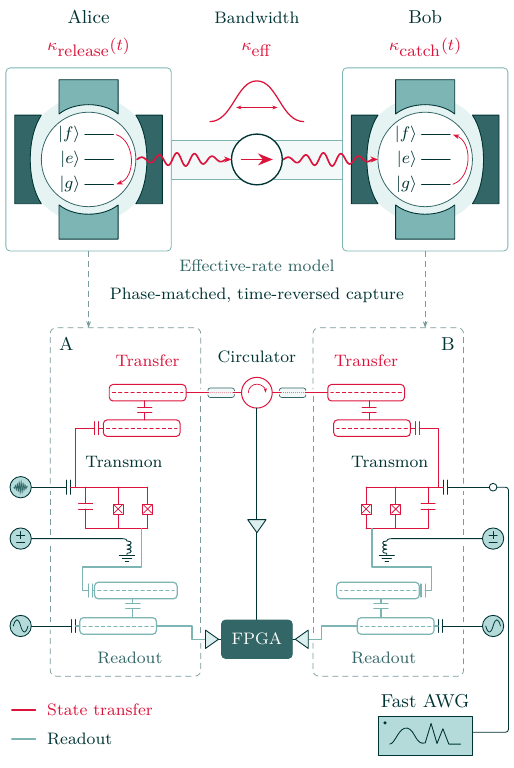}
\caption{Guided quantum microwave state transfer between nodes A (Alice) and B (Bob). Alice's transmon emits a photon of bandwidth $\kappa_\mathrm{eff}$ on the $\ket{f}\to\ket{g}$ transition with coupling rate $\kappa_\mathrm{release}\lrA{t}$; the photon travels through a transmission line with a circulator, and Bob's transmon absorbs it on $\ket{g}\to\ket{f}$ with $\kappa_\mathrm{catch}\lrA{t} = \kappa_\mathrm{release}\lrA{-t}$. Lower panels: circuit of each node, with readout processed by a shared FPGA and Bob's drive from a fast AWG.}
\label{fig:12}
\end{figure}

For a \ac{CV} link, a guided channel is characterized by two quantities: the power transmissivity $\eta$ and the mean occupation $\bar{n}_\mathrm{th}$ of the environmental mode mixed into the transmitted field (see Fig.~\ref{fig:12}). The Gaussian formalism of Section~\ref{sec:2:B} treats propagation as a beam-splitter interaction with a thermal reservoir, under which an input covariance matrix $\M{V}$ transforms as $\M{V} \to \eta \M{V} + \lrA{1-\eta}\lrA{2\bar{n}_\mathrm{th}+1}\M{I}$, where $\M{I}$ is the identity matrix~\cite{UAA:26:RMP}. Guided propagation in the microwave band is attractive since both quantities can be engineered: superconducting media place $\eta$ close to unity over laboratory distances, while operation within the cryogenic infrastructure of Section~\ref{sec:6} holds $\bar{n}_\mathrm{th}$ far below the value implied by the ambient environment. This second requirement is not automatic: below a crossover temperature of order $0.2\,\hbar\omega/k_\mathrm{B}$, thermal noise falls well below the vacuum-noise floor and the channel approaches quantum-limited operation, whereas above it, the added thermal photons dominate the output state regardless of how close $\eta$ is brought to unity~\cite{CO:24:arXiv,VKV:24:Nat_Comm}.

Superconducting coaxial cable, typically NbTi, is the more common choice. Below its transition temperature the center conductor carries the signal with negligible resistive loss, and measured attenuation reaches the order of 1\,dB/km near 5--6\,GHz \cite{KWM:17:EPJ,YRG:25:NPJ_QI}. At these loss rates, propagation over kilometer-scale distances at a 1\,K environmental temperature adds on average less than one thermal noise photon to the signal~\cite{YRG:25:NPJ_QI,MJS:25:PRA}. The same material properties that make NbTi attractive electrically also make it attractive thermally, since its thermal conductivity in the superconducting state is low, and the resulting cable serves simultaneously as a low-loss channel and a weak thermal link, a dual role already exploited in the output wiring of Section~\ref{sec:6:2}. Rectangular waveguide offers comparable performance by a different route. An aluminum WR90 guide operated below 20\,mK achieves attenuation below 1\,dB/km across the 8--12\,GHz band, which over a five-meter span corresponds to a total power loss of order $10^{-3}$, or $\eta \gtrsim 0.999$ \cite{MSK:20:PRL,SSK:23:Nat}. Attenuation in both media grows with frequency, reflecting increasing surface-resistance and dielectric-loss contributions; superconducting waveguides operated near their transition temperature nonetheless maintain attenuation as low as a few times $10^{-4}$\,dB/cm at millimeter-wave frequencies, sustaining the low-loss regime well beyond the microwave band proper~\cite{KKK:08:JLTP,K:26:SuSc}. Rectangular waveguide is also the medium used in the multi-cryostat links whose thermal engineering is discussed in Section~\ref{sec:6:5}.

The two media are therefore comparable in loss and are distinguished instead by practical considerations. Coaxial cable is flexible, compact, and broadband down to \ac{DC}, which suits dense wiring within a single cryostat where hundreds of lines compete for feedthrough space. Rectangular waveguide is bulky and cut off below its dominant-mode frequency, but offers larger cross-section, lower dielectric participation, and mechanical rigidity over long spans, which favors it for the inter-cryostat runs of Section~\ref{sec:6:5}. In both cases the residual thermal contribution is set not by the loss coefficient alone but by the physical temperature of the medium at which that loss occurs: an identical $\eta$ yields a very different output state depending on whether the absorbed fraction is replaced from a millikelvin or a kelvin-scale reservoir~\cite{KWM:17:EPJ}. This coupling between the attenuation profile and the temperature profile along the link is what makes the guided quantum channel distinct from its classical counterpart, and it is formalized in the channel models we discuss in Section~\ref{sec:7:3}.

\subsection{Open-Air and Satellite Channels}
\label{sec:7:2}

\begin{figure}[t!]	
\centering
\includegraphics[width=0.95\linewidth]{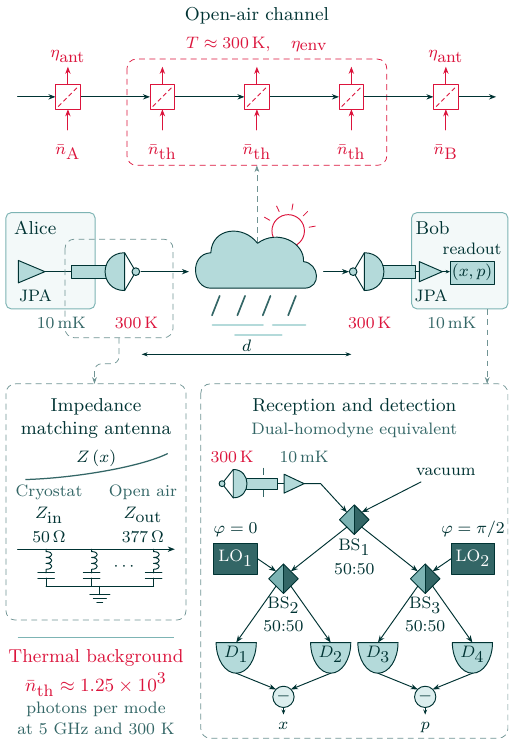}
\caption{\textls[-1]{Open-air transmission of a quantum microwave signal between two cryogenic nodes, Alice and Bob, over a distance $d$. The 300-K channel is modeled as a cascade of lossy beam splitters ($\eta_{\mathrm{env}}$)  that couple the signal to thermal modes of occupation $\bar{n}_{\mathrm{th}}$. Impedance-matching antennas ($50\,\Omega \to 377\,\Omega$) couple the signal in and out, and dual-homodyne detection recovers $\M{x}$ and $\M{p}$.}}
\label{fig:13}
\end{figure}

\textls[0]{Where guided propagation is impractical, the microwave band admits open-air transmission in the same manner as classical wireless communication (see Fig.~\ref{fig:13}). The transformation is unchanged from Section~\ref{sec:7:1}, but both of its parameters degrade sharply. The environment is no longer a millikelvin reservoir, since the Bose--Einstein occupation of Section~\ref{sec:2:B} at 5\,GHz and 300\,K implies $\bar{n}_\mathrm{th} \approx 1.25\times10^{3}$; every photon lost to the channel is therefore replaced from a bath containing more than a thousand quanta per mode~\cite{LRS:20:AQT,FJT:23:PRAp}. This single figure sets the character of the terrestrial open-air channel and explains why quantum correlations survive only over ranges at which $1-\eta$ remains extremely small. It is also the parameter with no optical analog: at 1,550\,nm (193\,THz) and 300\,K, \eqref{eq:mean_thermal} gives $\bar{n}_\mathrm{th} \approx 3.7\times10^{-14}$; an optical free-space link thus mixes in what is effectively vacuum regardless of ambient temperature~\cite{SFD:18:IEEE_CAMA,GCF:22:PRAp}.}

Propagation loss itself is comparatively benign in the lower microwave bands. Atmospheric absorption is governed by molecular resonances, principally the water vapor line near 22\,GHz and the oxygen complex near 60\,GHz, between and below which the atmosphere presents transmission windows with specific attenuation well under $10^{-2}$\,dB/km in clear conditions \cite{FKR:23:PRA}. Operating in the 1--10\,GHz range native to superconducting processors therefore incurs negligible absorptive loss over the distances of interest, and confers a further advantage over optical free-space links: microwave propagation is largely insensitive to turbulence-induced beam wander and scintillation, and is unaffected by daylight background \cite{GPS:24:CP}. The dominant loss mechanism is instead geometric. Diffraction sets a beam divergence of order $\lambda/D$ for an aperture of diameter $D$, and the microwave wavelength exceeds the optical by roughly four orders of magnitude; achieving comparable collection efficiency therefore demands correspondingly larger apertures. Whereas the terrestrial link is limited by the thermal background above, the diffraction-limited geometry is what ultimately bounds the long-range case.

\textls[-1]{Coupling the signal out of the cryostat and into free space introduces a further constraint peculiar to the quantum setting. The interface has to reconcile the 50-$\Omega$ characteristic impedance of the cryogenic transmission line with the 377-$\Omega$ impedance of free space, and any residual mismatch reflects signal power back into the cryostat, contributing directly to the effective channel loss \cite{GS:22:QJ}. While classical links recover such losses by amplification, quantum microwave links cannot, since the amplification chain of Section~\ref{sec:5} adds at least half a quantum of noise and thereby degrades precisely the correlations the link exists to distribute. The antenna therefore needs to achieve its match passively, through a tapered impedance profile $Z\lrA{x}$, where $x$ is the position along the antenna, realized in the geometry of a horn or equivalent structure. Its coupling efficiency enters the link budget as a fixed, irrecoverable factor alongside the propagation term. Section~\ref{sec:7:3} quantifies this coupling penalty.}

These two loss mechanisms, thermal and geometric, weigh differently in the two deployment regimes previewed in Section~\ref{sec:1:C}. Terrestrial ground-to-ground links operate in the full room-temperature background and are consequently confined to the hundred-meter scale, well short of the range at which diffraction would become the binding constraint. Meanwhile, for the case of inter-satellite links, the relevant environment is the cosmic microwave background at 2.7\,K, for which $\bar{n}_\mathrm{th} \approx 10$ at 5\,GHz and the near-vacuum path contributes no absorptive loss at all \cite{GCF:22:PRAp,GPS:24:CP}. The thermal penalty that dominates on the ground is thus substantially relieved in orbit, leaving aperture size and pointing as the limiting engineering problem. The space environment is, in this narrow sense, better matched to quantum microwave transmission than the terrestrial one, which is a reversal of the situation for optical links.

\subsection{Channel Models and Link Budgets}
\label{sec:7:3}

\textls[-1]{Both the guided and open-air channels of the preceding subsections admit the same formal description. Propagation over a lossy medium is modeled as an infinite sequence of beam-splitter interactions, each mixing the propagating mode with a local thermal reservoir of occupation $\bar{n}_\mathrm{th}$, and this sequence collapses to a single effective beam splitter of transmissivity $\eta$ and occupation $\bar{n}_\mathrm{th}$, the latter being the loss-weighted average when the temperature varies along the path, exactly the pair introduced in Section~\ref{sec:7:1} and formalized as a Gaussian completely positive map in Section~\ref{sec:6:2}~\cite{SV:21:EPJP}. For a medium of specific attenuation $\gamma$ over a path length $d$,
\begin{equation}
\label{eq:guided_transmissivity}
\eta = e^{-\gamma d}
\end{equation}
where $\gamma$ is expressed in natural units of inverse length; a value $\gamma_\mathrm{dB}$ quoted in dB per unit length converts as $\gamma = \lrA{\ln 10/10}\,\gamma_\mathrm{dB}$, as in \eqref{eq:coax_occupation_transport}, whereby the loss fraction is $1-\eta = 1-e^{-\gamma d}$. The transmissivity relation \eqref{eq:guided_transmissivity} captures the attenuation of the signal power; the accompanying injection of thermal quanta is governed separately by $\bar{n}_\mathrm{th}$, the occupation of the environment at which that attenuation occurs, per the covariance transform of Section~\ref{sec:7:1}. Together, the pair $\lrA{\eta,\bar{n}_\mathrm{th}}$ is the form in which the physical layer presents itself to the protocols of Section~\ref{sec:8}.

For an open-air link the antenna interface of Section~\ref{sec:7:2} contributes a further, distance-independent transmissivity factor $\eta_\mathrm{ant}$, set by the impedance profile $Z\lrA{x}$ of the horn or equivalent matching structure. The two terms compose multiplicatively,
\begin{equation}
\label{eq:total_transmissivity}
\eta_\mathrm{total} = \eta_\mathrm{ant}\,e^{-\gamma d},
\end{equation}
which makes explicit why passive impedance matching is not a refinement but a first-order design constraint: a fixed coupling penalty at the interface is equivalent to shortening the usable link by $-\ln\lrA{\eta_\mathrm{ant}}/\gamma$, and unlike the propagation term, it cannot be recovered by lengthening or shortening the path.
Applying this model to the open air requires a value for $\gamma$, which depends on atmospheric composition and therefore on prevailing conditions. Analyses of microwave entanglement distribution and teleportation over terrestrial links accordingly evaluate the achievable range condition by condition, assigning a specific attenuation to each of clear air, precipitation, and haze, and reporting the distance at which a chosen figure of merit, typically a teleportation fidelity of 0.5, is no longer attained~\cite{GCF:22:PRAp,FKR:23:PRA,GPS:24:CP,WZX:25:Phys_Scr}. Such analyses place the clear-air range at the few-hundred-meter scale, with precipitation the most consequential degradation and haze comparatively minor. These figures are condition-specific point estimates rather than general link budgets, since each follows from a particular fidelity criterion, operating frequency, and set of assumptions about source squeezing and antenna efficiency.} 

\textls[-1]{This range of results, however, represents the limit of what the existing literature provides. Every treatment surveyed above models the channel as static: a fixed attenuation coefficient is assumed for each condition, and a single deterministic range follows. Classical microwave engineering has long recognized that terrestrial wireless channels are not static but stochastic, with multipath, shadowing, and time-varying atmospheric conditions rendering the received amplitude a random variable whose distribution, rather than whose mean, governs link reliability. The corresponding apparatus, namely fading distributions, outage probability, ergodic rates, and fade margins, is standard in classical link design and has no counterpart for quantum microwave channels. Consequently, the ranges quoted throughout this section characterize expected behavior under nominal conditions and say nothing about the probability that entanglement or key generation fails in any given transmission interval. Section~\ref{sec:10:2} identifies the lack of a stochastic channel characterization for open-air \ac{QMC} as an open problem, and Section~\ref{sec:10:7} takes it up as a research direction.}

\subsection{Coherent Reception}
\label{sec:7:4}

\textls[-1]{No microwave photon-number-resolving detector operates at scale with the efficiency of an optical avalanche photodiode. For this reason, linear-amplification quadrature-detection chains have been developed as the microwave-hardware realization of the homodyne and heterodyne measurements introduced in Section~\ref{sec:2:C}. These chains are engineered to survive and be calibrated against the added noise of the cryogenic amplifier chain \cite{KKY:19:APRev,EBW:12:PRA}. Phase coherence between the \ac{LO} and the state-preparation drives is the dominant engineering constraint, since any \ac{LO} phase noise or drift appears directly as excess variance in the reconstructed quadratures. The standard solution generates all coherent tones from a single microwave source referenced to a common clock. Homodyne operation sets the \ac{LO} on resonance with the signal mode and locks their relative phase, whereby a single mixer output reports one fixed quadrature; heterodyne operation instead detunes the \ac{LO} from the signal by an intermediate frequency, and the down-converted signal is digitized and demodulated by digital \ac{IQ} processing to recover both quadratures simultaneously, at the added vacuum-unit noise cost derived in Section~\ref{sec:2:C}. Thermal drift over minutes to hours is corrected by an active phase-stabilization loop, alongside independent gain and loss stabilization~\cite{LYT:19:ChinPhysB,S:21:PhD,ALC:26:PRL}.}

Since a linear cryogenic amplifier adds a fixed amount of noise referred to its input, every receiver chain is calibrated in absolute photon-number units. The vacuum state serves as the natural, always-available standard for this calibration~\cite{CDG:10:RMP,SSC:24:IJMWT}. The established procedure compares the vacuum noise floor against a characterized reference signal, yielding the system noise number and overall quantum efficiency~\cite{JHD:25:PRAp,LSG:26:arXiv}. Planck spectroscopy, a complementary method, sweeps a calibrated thermal source through a range of mean photon numbers to extract the noise properties of each amplification stage~\cite{MMD:10:PRL,GRY:25:PRAp}. A more recent, device-agnostic protocol combines thermal-noise spectroscopy with scattering-parameter calibration to jointly extract noise temperature and gain, without assuming a device model \cite{CAG:26:arXiv}.

A dual-path receiver splits the itinerant field across two independent chains, cross-correlated to cancel added noise. This architecture is first demonstrated for squeezed and entangled itinerant fields~\cite{MDM:10:PRL,MDD:12:PRL,DMZ:14:NJP}. A parallel architecture combines the signal and idler outputs of a non-degenerate \ac{JPA} and detects all four quadrature components simultaneously. This approach confirms strong noise correlation near the \ac{SQL}~\cite{FRM:12:PRL,UKK:24:Front_Phys,B:10:MS,KvU:21:SuSc}. A follow-up experiment certifies genuine entanglement even at substantial per-channel loss. Since a propagating mode cannot be stored and repeatedly probed, tomography of the itinerant state instead reconstructs the density matrix or Wigner function from statistical moments of continuous quadrature data~\cite{KKM:15:PRA,EBL:11:PRL,EBL:11:PRL2,CKS:25:arXiv}.

Across these elements, the literature converges on a consistent engineering philosophy. Every quantitative claim rests on a phase-coherent \ac{LO} chain, \textit{in situ} vacuum calibration, and receiver redundancy that lets the experiment self-calibrate its own added noise. This philosophy is, however, fundamentally analog. Every quantity is reconstructed statistically from repeated measurement, rather than registered as a discrete click on a single trial. A complementary line of receiver development instead targets photon counting directly~\cite{EBW:12:PRA,EBL:11:PRL,MCK:11:PRL,KEK:25:arXiv}; Section~\ref{sec:7:5} turns to this alternative approach.
 
\subsection{Microwave Single-Photon Detection and Counting}
\label{sec:7:5}

\textls[-1]{Single-photon detection is substantially harder in the microwave domain than at optical frequencies. A microwave photon carries an energy four to five orders of magnitude below that of a visible photon. As a result, it is easily masked by thermal fluctuation unless the detector operates at millikelvin temperature. Early circuit \ac{QEDyn} experiments infer photon presence indirectly through the homodyne/heterodyne detection surveyed in Section~\ref{sec:7:4}, an analog measurement rather than true photon counting. As quantum communication and dark-matter-search proposals have matured, however, the absence of a true single-photon detector has been identified as a major obstacle. This gap motivates the development of dedicated \acp{SMPD}~\cite{ILK:16:Nat_Comm,BLS:11:NPh,LvL:13:PRD,SSJ:16:CRPhys}.}

\textls[0]{A \ac{JJ}-based threshold detector exploits the switching of a current-biased junction from its metastable superconducting state to a finite-voltage state when photon-induced excitation drives escape over the junction's effective barrier. Reported implementations include an aluminum junction characterized using a 9-GHz microwave signal \cite{RPG:20:BJNano}, and the tunable Josephson escape sensor, a bolometric platform proposed for gigahertz single-photon detection and dark-matter-related applications \cite{PLB:20:PRAp,PRG:22:NPJ_QI}. More recently, an underdamped \ac{JJ} is used to detect individual 14-GHz thermal photons emitted by a microwave cavity \cite{PGC:25:Nat_Comm}. That implementation achieves an efficiency of up to $45\pm5$\% and a dark-count rate as low as 0.1\,Hz, but requires a 2--10\,ms reset dead time set mainly by filtering and readout electronics \cite{PGC:25:Nat_Comm}. This class can register a switching event without a continuous quantum-limited amplification chain, but detection is destructive and its efficiency depends sensitively on bias, dissipation, and the electromagnetic environment \cite{PMV:12:PRB,RPG:20:BJNano}.}

\textls[-1]{A qubit-based detector maps the presence of a microwave photon onto the state of a superconducting qubit. In a destructive implementation, an incoming photon is irreversibly converted into a transmon excitation and the qubit is subsequently read out \cite{BTP:24:PRAp}. A cyclically operated realization reports a detection efficiency of $\zeta=0.43$ and an operational dark-count rate of $R_\mathrm{dc}=85$\,s$^{-1}$ \cite{BTP:24:PRAp}. Alternatively, a \ac{QND} detector uses a photon-number-dependent conditional phase shift of a qubit, enabling inference of photon presence while preserving the photon with high probability. A foundational cavity experiment demonstrates approximately 90\% \ac{QND} character for single microwave photons \cite{JRH:10:NPh}. Extending this protocol to an itinerant photon is more demanding; one realization reports a quantum efficiency of 0.84 together with a photon survival probability of 0.87 \cite{KKT:18:NPh}. Such \ac{QND} detection is valuable when the post-measurement photon remains a resource for a quantum-memory or networking protocol, whereas destructive photon counting is sufficient for many sensing applications.

A hybrid semiconductor-superconductor detector, namely a double-quantum-dot charge qubit embedded in a high-impedance cavity, represents the current efficiency frontier. A recent implementation reports an efficiency approaching 70\%. This class remains lab-scale, but it suggests a route toward integrated, scalable microwave photodetection~\cite{OJT:26:SA,WV:17:PRA,KPL:21:Nat_Comm}. Across architecture families, reported \ac{SMPD} efficiency spans roughly 40--70\%. This range trails the optical benchmark of superconducting nanowire and transition-edge detectors, which routinely exceed 90\%. This gap collectively constitutes the photodetection bottleneck constraining protocols such as heralded entanglement distribution and certain bosonic error-correction codes, a limitation we discuss in Section~\ref{sec:10:3}.}

\subsection{Emerging Receiver Frontiers}
\label{sec:7:6}
 
\textls[-1]{The conceptual origin of microwave \ac{QND} detection predates the circuit \ac{QEDyn} implementations of Section~\ref{sec:7:5}. A  cavity-\ac{QEDyn} demonstration holds a single microwave photon captive between two superconducting mirrors for timescales approaching one second, using circular Rydberg atoms sent through the cavity one at a time as dispersive probes~\cite{GBD:07:Nat}. Each atom acquires a phase shift proportional to the photon number present, without absorbing the photon itself, whereby repeated atomic measurements track a single photon's birth and decay in real time~\cite{GKG:07:Nat}, or, via Bayesian state estimation across successive atoms, collapse an initially uncertain field onto a definite photon number~\cite{GBD:07:Nat,BBG:08:PRL}. This scheme establishes the dispersive atom-field coupling as a general mechanism for measurement without absorption, and it is the conceptual ancestor of the qubit-based \ac{QND} detectors surveyed in Section~\ref{sec:7:5}.}

The same dispersive coupling, applied to an ensemble of atoms rather than a single probe, underlies the \ac{QRAR}. A room-temperature vapor cell, typically rubidium, is driven by two optical fields to establish \ac{EIT}, producing a narrow transmission window within an otherwise opaque medium~\cite{SSK:12:NPh}. An applied microwave field couples two Rydberg states and splits this transmission window via the Autler--Townes effect, with a splitting set only by the field amplitude and fundamental atomic constants. This splitting requires no external calibration, since it is SI-traceable by construction~\cite{SPB:24:NRP}. Introducing a second, stronger microwave field as an \ac{LO} converts the atomic ensemble into a superheterodyne receiver, sensitive to the phase of the target field in addition to its amplitude, through the same mixing principle used in a classical heterodyne receiver~\cite{JHM:20:NPh}. Successive demonstrations have pushed the sensitivity of the \ac{QRAR} from tens of $\mu$Vcm$^{-1}$Hz$^{-1/2}$ to a few nVcm$^{-1}$Hz$^{-1/2}$~\cite{SSK:12:NPh,TLW:24:SA,XCL:26:arXiv}, approaching the atomic \ac{SQL} set by projection noise.

The \ac{QRAR} and the cavity-\ac{QEDyn} photon-counting scheme that preceded it share a common physical mechanism, applied to different regimes. Both rely on a dispersive shift imprinted on an atomic probe by a microwave field the atom does not absorb. The original scheme addresses a discrete question, namely the photon number of a field confined to a high-Q cavity, whereas the \ac{QRAR} addresses a continuous one, namely the amplitude and phase of a propagating field in real time. In this sense, the atomic ensemble functions as a phase-sensitive antenna built from individually quantum-coherent elements, extending the same dispersive measurement principle from single-photon counting to \ac{CV} field sensing. This shared mechanism connects the \ac{QRAR} directly to the coherent-reception architectures of Section~\ref{sec:7:4}, for which it offers a room-temperature, atom-based alternative to the cryogenic, amplifier-based chains.

\section{\ac{QMC} Protocols}
\label{sec:8}

\textls[-1]{Realizing a functional microwave quantum network requires more than entangling and controlling individual qubits. It requires, in addition, a set of protocols that turn that the underlying hardware into reliable communication primitives. This section reviews the protocols developed for this purpose in the microwave domain. We discuss the establishment and refinement of shared entanglement between nodes, the deterministic transfer of quantum states across a network, the teleportation of unknown states using a shared entangled resource, and the distribution of information-theoretically secure classical keys built on these same quantum resources.}

\subsection{Entanglement Distribution}
\label{sec:8:1}

\textls[-1]{Entanglement distribution is the process of establishing a shared entangled state between two or more physically separated nodes, and forms the foundational service on which higher-level microwave quantum-network functionality is built. In its simplest form, this process reduces to two sequential tasks: a source node first generates an entangled state, and that state (or one half of it) is then conveyed to the target node over a physical channel while being routed to the correct destination within a network of multiple nodes. Since transmission unavoidably degrades entanglement quality, the resulting distributed states are typically not yet suitable for direct use. We discuss the complementary protocols of entanglement distillation and entanglement swapping, which respectively restore fidelity and extend the effective distribution range, in Sections~\ref{sec:8:2} and~\ref{sec:8:3}.}

\subsubsection{Entanglement Generation}
\label{sec:8:1:1}

A microwave entangled state is generated deterministically by shaping an itinerant photon into a time-symmetric wavepacket such that a receiving node can reabsorb it with near-unit probability \cite{CZK:97:PRL}. The catch-and-release implementations of this scheme generate entanglement on demand between remote transmon qubits~\cite{KMW:18:Nat} and between remote microwave cavity memories~\cite{ABP:18:NPh}. A second route heralds the entanglement through a joint measurement on the emitted field, which reduces sensitivity to transmission loss \cite{NSH:16:PRX}. A third route combines two orthogonally squeezed \ac{JPA} outputs on a hybrid ring, directly producing a path-entangled two-mode squeezed state, with entanglement carried in the cross-correlated quadratures \cite{FPL:18:SR}.

\subsubsection{Transmission and Routing}
\label{sec:8:1:2}

Guided superconducting channels remain the most widely implemented laboratory-scale distribution schemes. A rectangular waveguide connecting two dilution refrigerators, cooled well below the superconducting transition and fitted with the same time-symmetric shaping used for photon capture, enables deterministic state transfer and on-demand entanglement generation between millikelvin nodes \cite{MSK:20:PRL}, motivated by earlier link-budget theory for thermal microwave networks \cite{XZJ:17:PRX}. Coaxial cryolinks extend this guided approach to longer node-to-node separations while characterizing the accompanying transmission loss and thermal-photon budget \cite{YRG:25:NPJ_QI}. Coaxial cryolinks also show that entanglement distribution tolerates a thermal channel section as long as intrinsic losses stay low \cite{YGF:26:PRL}.

Open-air transmission relaxes the requirement of a continuously superconducting channel at the cost of coupling the propagating state to a room-temperature and lossy environment. Such transmission is achieved by matching a cryostat's output impedance to free space with a tapered antenna. This proposal also extends the channel into terrestrial and satellite links, although the maximum distribution distance is limited by thermal noise \cite{GCF:22:PRAp,GPS:24:CP}.
A waveguide or antenna moves a signal between two fixed endpoints, but a network requires directing entanglement to a chosen one of several nodes. Chiral photon emission, where quantum interference between two coupled emitters constrains propagation to a single direction on demand, provides this routing primitive without resorting to lossy nonreciprocal components \cite{KAS:23:NPh}.

\subsection{Entanglement Distillation}
\label{sec:8:2}

As previously discussed, transmission degrades entanglement quality regardless of channel type; a distribution pipeline therefore generally needs a step that trades resource copies or success probability for higher fidelity. Three distinct families of \ac{CV} operations serve this role: noiseless linear amplification, which is inherently probabilistic and requires efficient photon counting; Gaussian distillation, which de-Gaussifies a state through paired beam splitters and conditional photon detection and can only asymptotically restore Gaussianity over repeated iterations; and photon subtraction applied directly to lossy \ac{TMST} states \cite{GCF:22:PRAp}. For microwave entanglement distillation, photon subtraction increases entanglement in the short-distance, low-squeezing regime, but the achievable gain is sensitive to photodetector efficiency.

\subsection{Entanglement Swapping}
\label{sec:8:3}

\begin{figure}[t!]	
\centering
\includegraphics[width=0.95\linewidth]{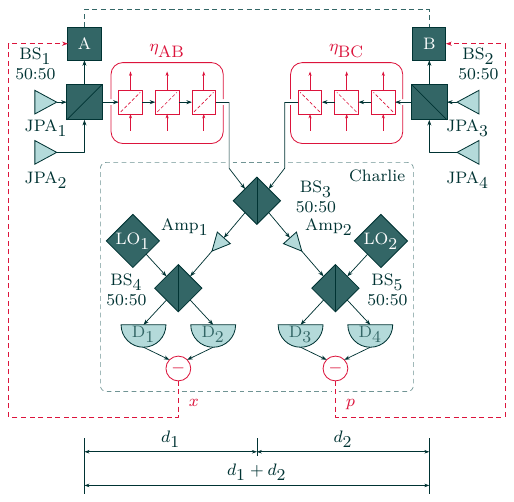}
\caption{CV entanglement swapping between remote nodes $\mathrm{A}$ and $\mathrm{B}$ via independent lossy thermal microwave channels with transmissivities $\eta_\mathrm{AC}$ and $\eta_\mathrm{BC}$. Charlie performs a Bell-state measurement, consisting of a balanced beam splitter followed by dual homodyne detection, to project the surviving entanglement onto the $\mathrm{A}$--$\mathrm{B}$ pair.}
\label{fig:14}
\end{figure}

\textls[-1]{Swapping combines two pairwise-entangled links sharing a common intermediate node into a single link between the two end nodes, usually without either end's mode ever propagating past the middle node (see Fig.~\ref{fig:14}). The Gaussian formalism for optimal \ac{CV} entanglement swapping is established for the general \ac{TMS} state \cite{HL:11:PRA}. For the microwave regime, this protocol involves two \ac{TMST} pairs shared by three parties consisting of Alice, Charlie, and Bob, where Alice and Bob each share a \ac{TMST} pair with Charlie. Projecting Charlie's two received modes onto a joint homodyne basis extends the maximum entanglement-preserving distance relative to direct two-party distribution, though the benefit appears only in the low-negativity, large-distance regime \cite{GCF:22:PRAp}. Swapping also generates entanglement by combining two independently prepared microwave-optical entangled pairs and interfering their optical modes on a balanced beam splitter followed by homodyne detection, producing microwave-microwave entanglement without either microwave mode having interacted directly \cite{ZWF:22:PRAp}. Meanwhile, purely in the microwave domain, entanglement swapping between propagating microwave fields has been demonstrated in a nondegenerate Josephson-mixer entangler, with the swapped resource then used for coherent-state teleportation \cite{ASJ:25:PRX}.}

\subsection{Quantum State Transfer and Remote Entanglement of Nodes}
\label{sec:8:4}

Deterministic state transfer transmits an arbitrary itinerant quantum state from a sending node to a receiving node on demand using the time-symmetric photon shaping of Section~\ref{sec:4:4}. One method stores and retrieves the transferred state directly in a transmon qubit via a cavity-assisted Raman process, favoring short protocol duration and high single-shot fidelity \cite{KMW:18:Nat}. Another method stores the state in the larger Hilbert space of a microwave cavity memory, trading some transfer efficiency for the ability to encode multiple photons in the process and allowing for bosonic error-correcting codes \cite{ABP:18:NPh}. A third variant entangles two transmons directly through a two-photon Raman transition, avoiding any intermediate storage step and cavity memories entirely \cite{CZN:18:PRL}. Subsequent theoretical work unifies these methods within a common input-output framework, showing that the same pulse-shaping control remains near-optimal even in the few-mode, short-link regime where a naive continuum treatment would not be expected to hold, and uses the state-transfer primitive to construct genuinely universal two-qubit gates that outperform adiabatic and direct-swap alternatives at comparable infidelity \cite{PPR:22:PRAp}.

Extending this primitive from a single qubit pair to a network requires scaling along several axes at once. Transferring multi-qubit states between nodes that each host several interconnected qubits enables the distribution of a \ac{GHZ} state spanning two chips \cite{ZCB:21:Nat}. Encoding the transferred state in a bosonic code lets the receiving node track and correct photon-loss events during transfer, pushing the achieved fidelity past the break-even point \cite{BTZ:21:PRXQ}. A bidirectional testbed has also been demonstrated that allows for multiphoton state transfer in both directions between a pair of tunable nodes \cite{GYC:24:PRL}. On the hardware side, low-loss aluminum coaxial interconnects with on-chip impedance matching link several processor modules with high intermodule transfer and multi-qubit \ac{GHZ} fidelities \cite{NZL:23:Nat_Elec}, while a detachable cable interconnect reaches swap efficiencies at the fault-tolerance threshold and supports a distributed dual-rail logical qubit, replacing a permanently wired link with a reconfigurable, plug-and-play one \cite{MIC:25:Nat_Elec}. 

\textls[-1]{The same primitive has been pushed toward longer links and richer network topologies. Extending deterministic entanglement generation across a substantially longer cryogenic link enables a loophole-free Bell test on superconducting qubits \cite{SSK:23:Nat}. A reinforcement-learning-optimized interconnect has been developed by reworking the emission and absorption process to make the propagation direction itself a controllable degree of freedom, which allows for remote entanglement generation without a hardwired point-to-point topology, opening the door to all-to-all network architectures beyond nearest-neighbor connectivity \cite{AYH:25:NPh}. Finally, since deterministic transfer requires the sender's and receiver's transfer resonators to be frequency-matched, most implementations above rely on flux-tunable circuit elements to compensate for fabrication variation between chips. A broadband, multimode transfer-resonator design compensates for this mismatch through frequency-tunable photon generation alone, eliminating flux tuning and its associated noise channel from the network hardware entirely \cite{MWM:26:PRAp}.}

\subsection{\ac{CV} Quantum Teleportation}
\label{sec:8:5}

\begin{figure}[t!]	
\centering
\includegraphics[width=0.95\linewidth]{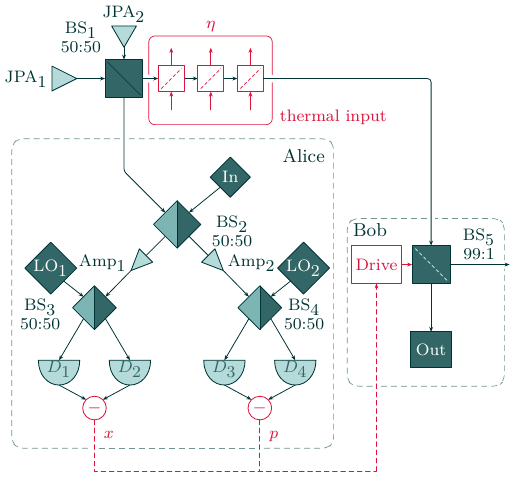}
\caption{CV teleportation over a thermal-loss channel with transmissivity $\eta$. Alice performs a dual-homodyne Bell measurement on the input state and her half of a JPA-generated squeezed pair, yielding the outcomes $x$ and $p$. These outcomes are fed forward to Bob's displacement operation, implemented as a drive combined with a highly unbalanced beam splitter (99:1), to reconstruct the state at the output.}
\label{fig:15}
\end{figure}

In general \ac{CV} quantum teleportation, after the entangled resource has been shared between the sender and the receiver, the sender performs a joint operation on the input mode and the sender's half of the entangled resource, then communicates the measurement outcome classically to the receiver, who then completes the protocol with a local displacement conditioned on that outcome (see Fig.~\ref{fig:15}). Two benchmarks bound the achievable fidelity of this process: a classical limit, which can be achieved without any shared entanglement; and a no-cloning limit that depends on the width of the distribution from which the input states are drawn and marks the threshold beyond which the teleported state retains genuinely nonclassical information that could not have been extracted by measurement and retransmission alone.

Two independent microwave realizations of this protocol differ primarily in how the entangled resource and the sender's joint measurement are implemented in hardware. One architecture entangles the propagating modes with single-mode squeezers and completes the sender's operation with a hybrid ring and homodyne detection. With this architecture, unconditional teleportation of propagating coherent microwave states is first demonstrated, exceeding the no-cloning limit over a macroscopic free-space distance within a single cryostat~\cite{FRP:21:SA}. Another architecture uses a nondegenerate \ac{JRM} both as the entangling source and as a which-path-information eraser that performs the sender's joint operation directly on the input state and the sender's half of the entangled pair. This process produces an analog feedforward signal that the receiver attenuates and applies as a displacement. Since this scheme reuses the same \ac{TWM} element for entangling and erasing roles, a beam splitter is not required \cite{ASJ:25:PRX}. Distributing \ac{TMS} states over a thermal channel and using the resulting entanglement as the teleportation resource shows that the achievable fidelity degrades smoothly as the channel section is warmed, tracking the combined effect of reduced effective squeezing and rising thermal photon occupation, yet remains above both the classical and no-cloning thresholds up to a channel temperature many orders of magnitude above the operating temperature of the entangling source itself \cite{YGF:26:PRL}.

\subsection{Microwave \ac{CVQKD}}
\label{sec:8:6}

In microwave \ac{CVQKD}, Alice encodes a continuously distributed key onto the quadrature of a propagating microwave mode, transmits it through a channel; Bob then extracts an estimate of that key through a Gaussian measurement. The two then run a classical post-processing pipeline, comprising sifting, parameter estimation, reconciliation, and privacy amplification. These steps convert their correlated but imperfectly matched data into a shared secret bounded below by the mutual information between them minus the Holevo quantity available to the eavesdropper. 

In the coherent-state protocol, entanglement generated by a \ac{TWPA} is projected onto a coherent state through heterodyne detection on one mode, and the resulting displacement is transmitted on the second mode. This construction is equivalent to a prepare-and-measure scheme and inherits the superior gain-bandwidth and squeezing performance of traveling-wave devices over single-resonator sources \cite{FXC:25:PRA}. Another protocol involves a squeezed state instead, where a flux-driven \ac{JPA} directly prepares a displaced squeezed state along a randomly chosen quadrature, and a second \ac{JPA} operated in the phase-sensitive regime performs the receiver-side measurement, playing the role of an optical homodyne detector through single-shot quadrature detection \cite{FKR:24:Nat_Comm}. 

Security bookkeeping for both protocol families rests on distinguishing loss and noise that the eavesdropper could plausibly access. Thermal photons injected by an uncontrolled channel, whether an atmospheric path or a lossy waveguide segment, are conservatively assigned in full to the eavesdropper, while noise added by the trusted preparation and detection hardware, such as amplifier chain noise, is not necessarily attributed to the eavesdropper. A finite-size framework capable of tracking this distinction under arbitrary trust assignments has been developed for Gaussian-modulated coherent-state links in both wired and wireless settings, and extended to the microwave wireless regime relevant to short-range communication \cite{P:21:PRR}. Deliberately adding trusted noise on the preparation side, compensated by an increase in the encoding variance, increases the achievable microwave secret key rate \cite{FKR:24:Nat_Comm}.

\subsection{Comparative Summary}
\label{sec:8:7}

Table~\ref{tab:6} collects the protocols surveyed in this section, alongside their host channel, demonstrated capability, and reported performance metric. Read as a whole, the table traces a consistent pattern. Protocols confined to a single cryostat or a short guided link are demonstrated and quantitatively characterized. Protocols that need to cross a longer or lossier channel section, in contrast, remain either proposal-stage or bounded by the same thermal-photon budget that limits distribution itself. Entanglement generation and routing are the most mature primitives, with deterministic catch-and-release and chiral emission both demonstrated at sub-meter, millikelvin-scale conditions. Distribution over guided superconducting channels extends this maturity to the 5--30\,m range, with loophole-free Bell violation already achieved, at the cost of cryogenic overhead that scales with link length. Open-air distribution, by contrast, has no experimental demonstration. Only a link budget has been formulated, and the reach it predicts is capped by ambient thermal occupation rather than by any component-level limitation. Distillation sits in a similar position. No microwave demonstration exists, and the analysis that does exist shows the achievable gain confined to a narrow low-squeezing, short-distance regime, sensitive to photon-number-resolving detector efficiency. Entanglement swapping, though experimentally realized within a cryostat, offers a range advantage only in the low-negativity, large-distance regime. Each additional hop, in other words, compounds rather than resets the thermal-noise penalty accrued during distribution.

Quantum state transfer is the most structurally diverse category, spanning transmon-to-transmon transfer, cavity-memory encoding, and multi-qubit \ac{GHZ} distribution across chips. The field is converging on detachable and frequency-tunable interconnects that remove flux-tuning noise from the network hardware. Its dominant bottleneck, sender-receiver frequency matching, is representative of a broader theme: as protocols move from single-node operations toward multi-node primitives, hardware-matching constraints increasingly substitute for the loss-and-temperature constraints that dominate at the channel level. The two protocols that deliver an end-to-end communication service, \ac{CV} teleportation and microwave \ac{CVQKD}, both operate close to their respective classical thresholds rather than with wide margin. Teleportation fidelity remains bounded by the squeezing available from the entangling source, and by feedforward attenuation and latency. The demonstrated fidelity of 0.689 clears the no-cloning limit of $2/3$ by a narrow margin over a 0.42\,m free-space path. Microwave \ac{CVQKD} similarly reaches a secret key rate that depends on how conservatively thermal photons injected by the channel are attributed to the eavesdropper, with cryogenic channel sections supporting distances beyond 1000\,m, while open-air operation is currently limited to roughly 80\,m. Taken together, the comparative picture suggests that near-node protocols are approaching demonstration maturity. The protocols responsible for extending microwave \ac{QMC} beyond the cryostat, however, namely open-air distribution, distillation, and long-range \ac{CVQKD}, remain gated by the same underlying constraint, which is the thermal photon occupation in any channel section that is warmer than the entangling source itself.

\begin{sidewaystable*}
\begin{center}
\caption{
Protocol, channel, and demonstrated performance in microwave QMC
}
\label{tab:6}
\footnotesize
\begin{tabular}{llllll M{0.08}}
\toprule

\makecell[l]{Protocol}
& \makecell[l]{Channel}
& \makecell[l]{Demonstrated\\ capability}
& \makecell[l]{Reported\\ metric}
& \makecell[l]{Reach and channel\\ temperature}
& \makecell[l]{Dominant\\ bottleneck}
& Reference \\

\midrule
\midrule

\makecell[l]{Entanglement\\ generation}
& \makecell[l]{On-chip and\\ in-cryostat\\ guided modes}
& \makecell[l]{Deterministic catch-and-release;\\ heralded joint measurement on the\\ emitted field; path-entangled TMST\\ from paired JPAs}
& \makecell[l]{Bell fid. 78.9\%\\ (deterministic);\\ $\approx 57\%$ (heralded)}
& \makecell[l]{Sub-meter;\\ $\sim$10\,mK}
& \makecell[l]{Rate traded against\\ loss tolerance; source\\ squeezing caps TMST\\ negativity}
& \cite{CZK:97:PRL, KMW:18:Nat, NSH:16:PRX, FPL:18:SR} \\

\midrule

\makecell[l]{Entanglement\\ distribution\\ (guided)}
& \makecell[l]{Superconducting\\ rectangular waveguide;\\ NbTi/Al coaxial\\ cryolink}
& \makecell[l]{Deterministic transfer and\\ on-demand entanglement between\\ separate cryostats; loophole-free\\ Bell test; warmed channel section}
& \makecell[l]{Transfer fid. 85.8\%;\\ Bell fid. 79.5\%;\\ $S_\mathrm{CHSH} = 2.0747$}
& \makecell[l]{5--30\,m;\\ $<$50\,mK}
& \makecell[l]{Cryogenic overhead\\ scales with length;\\ thermal photons set the\\ loss and temperature\\ budget}
& \cite{XZJ:17:PRX, MSK:20:PRL, SSK:23:Nat, YRG:25:NPJ_QI, YGF:26:PRL} \\

\midrule

\makecell[l]{Entanglement\\ distribution\\ (open-air)}
& \makecell[l]{Free space via tapered\\ impedance-matching\\ antenna}
& \makecell[l]{Proposal stage only; link budget\\ formulated for terrestrial and\\ satellite geometries}
& \makecell[l]{No demonstration;\\ hundred-meter scale\\ predicted}
& \makecell[l]{$\lesssim$100\,m;\\ 300\,K}
& \makecell[l]{Ambient thermal\\ occupation destroys\\ entanglement beyond\\ short reach}
& \cite{GCF:22:PRAp, GPS:24:CP} \\

\midrule

\makecell[l]{Routing and\\ directional\\ emission}
& Waveguide
& \makecell[l]{On-demand chiral emission from\\ two coupled emitters; topology-free\\ remote entanglement via\\ learning-optimized control}
& \makecell[l]{Directionality\\ $\approx 99\%$}
& \makecell[l]{Intra-cryostat;\\ $\sim$10\,mK}
& \makecell[l]{Requires precise\\ two-emitter interference\\ control in place of\\ nonreciprocal components}
& \cite{KAS:23:NPh, AYH:25:NPh} \\

\midrule

\makecell[l]{Entanglement\\ distillation}
& \makecell[l]{Lossy guided and\\ open-air\\ (analysis only)}
& \makecell[l]{No microwave demonstration;\\ photon subtraction on lossy TMST\\ states; noiseless linear\\ amplification; de-Gaussification}
& None reported
& Not established
& \makecell[l]{Efficient photon-number-\\resolving detection; gain\\ confined to short-distance,\\ low-squeezing regime}
& \cite{GCF:22:PRAp} \\

\midrule

\makecell[l]{Entanglement\\ swapping}
& \makecell[l]{Guided propagating\\ modes; hybrid\\ microwave-optical}
& \makecell[l]{Nondegenerate JRM entangler\\ (log-negativity $E_\mathrm{N} = 1.5$);\\ coherent-state teleportation; swapping\\ between noninteracting modes}
& \makecell[l]{Teleportation fid.\\ $73\% > 50\%$ limit;\\ swap $E_\mathrm{N} = 0.53$}
& \makecell[l]{Intra-cryostat;\\ $\sim$10\,mK}
& \makecell[l]{Range gain only in the\\ low-negativity,\\ large-distance regime;\\ each hop compounds\\ thermal noise}
& \cite{HL:11:PRA, GCF:22:PRAp, ZWF:22:PRAp, ASJ:25:PRX} \\

\midrule

\makecell[l]{Quantum state\\ transfer and\\ remote entanglement}
& \makecell[l]{Coaxial interconnect,\\ fixed and detachable;\\ cryogenic waveguide}
& \makecell[l]{Transmon-to-transmon and cavity-memory\\ transfer; GHZ state across two chips;\\ bosonic-code transfer past break-even;\\ plug-and-play detachable interconnect}
& \makecell[l]{Bell fid. $\approx 79\%$;\\ swap efficiency at the\\ fault-tolerance threshold}
& \makecell[l]{0.9--5\,m;\\ $\sim$10\,mK}
& \makecell[l]{Sender-receiver\\ frequency matching;\\ rate-fidelity product\\ lags local gate\\ performance}
& \cite{KMW:18:Nat, ABP:18:NPh, CZN:18:PRL, ZCB:21:Nat, BTZ:21:PRXQ, PPR:22:PRAp, NZL:23:Nat_Elec, GYC:24:PRL, MIC:25:Nat_Elec, MWM:26:PRAp} \\

\midrule

\makecell[l]{CV quantum\\ teleportation}
& \makecell[l]{Free space within a\\ cryostat; propagating\\ modes; warmed\\ coaxial section}
& \makecell[l]{Unconditional teleportation of\\ coherent states above the no-cloning\\ limit; JRM entangler and which-path\\ eraser with analog feedforward}
& \makecell[l]{Fid. $0.689 > 2/3$\\ over 0.42\,m}
& \makecell[l]{Sub-meter;\\ $\sim$10--50\,mK}
& \makecell[l]{Fidelity bounded by\\ available squeezing;\\ feedforward attenuation\\ and latency}
& \cite{FRP:21:SA, ASJ:25:PRX, YGF:26:PRL} \\

\midrule

\makecell[l]{Microwave\\ CV-QKD}
& \makecell[l]{Guided in-cryostat;\\ short-range wireless}
& \makecell[l]{Flux-driven JPA preparing displaced\\ squeezed states, second JPA as\\ homodyne detector; TWPA coherent-state\\ variant; finite-size security framework}
& \makecell[l]{Secret key\\ 0.74\,bit/symbol;\\ raw rate 152\,kbit/s}
& \makecell[l]{Open-air up to $\sim$80\,m;\\ cryogenic over 1000\,m;\\ $\sim$50\,mK}
& \makecell[l]{Channel thermal photons\\ assigned in full to the\\ eavesdropper, capping\\ range}
& \cite{P:21:PRR, FKR:24:Nat_Comm, FXC:25:PRA} \\

\bottomrule
\end{tabular}

\end{center}
\end{sidewaystable*}


\section{\ac{QMC} Applications}
\label{sec:9}

\textls[-1]{The physical-layer and protocol-level capabilities surveyed in Sections~\ref{sec:3}--\ref{sec:8} converge on four application domains. Quantum interconnects exploit native microwave compatibility to scale superconducting processors beyond a single cryostat. Quantum radar and sensing exploit the same thermal background that elsewhere degrades \ac{QMC} as a source of protocol advantage. Secure communications extend microwave \ac{CVQKD} to concrete deployment scenarios. Microwave quantum networks, finally, examine how point-to-point links compose into larger topologies and interface with wide-area optical infrastructure. Across all four domains, a common pattern recurs: near-term deployment is confined to short range and facility-scale infrastructure, bounded by the entanglement rate-fidelity product and the intra-facility reach ceiling established in earlier sections.}

\subsection{\textls[-1]{Quantum Interconnects and Distributed Quantum Computing}}
\label{sec:9:1}

The scaling ceiling identified in Section~\ref{sec:6:6} is what makes interconnects the most immediate application of \ac{QMC}. A single dilution refrigerator accommodates a bounded number of qubits before cooling capacity and feedthrough volume bind. Extending a superconducting processor beyond that bound therefore requires distributing it across multiple modules and joining them with a quantum channel. Since superconducting \acp{QPU} operate natively at 4--8\,GHz, a microwave channel carries their states without frequency conversion. As a result, the transduction penalty examined in Section~\ref{sec:10:4} is avoided entirely. \ac{QMC} is therefore, as anticipated in Section~\ref{sec:1:B}, not a competitor to optical quantum networking over long-haul links, but the physical layer for the short, high-fidelity interconnects that a modular processor requires internally.

The primitives needed for this role have been demonstrated. Deterministic state transfer and remote entanglement generation between qubits in physically separate cryostats, surveyed in Section~\ref{sec:8:4}, establish that a cryogenic microwave link can carry quantum information between modules at usable fidelity~\cite{KMW:18:Nat,MSK:20:PRL,QLH:25:SciBull}. The teleportation results of Section~\ref{sec:8:5} extend this capability to the transfer of unknown states~\cite{YGF:26:PRL,SGR:24:AVSQS}. Their significance for \ac{DQC} lies in a specific consequence: an entangled pair shared between modules, together with local operations and classical communication, implements an entangling gate between qubits that never interact directly. Remote entanglement is therefore not merely a communication resource, but the substrate for distributed gate execution. Its generation rate and fidelity accordingly bound the depth and width of any circuit that spans modules~\cite{WKE:19:Sci,HYG:25:APLQ,IDv:26:Nat_Comm}. The same shared entanglement supports distributed \ac{QEC}, in which syndrome information spanning modules has to be extracted without collapsing the encoded state~\cite{SGd:25:NPJ_QI,CKN:26:arXiv}.

Two constraints govern how far this architecture scales. The first is the rate-fidelity product of remote entanglement generation. This product lags local gate performance by orders of magnitude, and consequently makes cross-module operations the bottleneck in any partitioned circuit~\cite{KMW:18:Nat,MSK:20:PRL,Z:25:Nanophoton}. Improving it depends on three factors: the source purity of Section~\ref{sec:3:1}, the insertion loss of the receive chain of Section~\ref{sec:5}, and the temporal-mode matching condition of Section~\ref{sec:4:4}, since any mismatch between the emitted and expected wavepackets acts as an additional attenuation~\cite{YEA:23:PRAp,SMM:26:arXiv}. The second constraint is reach. All-microwave links remain confined to the intra-facility distances of Section~\ref{sec:6:5}. This reach suffices for a modular processor housed in one cryogenic installation, but not for connecting installations across a campus or a region. Bridging that gap requires either the transduction route, with its present efficiency and added-noise penalties, or microwave repeater architectures, which do not yet exist in practical form~\cite{QE:22:SR,HSG:26:arXiv}. Both are taken up in Sections~\ref{sec:10:4} and~\ref{sec:10:5}.

\subsection{Quantum Radar and Sensing}
\label{sec:9:2}

\Ac{QI} is the application in which the microwave band's defining liability becomes an asset. The protocol distributes a \ac{TMS} state, transmitting the signal mode toward a region under interrogation while retaining the idler locally, and infers target presence from a joint measurement on the return and the retained mode \cite{BGW:15:PRL,ZTZ:13:PRL,ZMW:15:PRL,BPV:20:SA,CLS:21:PRA,ASL:23:PRAp,KFS:24:RoPP}. Its advantage over a coherent-state transmitter of equal signal energy is largest precisely where the background is bright and the return is faint, which is the regime the thermal occupation of Section~\ref{sec:7:2} guarantees at room-temperature microwave frequencies. The counterintuitive feature of the protocol is that the entanglement does not survive the round trip: loss and thermal noise destroy it well before detection, yet the residual signal-idler correlation still supports a lower error probability than any classical strategy of the same transmitted energy.

A microwave implementation has been demonstrated, generating entangled signal and idler fields with a \ac{JPC} and directing the signal at a room-temperature target at short range, with detection performance exceeding a classically correlated transmitter of matched power \cite{BPV:20:SA,BPVF:20:RadarConf,LRB:13:PRL,S:20:IEEE_M_AES,D:20:RADAR}. The receiver does not implement the optimal joint measurement, which remains unrealized, but instead approximates it through phase-conjugate detection followed by classical post-processing, one of the practical receiver architectures introduced in Section~\ref{sec:2:C}.

The advantage this demonstration establishes is real but narrow, and the survey's communication-theoretic framing makes the limits explicit rather than obscuring them. The theoretical error-exponent gain over the optimal classical strategy is bounded by a factor of four, corresponding to 6\,dB, and is attained only asymptotically and only with the optimal receiver; realizable receivers recover a fraction of it \cite{DB:18:PRA,KGP:22:QST,D:24:QTDS}. More consequentially, the advantage is confined to the regime of much less than one signal photon per mode, and it vanishes as transmitted power rises; a classical radar can therefore, in most operational settings, recover the same detection performance simply by transmitting more \cite{SLG:17:PRL}. The protocol further requires that the idler be stored coherently for the full round-trip delay, which at kilometer ranges implies quantum memory of a duration no microwave platform currently provides, and the demonstrated ranges remain at the meter scale. Claims that \ac{QI} confers a practical advantage against distant or low-observable targets are therefore not supported by the present state of the art; its realistic near-term relevance lies in short-range, power-constrained detection where emitted energy is itself the limiting quantity \cite{KFS:24:RoPP,KP:21:IETQC}.

The same quantum resources apply more persuasively to distributed sensing, where the round-trip and memory constraints of target detection do not arise. Entanglement shared among spatially separated microwave sensors improves the estimation of global parameters relative to independent operation, and the natural substrate is a network of superconducting sensing nodes joined by the links of Section~\ref{sec:6:5} \cite{CZG:23:QST,ZWH:26:Nat_Comm}. Proposals in this direction include correlating the readouts of multiple microwave cavities in searches for axion dark matter, where the signal is a weak field within a cryogenic environment that already exists for other reasons and where squeezing has already been applied to evade the \ac{SQL} \cite{BPK:21:Nat,BBD:25:PRX,KBC:25:PRD}. The binding constraint here is entanglement distribution rather than detection theory: sensor networks inherit the range limits of Section~\ref{sec:7}; near-term realizations are therefore confined to nodes within a shared cryogenic facility.

\subsection{Secure Communications}
\label{sec:9:3}

The protocol mechanics and demonstrated performance of microwave \ac{CVQKD} are treated in Section~\ref{sec:8:6}. The question here is where those capabilities are deployable, and against what alternative \cite{P:21:PRR,KMM:24:IETQC}. Two properties define the niche. First, the link operates natively in the band of the hardware it serves. As a result, a \ac{CVQKD} channel securing traffic between superconducting installations requires no transduction stage, and introduces no conversion loss into either the key distribution or the quantum payload it protects \cite{FKR:24:Nat_Comm,MMW:25:Mathematics}. Second, the transceiver front end is a coherent microwave receiver of the kind described in Section~\ref{sec:2:A}, built from \acp{LO} and mixers rather than single-photon counters. This receiver architecture places the terminal hardware within the manufacturing and regulatory ecosystem already established for classical microwave equipment \cite{FKR:23:PRA,FXC:25:PRA}.

These properties point to short-range, infrastructure-adjacent deployments, rather than to general-purpose secure communication. The most natural is the cryogenic facility itself: securing the classical control and syndrome traffic between modules of a distributed processor, or between a facility and its immediate clients, at ranges where the guided channels of Section~\ref{sec:7:1} apply and thermal noise is already suppressed by infrastructure that exists for other reasons. Open-air deployment, in contrast, is confined to the hundred-meter scale established in Section~\ref{sec:7:2}. This scale admits building-to-building links within a campus or data-center complex, but not metropolitan reach. Within that envelope, the microwave channel has one differential advantage over free-space optical \ac{QKD}: it is substantially insensitive to fog, cloud, dust, and daylight. A link that is range-limited in clear conditions therefore degrades comparatively little in conditions that interrupt an optical link entirely \cite{SFD:18:IEEE_CAMA,FKR:23:PRA,FKR:24:Nat_Comm}. The honest comparison is thus not that microwave \ac{CVQKD} competes with optical \ac{QKD} on reach, since it does not, but that it offers availability where atmospheric conditions are adverse, and native compatibility where the endpoints are superconducting.

A second and more speculative security application exploits the thermal background, rather than working against it. Covert communication seeks to hide the existence of a transmission, not merely its content. The microwave band is unusual in this regard, since it supplies an ambient noise floor dense enough to conceal a signal at the single-photon level. Proposals in this direction encode information in a field at or below the thermal noise level, such that an adversary observing the channel cannot statistically distinguish transmission from background. A legitimate receiver holding a retained reference mode, meanwhile, recovers it: the quantum correlation between transmitted and retained modes supplies the asymmetry that makes the receiver's task easier than the adversary's \cite{UPS:25:ICTC,DYP:21:PRXQ}. The reported enhancement is bounded, on the order of a few decibels in effective \ac{SNR}, and applies only in the low-photon regime. The restriction shares its origin with the one encountered for \ac{QI} in Section~\ref{sec:9:2} \cite{BGG:20:IEEE_J_JSAC,ABK:25:IEEE_J_JSAC}. Covert \ac{QMC} remains theoretical, and its receiver requirements are cryogenic. It illustrates, however, a recurring theme of this survey: several of the microwave band's apparent disadvantages become resources once the protocol is designed around them rather than against them.

\subsection{Microwave Quantum Networks}
\label{sec:9:4}

The preceding subsections treat point-to-point links. A network requires, in addition, the ability to route states between more than two nodes, to extend reach beyond a single hop, and to interface with the wider quantum infrastructure. The routing primitive exists: itinerant microwave photons are coherently switched between paths while preserving an encoded state, and the multiplexed and encoded channels of Section~\ref{sec:4:6} supply the orthogonal mode spaces on which such switching operates~\cite{KMW:18:Nat,LBW:24:PRAp,SGR:24:AVSQS,RBW:22:PRX,A:22:MS}. What follows from the physical layer, however, is that the resulting topologies are local. The guided links of Section~\ref{sec:6:5} span a facility, and the open-air links of Section~\ref{sec:7:2} span a campus at best. A microwave quantum network in the near term is therefore a \ac{QLAN}: a bounded set of cryogenic nodes within one installation, or a small number of installations in proximity~\cite{YRG:25:NPJ_QI,MSK:20:PRL,R:23:PhD}.

\textls[-1]{Extending beyond this envelope requires one of two things, and the distinction matters for how the network is architected. Entanglement swapping at intermediate relays extends reach within the microwave band itself. Analyses of open-air distribution indicate that a relay node improves the achievable separation, though by a modest factor rather than an order of magnitude, since each swap compounds the thermal noise admitted at every hop \cite{ASJ:25:PRX,DFZ:15:EPJ,GCF:22:PRAp}. Entanglement distillation offers a complementary route, trading rate for fidelity by consuming several degraded pairs to produce one improved pair. Its application to microwave states is constrained by the requirement for non-Gaussian operations, since Gaussian resources alone cannot distill Gaussian entanglement. This constraint returns the problem to the non-Gaussian sources of Section~\ref{sec:3:2}~\cite{GCF:22:PRAp,SGR:24:AVSQS,WZX:25:Phys_Scr}. Neither technique converts a facility-scale network into a metropolitan one. That step instead requires transduction to optical frequencies, and the resulting architecture is hybrid: a microwave \ac{QLAN} at each site, joined to other sites by optical fiber through converters at the network boundary, with the conversion penalty of Section~\ref{sec:10:4} paid once per site rather than on every internal link~\cite{C:14:PRA,Z:25:Nanophoton,AIZ:26:arXiv}.}

This hybrid division of labor is the realistic long-term picture, and it clarifies what \ac{QMC} contributes to a quantum internet built predominantly on optical carriers. The wide-area segments are optical for the reasons given in Section~\ref{sec:1:C}, and no development in the microwave band is likely to change that. The access segment, however, is a different question. Where the endpoints are themselves microwave devices, which is to say superconducting processors and the cryogenic sensors of Section~\ref{sec:9:2}, a microwave last mile avoids a transduction stage at every terminal. It instead confines conversion to the boundary between the local network and the long-haul segment \cite{MSK:20:PRL,YRG:25:NPJ_QI,M:21:PhD}. Whether that architecture prevails over transducing at each endpoint is not yet settled, and it depends on how transducer efficiency and added noise evolve relative to microwave link loss. Satellite deployment sits outside both cases. The reduced thermal background in orbit noted in Section~\ref{sec:7:2} favors the microwave band, but the diffraction-limited aperture requirement makes inter-satellite microwave entanglement distribution impractical without antennas of implausible scale. Free-space quantum links between spacecraft therefore remain an optical proposition \cite{GCF:22:PRAp,GPS:24:CP}.

\begin{table*}[t!]
\begin{center}
\caption{
Technology-readiness summary for QMC applications
}
\label{tab:7}

\begin{tabular}{M{0.12} M{0.06} M{0.23} M{0.275} M{0.21} M{0.1}}

\toprule
Application & QTRL & Demonstrated capability & Dominant bottleneck
& Realistic near-term envelope & Reference \\
\midrule
\midrule

Quantum interconnects
& 4--5
& Deterministic state transfer, remote entanglement, and
teleportation of unknown states between separate cryostats
& Rate-fidelity product of remote entanglement generation, lagging\newline
local gate performance by orders\newline of magnitude
& Intra-facility modular QPU scaling; inter-installation reach
requires transduction\newline or microwave repeaters
& \cite{KMW:18:Nat, MSK:20:PRL, QLH:25:SciBull, YGF:26:PRL,
Z:25:Nanophoton} \\
\midrule

Quantum illumination and radar
& 3--4
& Entangled transmitter with JPC source and phase-conjugate
receiver exceeding that of a classically correlated transmitter
of matched power at meter scale
& Advantage bounded at 6\,dB, attained only asymptotically with an
unrealized optimal receiver, and vanishing as transmitted power
rises; no coherent idler storage at round-trip delays
& Short-range, power-\newline constrained detection where emitted energy is
itself the limiting quantity; not distant or low-observable targets
& \cite{BPV:20:SA, BPVF:20:RadarConf, DB:18:PRA, SLG:17:PRL,
KFS:24:RoPP} \\
\midrule

Distributed quantum sensing
& 2--3
& Squeezing already applied\newline below the SQL in operating
cryogenic searches; entangled multi-node operation remains\newline at
proposal stage
& Entanglement distribution rather\newline than detection theory;\newline sensor
networks inherit the reach\newline limits of the physical layer
& Correlated readout among nodes within a shared cryogenic facility,
such as multi-cavity axion dark matter searches
& \cite{CZG:23:QST, ZWH:26:Nat_Comm, BPK:21:Nat, BBD:25:PRX,
KBC:25:PRD} \\
\midrule

Secure communication
& 3--4
& Microwave CV-QKD operating natively in band with a
coherent-receiver front end, introducing no conversion loss
& Open-air reach capped at the hundred-meter scale, against an
optical QKD incumbent already fielded at substantially higher
readiness
& Cryogenic-facility and campus-scale links; weather insensitivity is
an availability (not reach) advantage
& \cite{P:21:PRR, FKR:23:PRA, FKR:24:Nat_Comm, MMW:25:Mathematics,
SFD:18:IEEE_CAMA} \\
\midrule

Covert communication
& 2
& Concept formulated: encoding\newline at or below the thermal noise floor,
recovered via a retained reference mode
& Bounded few-decibel SNR enhancement confined to the
low-photon regime; cryogenic receiver requirements; no experimental
demonstration
& Theoretical; no deployment envelope yet established
& \cite{UPS:25:ICTC, DYP:21:PRXQ, BGG:20:IEEE_J_JSAC,
ABK:25:IEEE_J_JSAC} \\
\midrule

Microwave quantum networks
& 3--4
& Coherent switching of\newline itinerant microwave photons between paths
with the\newline encoded state preserved
& Entanglement swapping yields modest rather than order-of-magnitude
reach gains as each hop compounds thermal noise; distillation blocked
by the non-Gaussian resource requirement
& Facility-scale QLAN; metropolitan reach only via\newline a hybrid
microwave-optical architecture with conversion at the network
boundary
& \cite{KMW:18:Nat, LBW:24:PRAp, RBW:22:PRX, ASJ:25:PRX, GCF:22:PRAp,
C:14:PRA, AIZ:26:arXiv} \\

\bottomrule
\end{tabular}

\end{center}
\end{table*}

\subsection{Summary and Technology-Readiness Assessment}
\label{sec:9:5}
 
\textls[-1]{The six application classes surveyed in this section, spanning the four domains above, share a common architecture but occupy distinct points on the path to deployment. Table~\ref{tab:7} summarizes the demonstrated capability, dominant bottleneck, and realistic near-term deployment envelope for each, using the technology-readiness framework of \cite{PKS:24:IETQC,MTW:24:QCE,LBC:25:arXiv,TAv:25:arXiv,RBS:26:QCNC}. Levels follow the nine-point \ac{QTRL} scale and are assigned per capability layer rather than per application domain.}

Two patterns emerge from this comparison. First, every application in this section is bounded by one of two physical-layer constraints established earlier in the survey, rather than by six independent limitations: the entanglement rate-fidelity product governed by source purity, receive-chain loss, and temporal-mode matching (Sections~\ref{sec:3:1}, \ref{sec:4:4}, and~\ref{sec:5}), and the intra-facility reach ceiling set by thermal noise accumulation in guided and open-air channels (Sections~\ref{sec:6:5} and~\ref{sec:7:2}). No application surveyed here escapes both constraints simultaneously. Second, the applications span a wider maturity range than a first glance suggests, from \ac{QTRL}~2 (covert communication, still at the concept stage with no experimental demonstration) through \ac{QTRL}~4--5 (quantum interconnects, the most advanced entry), with none yet at the field-deployment stage. This spread is consistent with the survey's broader assessment that \ac{QMC} is best understood as an emerging physical layer for short-range, facility-scale quantum infrastructure rather than a wide-area communication technology in its own right, a distinction that motivates the transduction and repeater architectures examined next in Section~\ref{sec:10}.

\begin{table*}[t!]
\begin{center}
\caption{
QMC challenges mapped to corresponding future research directions
}
\label{tab:8}

\begin{tabular}{M{0.11} M{0.24} M{0.27} M{0.27} M{0.1}}

\toprule
Bottleneck & Root cause & Addressed by & Open question remaining
& Reference \\
\midrule
\midrule

Thermal noise
& Photon energy falls below thermal energy in the microwave band;
$\bar{n}_\mathrm{th}\approx1.25\times10^3$ at 300\,K
& Stochastic channel characterization (partial); inter-satellite
links\newline (lower background)
& How far can operating temperature\newline rise before quantum advantage is
lost, layer by layer?
& \cite{LRS:20:AQT, FJT:23:PRAp, YGF:26:PRL} \\
\midrule

Transmission range
& No phase-preserving amplification route; loss admits thermal\newline quanta
irreversibly
& Stochastic channel characterization; cryostat-to-air interface
validation; inter-satellite links
& Fading distributions, outage probability, and fade margins remain
undefined\newline for quantum microwave links
& \cite{C:82:PRD, HZT:14:APL, FKR:23:PRA, GS:22:QJ} \\
\midrule

Photodetection efficiency
& Microwave photon energy far below semiconductor bandgap
& Standardized figures of merit;\newline hybrid encodings and bosonic
codes
& No consistent reporting of dark\newline counts, jitter, dead time, or
number resolution yet exists
& \cite{ILK:16:Nat_Comm, BLS:11:NPh, HSH:99:PRA} \\
\midrule

Quantum transduction
& Requires bridging 4--5 orders\newline of magnitude in photon energy while
preserving the state
& Standardized figures of merit (conversion efficiency, noise,\newline and
bandwidth reporting)
& Efficiency-noise-bandwidth\newline triangle unresolved; no agreed reporting
convention
& \cite{Z:25:Nanophoton, MRM:25:SciPostPhys, ZST:20:QST} \\
\midrule

Repeater architectures
& Requires memory, purification, and heralding simultaneously; none
yet met jointly
& Hybrid encodings and bosonic codes (loss protection);
standardized figures of merit (transduction-based repeaters)
& Purification requires non-Gaussian resources, which returns to the
detection gap
& \cite{HL:11:PRA, ABP:18:NPh, BTZ:21:PRXQ} \\
\midrule

Scalability and system integration
& Heat load, interconnect cost, and control-plane latency all scale
with node and link count
& Not directly addressed by any Section~\ref{sec:10:7} item;
identified as a systems-engineering gap
& Entanglement routing, resource scheduling, and cross-layer control
have no established microwave-quantum treatment
& \cite{KSK:19:EPJ, RHW:25:EPJ, TLH:25:Optica} \\

\bottomrule
\end{tabular}

\end{center}
\end{table*}

\section{Challenges and Future Research Directions}
\label{sec:10}

The physical-layer, protocol-level, and application-level treatments of Sections~\ref{sec:2}--\ref{sec:9} converge on six recurring bottlenecks, each of which reappears across multiple layers rather than belonging to any single one. This section examines these bottlenecks in turn: thermal noise, transmission range, photodetection efficiency, quantum transduction, repeater architectures, and scalability. It then turns from diagnosis to direction, identifying where the communication-engineering perspective adopted throughout this survey has the most to contribute. Table~\ref{tab:8} summarizes the correspondence between each challenge and the research directions that address it.

\subsection{Thermal Noise}
\label{sec:10:1}

\textls[-1]{Thermal noise is not one bottleneck among six but the origin of most of the others, and it follows from a single ratio. The mean occupation in \eqref{eq:mean_thermal} of Section~\ref{sec:2:B} is governed by the competition between photon energy and thermal energy, and in the microwave band the former loses. At 5\,GHz the environment occupation falls from $\bar{n}_\mathrm{th} \approx 1.25\times10^{3}$ at room temperature~\cite{LRS:20:AQT,FJT:23:PRAp} to roughly 3.7 at 1\,K, 0.1 at 100\,mK, and on the order of $10^{-11}$ at 10\,mK. The corresponding optical figure is $\bar{n}_\mathrm{th} \approx 3.7\times10^{-14}$ at 1,550\,nm and room temperature~\cite{SFD:18:IEEE_CAMA,GCF:22:PRAp}; an optical system thus obtains for free what a microwave system purchases with a dilution refrigerator. Every architectural commitment surveyed in this work traces to this comparison.}

\textls[0]{Its consequences compound across the layers of the taxonomy rather than appearing at any one of them. At the source, residual thermal population and dissipative loss cap the purity of the squeezed and entangled states of Section~\ref{sec:3:1}; the resource therefore enters the link already degraded. In the infrastructure, suppressing the ambient background to the level the device requires is what dictates the attenuation chains, shielding, and per-line heat budgets of Section~\ref{sec:6}, and hence the scaling ceiling of Section~\ref{sec:6:6}. In the channel, the beam-splitter model of Section~\ref{sec:7:3} makes the coupling explicit: the noise admitted by propagation is set by the product $\lrA{1-\eta}\bar{n}_\mathrm{th}$ in \eqref{eq:gaussian_attenuation_map}, whereby loss and background temperature act jointly rather than independently. This joint dependence explains why the cryogenic links of Section~\ref{sec:6:5} tolerate a midpoint warmed to the order of a kelvin, where $\bar{n}_\mathrm{th}$ is already of order unity, while an open-air link of comparable transmissivity would not: with $\eta$ close to unity, the admitted noise remains small even against a populated bath. At the receiver, the added noise $N_\mathrm{sys}$ of Section~\ref{sec:5:1} enters on the same footing as channel thermal noise, referred to the input of the amplification chain via $\bar{n}_{\mathrm{eff}}$ in \eqref{eq:effective_occupation}. At the protocol layer, these contributions surface as reduced teleportation fidelity and diminished secret key rate in Section~\ref{sec:8}, and the excess-noise budget available to a \ac{CVQKD} security proof is consumed by them.}

Mitigation currently means refrigeration, and refrigeration is what confines \ac{QMC} to the deployment envelope of Section~\ref{sec:9}. The alternatives are each partial. Squeezing and trusted-noise models improve the protocol's tolerance without reducing the physical occupation. The orbital environment of Section~\ref{sec:7:2} lowers the background by two orders of magnitude but substitutes a diffraction constraint. Raising the carrier frequency would suppress $\bar{n}_\mathrm{th}$ exponentially, but superconducting qubit transitions are pinned to the 4--8\,GHz range by junction physics and by the anharmonicity required for addressable control, and the atmospheric absorption lines of Section~\ref{sec:7:2} penalize the open-air channel well before the thermal gain is realized; the frequency that makes the hardware native is not the frequency that makes the channel quiet. The most consequential open question is therefore how far the operating temperature can be raised before quantum advantage is lost. Recent teleportation results indicate that fidelity above the classical threshold survives at elevated temperatures with graceful rather than abrupt degradation~\cite{YGF:26:PRL}, and the warm-midpoint link result of Section~\ref{sec:6:5}~\cite{YRG:25:NPJ_QI} points the same way. Establishing where these thresholds lie, layer by layer, would determine whether \ac{QMC} remains a dilution-refrigerator technology or admits a lighter-weight deployment class.

\subsection{Transmission Range}
\label{sec:10:2}

Range is the bottleneck through which thermal noise most directly limits deployment, and its origin is a single structural fact: the mechanism that extends reach in a classical microwave link is unavailable in a quantum one. Classical systems compensate accumulated attenuation by cascading amplifiers, whereby path length is bounded by noise figure and cost rather than by loss itself. The bound on phase-preserving amplification established in Section~\ref{sec:5:1} forecloses this route for a quantum link: any phase-preserving amplifier adds at least half a photon of noise referred to its input in the high-gain limit~\cite{C:82:PRD,BSM:10:Nat,CCJ:12:PRA}, and a cryogenic \ac{HEMT} operating at 4\,K adds noise orders of magnitude above this bound in practice~\cite{HZT:14:APL}. Applied to a \ac{TMS} state carrying on the order of $10^{-2}$ photons per mode, such amplification destroys the correlation it is meant to preserve. Phase-sensitive amplification evades the added-noise floor but only for a single quadrature, which is incompatible with distributing a state whose information resides in both, as established in Section~\ref{sec:5:1}. Quantum links are therefore loss-limited in a sense classical links are not: every lost photon admits thermal quanta from the environment, and no downstream operation can undo the admission.

\textls[-3]{Within this constraint, the achievable range is set by the channel parameters of Section~\ref{sec:7:3}. In guided form, the transmissivity is high enough that demonstrated links span meters between refrigerator units, and the binding limit is cryogenic overhead rather than loss. In open air the limit is thermal rather than absorptive: propagation loss itself is comparatively benign, with specific attenuation well under $10^{-2}$\,dB/km in clear conditions~\cite{FKR:23:PRA}, but the ambient occupation of $\bar{n}_\mathrm{th} \approx 1.25\times10^{3}$ at 5\,GHz and 300\,K means the channel admits enough thermal noise to extinguish entanglement at the hundred-meter scale regardless~\cite{LRS:20:AQT,FJT:23:PRAp}, with humidity and precipitation compressing that figure further. Microwave \ac{CVQKD} inherits the same asymmetry: it is likewise confined to the hundred-meter scale in the open air unless the channel is kept cryogenic, in which case it reaches the kilometer scale~\cite{FKR:23:PRA,FKR:24:Nat_Comm,FXC:25:PRA}. The cryostat-to-air interface of Section~\ref{sec:7:2} compounds this limit: reflection at the impedance boundary is a fixed loss, captured by the antenna transmissivity factor $\eta_\mathrm{ant}$ of Section~\ref{sec:7:3}, that cannot be recovered by amplification, and the tolerances required of a passive matching structure are severe enough that no experimental demonstration of entanglement preservation through such an antenna has yet been reported~\cite{GS:22:QJ,CZG:23:QST}.}

\textls[-1]{The static channel models of Section~\ref{sec:7:3} carry a consequence worth restating explicitly as a limitation. Every range and rate quoted in this survey follows from a fixed attenuation coefficient and a single deterministic threshold, whereas classical microwave engineering has long treated terrestrial wireless channels as stochastic, with multipath, shadowing, and time-varying atmospheric conditions governed by a distribution rather than a mean. The corresponding apparatus, namely fading distributions, outage probability, ergodic rates, and fade margins, has no counterpart for quantum microwave channels today. The ranges quoted throughout this survey therefore characterize expected behavior under nominal conditions, and say nothing about the probability that entanglement or key generation fails in a given transmission interval. Developing a stochastic channel characterization for open-air \ac{QMC} is taken up as the flagship research direction of Section~\ref{sec:10:7}.}

\subsection{Microwave Photodetection Efficiency}
\label{sec:10:3}

The absence of an efficient, general-purpose single-photon detector for propagating microwaves is the most conspicuous capability gap between the microwave and optical platforms, and its origin is again energetic. A photon at 5\,GHz carries roughly four orders of magnitude less energy than one at telecom wavelength, far below the bandgap of any semiconductor photodetector~\cite{ILK:16:Nat_Comm,BLS:11:NPh,LvL:13:PRD,SSJ:16:CRPhys}. As a result, the photoelectric mechanism underlying \acp{APD} and \acp{SNSPD} has no microwave counterpart. Detection instead registers the photon through its effect on a superconducting circuit, either by exciting a qubit whose state is subsequently read out, or by resolving the deposited energy thermally in a bolometer. Both routes have been demonstrated, as surveyed in Section~\ref{sec:7:5}, but neither approaches the near-unity efficiency, low dark count rate, and continuous operation that optical detectors provide routinely. Existing devices are typically gated, operating over a predetermined arrival window rather than monitoring a channel continuously. This gated operation suits a laboratory experiment with known timing, but not a receiver that needs to detect asynchronous arrivals.

\textls[-1]{The consequence is architectural rather than merely instrumental, and it explains the encoding choice this survey has followed throughout. \Ac{CV} protocols built on homodyne and heterodyne detection are viable for exactly this reason: they need no photon counting \cite{HSH:99:PRA,LFU:17:PRA,KGW:24:QJ,AMP:26:BJP}. The practical maturity of microwave \ac{CVQKD} in Section~\ref{sec:8:6}, relative to \ac{DV} alternatives, reflects this, rather than any intrinsic superiority of the encoding \cite{FKR:23:PRA,FKR:24:Nat_Comm,FXC:25:PRA}. Conversely, capabilities that depend on photon-number resolution remain out of reach. Heralded entanglement generation, in which a detection event announces success and permits the failures to be discarded, is a standard tool in optical networking and has no efficient microwave analog. The non-Gaussian resources of Section~\ref{sec:3:2} are affected in the same way, since the conditional measurements that prepare and distill them presuppose the detection capability that is missing. This dependence is the mechanism by which a detector limitation propagates into the repeater problem of Section~\ref{sec:10:5}.}

Progress along both device routes would therefore widen the protocol space, rather than merely improve a measurement. Qubit-based detectors need to reconcile sensitivity to a single quantum with isolation from the same environment that would excite them spuriously, which sets a dark-count floor tied to the residual thermal occupation of Section~\ref{sec:10:1} \cite{BV:05:RMP,WPG:12:RMP}. Bolometric detectors, meanwhile, need to combine sufficient sensitivity with bandwidth adequate to a communication channel rather than a slowly varying signal. Beyond raw efficiency, the metrics that matter for a receiver are the ones classical detector engineering already names: dark-count rate, dead time, timing jitter, and photon-number resolution \cite{BTP:24:PRAp,PGC:25:Nat_Comm,JRH:10:NPh,KKT:18:NPh}. These metrics are not yet reported consistently for microwave detectors. Establishing them as standard figures of merit would make the gap to optical performance quantifiable rather than qualitative. A detector meeting even modest thresholds on all of them would open heralded and \ac{DV} protocols to the microwave band, and remove one of the two structural asymmetries, alongside transduction, that presently separate it from optical quantum networking.

\subsection{Quantum Transduction}
\label{sec:10:4}

\textls[-1]{Transduction is the escape route from the range limit of Section~\ref{sec:10:2}. Converting a microwave excitation to an optical photon permits transmission over installed fiber, where loss is low, and the thermal occupation is negligible at room temperature. Converting back at the far end then restores the state to the band the destination hardware operates in. This round trip is what would join the microwave \acp{QLAN} of Section~\ref{sec:9:4} into a wide-area network, and its absence is why those networks presently terminate at facility boundaries~\cite{Z:25:Nanophoton,AIZ:26:arXiv}. The difficulty is that the conversion has to bridge four to five orders of magnitude in photon energy while preserving a quantum state, which no direct interaction provides. Practical schemes therefore mediate the conversion through an intermediary that couples to both bands. Most commonly, this intermediary is a mechanical mode in an electro-optomechanical device, a piezoelectric or acoustic mode, an electro-optic nonlinearity, or a rare-earth or magnonic system with transitions in both regimes~\cite{MRM:25:SciPostPhys}.

Performance is governed by three quantities that cannot be optimized independently. Conversion efficiency determines what fraction of the state survives, and enters the link budget exactly as the channel transmissivity of Section~\ref{sec:7:3} does. Added noise determines how much the surviving state is corrupted, and the requirement is stringent: adding as little as one quantum referred to the input suffices to destroy the entanglement being transferred; sub-unity added noise is therefore a threshold rather than a target. Bandwidth determines the rate at which states can be converted, and hence the entanglement generation rate the resulting network can sustain. These three quantities trade against one another since the mediating interaction is typically resonant. The strong coupling that raises efficiency narrows the band, while the strong optical pump that raises efficiency also heats the device and raises added noise. This interaction between the two most important metrics has no analog in classical frequency conversion. Reported devices remain well short of simultaneous satisfaction: the efficiencies achieved are generally far below unity, and the operating points that maximize efficiency are frequently not those that keep added noise below the entanglement-breaking threshold~\cite{ZST:20:QST,RKK:22:PRAp,WLJ:22:Nat_Comm}.

Two observations follow for the survey's purposes. The first is that transduction need not be direct. An alternative prepares entanglement between a microwave mode and an optical mode, and uses that shared pair as a resource, transferring the state by the teleportation protocol of Section~\ref{sec:8:5} rather than converting it~\cite{YGF:26:PRL,SGR:24:AVSQS}. This approach substitutes the generation of a known entangled resource, which is easier to verify and to distill, for the conversion of an unknown state. It also relocates the efficiency penalty from the payload to the resource, where failed attempts can be discarded rather than corrupting the transmission. The second observation is that the field lacks agreed reporting conventions. Papers report efficiency, added noise, and bandwidth under differing definitions and operating conditions, which makes cross-platform comparison difficult and obscures how far any candidate is from the thresholds a network would impose. Adopting standard figures of merit, in the manner classical converters are specified by conversion loss, noise figure, and bandwidth, would let transducer progress be tracked against the requirements set by the protocols of Section~\ref{sec:8}, rather than against each platform's own prior results.}

\subsection{Repeater Architectures}
\label{sec:10:5}
 
Since amplification cannot extend a quantum link, and transduction remains immature, the remaining route to range is the repeater. This strategy divides a long link into segments, generates entanglement independently across each, and combines the results by entanglement swapping~\cite{HL:11:PRA}, whereby the end nodes share a pair they never directly exchanged. No microwave implementation exists. The reason is that a repeater requires three capabilities the microwave band supplies incompletely. It needs a quantum memory able to hold a state at one segment while the neighboring segment completes its own attempt, since the segments succeed at uncorrelated times. It needs entanglement purification to counteract the fidelity loss that each swap compounds. And it needs heralding, whereby failed attempts are identified and discarded rather than propagated. Section~\ref{sec:10:3} accounts for the third capability: without efficient photon counting there is no announcement of success, and the detector gap therefore propagates directly into the repeater gap.

The memory requirement is the most demanding. Candidates exist in the form of long-lived superconducting qubits and spin ensembles coupled to microwave resonators, but the storage times available fall short of what a multi-segment protocol needs. The memory also sits inside the same cryogenic and shielded environment as everything else in Section~\ref{sec:6}; every additional repeater node therefore carries a full infrastructure cost. Purification is constrained differently. The no-go result for Gaussian resources establishes that Gaussian entanglement cannot be distilled by Gaussian operations alone~\cite{GC:02:PRA}. Any \ac{CV} purification scheme in the microwave band therefore requires a non-Gaussian element, which returns the problem to the sources of Section~\ref{sec:3:2} and, again, to conditional measurement and hence detection. Studies of swapping over open-air microwave links indicate that a relay improves reach, but by a modest factor rather than an order of magnitude, since each hop admits thermal noise in the manner of Section~\ref{sec:10:1} and the segments' individual budgets compound~\cite{GCF:22:PRAp}.

\textls[-1]{Two alternatives sidestep parts of this problem. Bosonic error-correcting codes encode a logical state across many photons in a single mode, with \ac{GKP} and cat codes offering structured protection against loss~\cite{ABP:18:NPh,BTZ:21:PRXQ}. Their appeal here is that superconducting circuits are among the platforms where such codes have already been realized. Encoding before transmission and decoding after is the quantum counterpart of forward error correction, and it converts a loss channel into one whose errors are detectable at the receiver, as the encoded photon channels of Section~\ref{sec:4:6} already do at the link level. The hybrid alternative places transduction at the repeater nodes and reuses optical repeater protocols for the intervening segments. This route is attractive chiefly since the optical repeater literature is far more developed, but it inherits the efficiency and added-noise penalties of Section~\ref{sec:10:4} at every node, rather than only at the network boundary. A further consideration applies to whichever route is taken. A repeater chain built on trusted intermediate nodes, in which each relay measures and retransmits classically, is straightforward to deploy but forfeits the end-to-end security that motivates \ac{QKD} in the first place. Distinguishing genuine quantum repeaters from trusted-node relays is therefore not a technicality, but a statement about what security guarantee the resulting network provides.}

\subsection{Scalability and System Integration}
\label{sec:10:6}

The preceding bottlenecks concern individual links. Scalability, by contrast, concerns what happens when many of them are operated together, and the constraints that emerge are of a different character. They arise from the physical and classical infrastructure surrounding the quantum channel, rather than from the channel itself. Three are distinguishable.

\textls[-1]{The first is the wiring and heat-load ceiling of Section~\ref{sec:6:6}. Every control and readout line contributes conducted and dissipated heat against a cooling budget measured in microwatts. Processor size within a single refrigerator is therefore bounded by thermal capacity and feedthrough volume, rather than by qubit quality~\cite{KSK:19:EPJ,RHW:25:EPJ}. Cryogenic control electronics raise this ceiling, but do not remove it, since the electronics themselves dissipate into the same budget~\cite{PIv:18:IEEE_J_JSSC,XPv:21:Nat,UGI:24:PRXQ}. Multiplexed control and readout raise the ceiling further still, exploiting the same orthogonal mode spaces used for encoded photon channels, though again without eliminating the underlying constraint~\cite{HAR:18:PRAp,ZT:21:PRAp}. The second constraint is topological. Every node in a microwave network carries its own refrigerator, and every link between nodes carries a specialized cryogenic waveguide or cable that is costly to install and difficult to reconfigure~\cite{YRG:25:NPJ_QI,MSK:20:PRL}. This per-link cost makes a microwave network inflexible in a way an optical one is not: fiber is cheap, passive, and already deployed, whereas a cold interconnect has to be purpose-built for each pair of endpoints it joins. Combined with the range limit of Section~\ref{sec:10:2}, this inflexibility favors architectures with few, short, and largely static links, which is the \ac{QLAN} topology of Section~\ref{sec:9:4}, rather than a reconfigurable mesh.}

\textls[0]{The third constraint is the classical control plane, and it is the one most often overlooked in physics-oriented treatments. Every protocol in Section~\ref{sec:8} depends on classical communication interleaved with the quantum exchange. Teleportation requires the measurement outcome to reach the receiver before correction can be applied. \ac{CVQKD} requires basis and reconciliation traffic. Entanglement swapping requires the swap outcome to be distributed to the end nodes. Since the quantum state decoheres while this classical traffic is in flight, latency and jitter enter the fidelity budget directly, and the tolerable delay is set by the coherence time rather than by any application-level requirement. Coherent reception compounds this problem. The homodyne and heterodyne front ends of Section~\ref{sec:7:4} require a shared phase reference between nodes housed in separate cryostats, a requirement already sensitive to mechanical vibration from cryocooler operation within a single refrigerator~\cite{KLD:16:RSI,KPC:24:Nat_Comm,BPA:26:PRAp}. Across a network, the requirement compounds: the system needs not merely synchronized clocks but distributed phase coherence, with no counterpart in classical packet networking, and one that grows harder as node count and separation increase. Approaches under consideration adapt fiber-based frequency dissemination and precision timing protocols from classical telecommunications, and low-latency cryogenic classical links are being developed for the feed-forward path~\cite{TLH:25:Optica,BBL:25:APLQ}.}

What these three constraints have in common is that they are systems-engineering problems, rather than physics problems, and that the communications community is better equipped to address them than the circuit \ac{QEDyn} community from which \ac{QMC} has largely emerged. Entanglement routing, resource scheduling across contending node pairs, cross-layer control that adapts to drift and transient noise, and standardized interfaces between microwave and optical segments are all recognizable analogs of problems solved in classical networking. None has an established treatment in the microwave quantum setting. That absence is a substantial part of what motivates the communication-theoretic framing of this survey.

\subsection{Future Research Directions}
\label{sec:10:7}

The above challenges are largely device and infrastructure issues, and the communities addressing them are well identified. The areas collected here are those in which the communication-engineering perspective adopted in this survey has the most to contribute and, conversely, the least work has been done.

\subsubsection{Stochastic Channel Characterization}
\textls[0]{The most substantial gap is the lack of a stochastic treatment of open-air microwave quantum channels. As noted in Sections~\ref{sec:7:3} and~\ref{sec:10:2}, each published analysis assigns a fixed attenuation coefficient to each atmospheric condition and reports the distance at which the chosen figure of merit falls below threshold. Such treatment is a deterministic characterization of a nondeterministic channel. Terrestrial microwave propagation is affected by multipath, shadowing, and time-varying atmospheric conditions, and classical link design has long treated received amplitudes as random variables whose distributions, not their averages, determine whether a link meets its specifications. Applying such tools requires specifying which fading distributions describe the quantum microwave channel, deriving entanglement and secret key rates averaged over those distributions rather than evaluated at nominal conditions, and defining outage in terms of quantum-mechanically relevant thresholds, namely the separability limit and the positive key-rate condition. The fade margin, diversity, and adaptive transmission then emerge as design questions rather than analogies: whether spatial or frequency diversity can be applied to squeezed modes without the coupling operation itself introducing noise is an open problem with no classical answer. This program is also underserved empirically. A controlled outdoor measurement campaign quantifying the degradation of squeezing, phase stability, and their temporal statistics under various conditions would provide the channel parameters such models require, analogous to the measurement database underlying free-space optical quantum communication.}

\subsubsection{Experimental Validation of the Cryostat-to-Air Interface}
The antenna structures discussed in Section~\ref{sec:7:2} are still theoretical. The proposed tapered impedance design predicts reflectivity well below that required by classical practice, but the tolerances involved are very tight, and no measurements of entanglement preservation through such structures have yet been reported. Fabrication and characterization of these devices, evaluated by quantum state fidelity and not just scattering parameters, are prerequisites for any credible outdoor deployment. The array configuration is a further open question: it offers increased effective aperture, and hence gain, without active amplification, but maintaining phase coherence and managing mutual coupling between elements carrying quantum states have not yet been addressed.

\subsubsection{Inter-Satellite Links}
\textls[-1]{The orbital environment reverses the terrestrial exchange, replacing thermal limits with geometric limits, as noted in Section~\ref{sec:7:2}. Whether this reversal favors microwave entanglement distribution depends on quantities that have not been rigorously evaluated: a link budget that incorporates antenna gain, beam divergence, pointing stability under orbital dynamics, and sky background, along with frequency selection that best balances aperture size against residual background. Space-qualified cryogenic microwave hardware is a further requirement. Such an assessment may be negative, but has not been done at the level of detail required by this question.}

\subsubsection{Standardized Figures of Merit}
\textls[0]{Some of the above constraints share common reporting issues. Transducers are characterized by different definitions of efficiency and added noise, and microwave photon detectors are rarely specified using the dark-count, jitter, dead-time, and number-resolution metrics considered standard by classical detector engineering. Establishing common figures of merit, and expressing them against the thresholds actually imposed by the protocols in Section~\ref{sec:8}, would make progress measurable and comparisons between platforms meaningful. The same applies to interfaces between network segments, where standardized microwave-to-optical interworking is a prerequisite for hybrid architectures in Section~\ref{sec:9:4}.}

\subsubsection{Hybrid Encodings and Bosonic Codes}
\textls[-1]{This survey treats \ac{CV} coding as a natural choice for the microwave band, and Section~\ref{sec:10:3} explains why. If efficient photon counting were available, the design space would extend beyond either encoding alone: hybrid protocols that carry the payload in a continuous variable while using discrete marker events, and bosonic codes that encode logical information across many photons in a single mode, both fall between the \ac{CV} and \ac{DV} regimes. Their behavior in the thermal loss channel of Section~\ref{sec:7:3}, and the resource costs they impose relative to the protection they provide, have not been characterized in microwave settings.}

\subsubsection{Spectrum Coexistence and Regulation}
\textls[-1]{A consideration not present in the physics literature but well known to communications engineers is that microwave bands are allocated, occupied, and regulated. \ac{QMC} in open air will operate alongside classical services in bands governed by existing frequency assignments and coexistence rules, and quantum receivers operating near the vacuum noise threshold are by construction sensitive to interference at levels that classical receivers would ignore. Determining the interference environment that a deployed link will encounter, identifying which allocations can accommodate it, and assessing whether quantum operations require protection beyond existing coexistence limits are questions that need to be answered before any deployment outside controlled facilities, and none has been addressed.}

\section{Conclusion}
\label{sec:11}
This survey has argued that \ac{QMC} deserves treatment as a communication medium in its own right. It has organized the evidence for that claim around the four-layer taxonomy introduced in Section~\ref{sec:1:D}. At the foundational layer, Section~\ref{sec:2} has established why \ac{CV} encoding, rather than the \ac{DV} formalism inherited from optical quantum communication, is the natural description of a microwave field whose thermal occupation is never negligible. At the physical layer, Sections~\ref{sec:3}--\ref{sec:7} have traced the full chain from state generation through resonators, parametric amplification, and cryogenic infrastructure to guided and open-air transmission. This chain shows that each stage injects noise or imposes a scaling constraint that the layers above have to absorb. At the protocol layer, Section~\ref{sec:8} has found that these physical-layer constraints surface directly as bounds on entanglement distribution fidelity, teleportation fidelity, and \ac{CVQKD} secret key rate, with \ac{CVQKD} standing out as the most experimentally mature primitive. At the application layer, Section~\ref{sec:9} has mapped these capabilities onto quantum interconnects, radar and sensing, secure communications, and quantum networks. None of these applications escapes the two dominant limits identified earlier: the entanglement rate-fidelity product and the intra-facility reach ceiling. Section~\ref{sec:10} has then distilled these recurring limits into six cross-layer bottlenecks, namely thermal noise, transmission range, photodetection efficiency, quantum transduction, repeater architectures, and scalability, and has argued that thermal noise is the root cause from which the others largely follow.

\textls[-1]{The resulting picture is consistent across every layer. \ac{QMC} is best understood today not as a wide-area rival to optical quantum communication, but as the physical layer for short-range, high-fidelity interconnects within and between cryogenic data centers, a role complementary to, rather than competing with, long-haul optical quantum networks. Realizing even this narrower role at scale, however, is now substantially a communication-engineering problem, rather than a circuit \ac{QEDyn} problem. Stochastic channel modeling for open-air links, standardized figures of merit, entanglement routing and resource scheduling across contending nodes, and coexistence with allocated classical spectrum all have established counterparts in classical wireless and networking theory, but no counterpart yet in the microwave quantum setting. Closing that gap, more than any single hardware advance, is what will determine whether \ac{QMC} matures from a laboratory curiosity into deployed infrastructure.}

\balance


\end{document}